\documentclass[11pt]{article}
\usepackage{amsfonts}
\usepackage{amsmath}
\usepackage{lipsum}
\usepackage{amssymb}
\usepackage{amsmath}
\usepackage{amsthm}
\usepackage{geometry}
\usepackage{multirow}
\usepackage{xr}

\usepackage{placeins}

\usepackage{rotating}
\usepackage{float}
\usepackage{placeins}
\usepackage{mathtools}
\mathtoolsset{showonlyrefs}

\usepackage{pdflscape}
\usepackage{booktabs}
\usepackage{caption}

\newcommand{\op}{\mathrm{op}}

\usepackage[authoryear]{natbib}

\newcommand{\myref}[2]{\hyperref[#1]{#2}}
\numberwithin{equation}{section}

\usepackage{subcaption}  
\usepackage{tabularx} 

\usepackage{latexsym}
\usepackage{graphicx} 
\usepackage{enumerate}
\usepackage{setspace}
\usepackage[toc,title,titletoc,header]{appendix}
\usepackage[bottom]{footmisc} 
\usepackage[pdfborder={0 0 0}]{hyperref}
\hypersetup{
 colorlinks=true,linkcolor=magenta, citecolor=blue, filecolor=magenta, 
 linkbordercolor={0 1 1}, citebordercolor={1 0 0},
}

\allowdisplaybreaks

\usepackage{lineno}
\setpagewiselinenumbers
\usepackage{booktabs}
\usepackage{multirow}

\newtheorem{theorem}{Theorem}[section]
\newtheorem{lemma}{Lemma}[section]
\newtheorem{corollary}{Corollary}[section]
\newtheorem{assumption}{Assumption}

\newtheorem{remark}{Remark}[section]
\newtheorem{proposition}{Proposition}[section]

\newtheorem{condition}{Condition}[section]

\newcounter{assumptionM}
\newcounter{assumptionA}
\def\theassumptionM{M.\arabic{assumptionM}}
\def\theassumptionA{A.\arabic{assumptionA}}
\newcommand{\E}{\mathbb{E}}

\newcommand{\sr}{\textsc{sr}}
\newcommand{\re}{\textsc{re}}

\newcommand{\Var}{\operatorname{Var}}

\newcommand{\tr}{\operatorname{tr}}

\newcommand{\iv}{\textsc{iv}}

\newcommand{\mycomment}[1]{}

\newcommand{\GramS}{\Xi_L}
\newcommand{\rhat}{\hat r^{\,e}_L}
\newcommand{\Vest}{\hat{\mathcal{V}}}
\newcommand{\prim}{\chi}

\usepackage{rotating} 
\usepackage{booktabs} 

\begin{document}
	\relax
	\hypersetup{pageanchor=false}
	
	\hypersetup{pageanchor=true}

\author{
Mengsi Gao\thanks{
Address: Department of Economics, University of Southern California,
3620 South Vermont Avenue, KAP 300, Los Angeles, CA 90089-0253,
United States. Email: \href{mailto:mengsi.gao@usc.edu}
{\nolinkurl{mengsi.gao@usc.edu}}.}\\
University of Southern California
\and
Menglu Xu\thanks{
Address: Department of Economics, University of California, Berkeley,
530 Evans Hall \#3880, Berkeley, CA 94720-3880,
United States. Email: \href{mailto:menglu.xu@berkeley.edu}{\nolinkurl{menglu.xu@berkeley.edu}}.}\\
UC Berkeley
}

\bigskip
\title{Spectrally Residualized Shift-Share Instruments\thanks{We thank Patrick Kline, Christopher Walters, and participants at the USC–UCLA Mini-Conference and the University of Chicago Econometrics Seminar for their helpful comments. }
}

\maketitle

\vspace{-0.3in}
\thispagestyle{empty}

\begin{spacing}{1.3}
\begin{abstract}
Shift-share instrumental variables (SSIV) are widely used in empirical economics. Standard shock-based approaches to identification and inference allow endogenous exposure shares but rely on exogenous shocks and sufficiently dispersed aggregate exposure across shocks. We propose a spectral residualization approach that relaxes both requirements by exploiting an approximately low-rank structure of systematic variation in exposure shares. The method projects the instrument onto the orthogonal complement of the leading left singular space of the share matrix. Under suitable conditions, including sufficient first-stage relevance of the residualized instrument, this adjustment can restore consistency when conventional SSIV fails and yield faster convergence when it is already consistent. 
We further allow latent characteristics that shape exposure shares to predict shocks. When the resulting conditional shock means are sufficiently aligned with the leading right singular space, the same adjustment can mitigate shock endogeneity without directly estimating these means.
In both settings, we establish consistency and asymptotic normality of the residualized SSIV estimator and develop a unified procedure for feasible inference. 
Monte Carlo simulations illustrate the theoretical results. In empirical applications,
residualization yields smaller estimated standard errors.

\end{abstract}
\end{spacing}


\thispagestyle{empty} 

\hypersetup{pageanchor=true}

\section{Introduction}
Shift-share instrumental variables (SSIV) are widely used in empirical economics to estimate the causal effects of aggregate shocks on local outcomes. These instruments combine a common set of shocks with exposure shares that vary across observational units.
A prominent example is \citet{autor2013china} (hereafter ADH), who exploit differences in the initial industrial composition of U.S. commuting zones to study the local labor market effects of Chinese import competition. Their instrument combines lagged local industry employment shares with industry-level growth in Chinese exports to other high-income countries.
Other applications include regional adjustment to
trade liberalization \citep{kovak2013regional},
automation \citep{acemoglu2020robots, acemoglu2022tasks},
immigration \citep{card2001immigrant, Card2009}, and credit supply \citep{10.1257/pol.20160005}.\footnote{Additional applications include international
trade \citep{dix2017trade, fort2018new}, immigration
\citep{ottaviano2006economic, peri2015stem,
terry2026immigration, busso2025long}, and
credit supply \citep{federico2025trade}. Related
exposure-based designs study offshoring
\citep{hummels2014wage}, innovation \citep{aghion2018impact},
and network spillovers
\citep{miguel2004worms, CaiJanvrySadoulet2015}.}

SSIV identification typically relies on the exogeneity of either exposure shares or shocks.
Under the shock-exogeneity approach, shares may be correlated with unobserved determinants of outcomes, provided that the shocks satisfy suitable conditional exogeneity restrictions.
In the ADH setting, for example, historical labor supply and product demand conditions may shape both initial industry employment shares and subsequent labor market outcomes. Such dependence is compatible with shock exogeneity if Chinese export growth to other countries is driven by supply-side innovations unrelated to these conditions.
However, shock exogeneity alone does not ensure concentration of the IV estimating moments.
Commuting zones with similar historical labor market conditions may have similar industry compositions and structural errors. Their contributions to the IV moment may therefore move together in response to common industry shocks, generating substantial sampling variation even in large samples. This variation can reduce precision and may even undermine consistency if it remains large relative to the first-stage signal.

A distinct challenge arises when the latent shock-level
characteristics that shape exposure shares also predict
the shocks themselves. For example, sustained growth in global demand for certain products may have increased local employment shares in the corresponding industries and may also predict subsequent growth in Chinese exports of these products to other high-income countries. 
When historical employment shares also depend on
unobserved local characteristics that affect subsequent
labor market outcomes, the interaction between local
and industry-level characteristics in determining
exposure shares can induce correlation between the
instrument and structural errors, even after unconditional
centering of the shocks.

This paper develops a spectral residualization approach to address both challenges. The key observation is that the share matrix may contain information about the latent characteristics underlying both exposure concentration and shock endogeneity. We decompose the observed share matrix into a systematic component driven by latent unit- and shock-level characteristics and an idiosyncratic component. When the systematic component is approximately low rank, we estimate its dominant directions using the leading singular vectors of the observed share matrix and project the instrument onto the orthogonal complement of its leading left singular space.

Our first theoretical contribution concerns exogenous shocks. 
When shocks have a common conditional variance and are conditionally uncorrelated, spectral residualization weakly reduces the conditional variance of the IV estimating moment. Under suitable conditions, the residualized estimator is consistent and asymptotically normal. For a given first-stage scale, its convergence rate is governed by idiosyncratic exposure concentration. Consequently, residualization can yield faster convergence than conventional SSIV and restore consistency even when aggregate exposure concentration does not vanish, provided that the residualized first stage remains sufficiently strong. We discuss several settings in which residualization preserves first-stage relevance. We also provide a consistent variance estimator for feasible inference.

Our second contribution concerns endogenous shocks. If shocks depend on latent characteristics that also shape exposure shares, unconditional centering may not suffice to validate conventional SSIV. 
Existing recentering approaches can address this dependence but may require information about the assignment process or confounders that researchers do not observe. By the shift-share structure, the same spectral projection is equivalent to projecting the shocks off the corresponding right singular space. The population counterpart of this right singular space captures dominant exposure variation associated with latent shock-level characteristics. 
When the conditional shock mean is sufficiently aligned with this space, suitable approximation-rate conditions make the contribution of shock endogeneity to the IV moment asymptotically negligible. This yields consistent estimation and valid inference without observing these characteristics or directly estimating conditional shock means.
We further show that our inference procedure based on
projected shocks is valid under both shock specifications,
allowing researchers to conduct inference without determining
a priori whether shocks are exogenous.

We examine the finite-sample performance of
the proposed estimator through Monte Carlo
simulations and empirical applications.
We compare estimator performance under exogenous and endogenous shocks, varying the fraction of nonzero shares to generate different levels of aggregate exposure concentration.
Our simulations show that residualization reduces sampling
variability under exogenous shocks and mitigates estimation
bias under endogenous shocks.
Across all designs, our proposed inference procedure
yields confidence interval coverage closer to the nominal
level than conventional heteroskedasticity-robust inference
for the residualized estimators.
We also revisit two empirical shift-share applications: (1) the effects of Chinese import competition on local labor market outcomes \citep{autor2013china} and (2) the estimation of inverse labor supply elasticities \citep{adao2019shift}. Across both applications, the residualized instruments yield smaller estimated standard errors than their original counterparts in all specifications considered. Specifically, standard errors decrease by 1\% to 17\% in the first application. In the second application, the reductions reach approximately 44\% for the Bartik instrument and 19\% to 25\% for the instrument constructed following \cite{autor2013china}.

Our analysis builds on the literature on shift-share identification and inference. A large body of work bases identification on the exogeneity of aggregate shocks \citep{Bartik1991, adao2019shift, borusyak2022quasi, BorusyakHull2023, Gao2024}. In contrast, \citet{goldsmith2020bartik} develop an identification strategy based on the exogeneity of exposure shares, using the shares themselves as instruments for the endogenous treatment. Relatedly, \citet{hahn2024overidentification} study the identifying restrictions underlying shift-share designs and develop overidentification tests.
Methodologically, our paper is closely related to \citet{Gao2024}, who develops spectral residualization in a network-interference setting. There, spectral residualization can restore first-stage concentration by removing exposure-driven fluctuations while retaining the underlying predictive signal. We extend this approach to a general shift-share framework and allow for endogenous shocks.
Our method also connects to the recentering and residualization approaches studied by \citet{BorusyakHull2023} and \citet{BorusyakHull2025}. We complement these approaches by using the observed share matrix to estimate the dominant latent exposure directions and construct a residualized instrument, without directly estimating conditional shock means.

The remainder of the paper is organized as follows. 
Section \ref{sec:setup} introduces the framework and examines identification under both exogenous and endogenous shocks. It then studies estimation and inference for conventional SSIV under exogenous shocks. Section \ref{sec:denoised ssiv} develops our spectral residualization method and establishes the asymptotic properties of the resulting estimator, first for exogenous and recentered shocks and then for endogenous shocks.
Section \ref{sec:simulations} evaluates its finite-sample performance through simulations. 
Section \ref{sec:application} illustrates our results through applications based on \cite{autor2013china} and \cite{adao2019shift}.
Section \ref{sec:conclusion} concludes. 
The appendices contain proofs, additional theoretical
results, and a further empirical application.

\section{Framework and Conventional SSIV} \label{sec:setup}
\subsection{Notation and Setup}\label{sec:model}

We study a class of shift-share IV models in which both exposure shares and shocks may be endogenous. For each
unit $\ell=1,\ldots,L$, we observe an outcome $y_\ell$,
an endogenous regressor $x_\ell$, and a vector of controls
$c_\ell$, which may include a constant.
We consider the linear structural equation
\begin{align}
 y_\ell = \beta x_\ell + c_\ell' \gamma + \varepsilon_\ell.
 \label{eq:y}
\end{align}
The parameter of interest is $\beta$.
To instrument for $x_\ell$, we use a shift-share instrument of the form
\begin{align}
z_\ell = \sum_n s_{\ell n} g_n,
\label{eq:ssiv}
\end{align}
where $s_{\ell n}\geq0$ is unit $\ell$'s exposure to shock $n$ and
$g_n$ is the corresponding shock. Both exposure shares and shocks are observed.
The shares need not
sum to one within each unit. Let $S=(s_{\ell n})$ denote
the $L\times N$ share matrix, let $C=(c_1,\ldots,c_L)'$,
and write $z=Sg$.

We allow exposure shares to depend on two sets of latent
characteristics, $u_\ell$ at the unit level and $v_n$ at
the shock level. Specifically,
\[
s_{\ell n} = \psi(u_\ell, v_n, \omega_{\ell n}),
\]
where $\omega_{\ell n}$ captures variation specific to a
unit--shock pair. Exposure shares may be endogenous if
$u_\ell$ also affects the structural error $\varepsilon_\ell$. We also allow structural errors to be correlated across units.

We consider two specifications for the shocks. In the baseline model, shocks take the form $g_n=g(t_n)$, where $t_n$ denotes exogenous shock-level characteristics. 
We formalize shock exogeneity through the conditional mean restriction
\[
    \mathbb E[g_n\mid S,C,\varepsilon]=0,
    \qquad n=1,\ldots,N.
\]

The second specification allows for endogenous shocks
of the form $g_n=g(t_n,v_n)$, where the latent shock-level
characteristic $v_n$ also shapes exposure shares.
Let $u=(u_1,\ldots,u_L)'$ and
$v=(v_1,\ldots,v_N)'$. We assume that
\[
    \mathbb E[g_n\mid S,u,v,C,\varepsilon]
    =\mathbb E[g_n\mid v_n]=:m_n.
\]
By the law of iterated expectations, $\mathbb E[g_n\mid S,C,\varepsilon]
    =\mathbb E[m_n\mid S,C,\varepsilon]$.
Even when $\mathbb E[g_n]=0$, the conditional shock mean
$m_n$ may vary with $v_n$. Since exposure shares may
reveal information about $v_n$, they can help predict
the shocks, violating the conditional mean restriction
under the baseline specification.

To illustrate the framework, consider again the ADH setting. Let $\ell$ index U.S. commuting zones and $n$ index manufacturing industries. For a given period, the outcome $y_\ell$ is the change in manufacturing employment as a share of the working-age population, and the endogenous regressor $x_\ell$ measures local exposure to rising U.S. imports from China per worker.
The exposure share $s_{\ell n}$ is the lagged employment share of industry $n$ in commuting zone $\ell$, and the shock $g_n$ measures growth in Chinese exports to other high-income countries in industry $n$. Both shock specifications allow for endogenous exposure
shares. Historical local labor supply conditions, captured by $u_\ell$, may shape both initial industrial specialization and subsequent local labor market outcomes. Under the first
specification, shocks may be driven by Chinese supply-side innovations unrelated to the determinants of exposure shares and structural errors. The second specification further allows persistent global demand conditions in industry $n$, captured by $v_n$, to influence both initial U.S. industrial specialization and expected Chinese export growth, $m_n$.

\subsection{Identification}
\label{sec:identification}

We now examine identification of $\beta$ under the two
shock specifications introduced in Section~\ref{sec:model}.

Let $e_\ell>0$ denote the weight assigned to unit $\ell$
in the IV moment, normalized so that
$\sum_{\ell=1}^L e_\ell=1$. In the ADH application, $e_\ell$ is proportional to the population of commuting zone $\ell$. 
We treat these weights as fixed throughout. Let
$E_L=\operatorname{diag}(e_1,\ldots,e_L)$ and define
\begin{equation}
    M_C^e=I_L-C(C'E_LC)^{-1}C'E_L,
    \qquad a^\perp:=M_C^e a,
    \label{eq:residual-maker}
\end{equation}
where $C'E_LC$ is assumed to be nonsingular.
We use $e$ as a subscript or superscript to indicate
weighting by $E_L$.

Throughout this subsection, expectations are taken over
the joint distribution of the data for given $L$ and $N$.
Identification of $\beta$ is based on the population
moment condition
\begin{equation}
    \mathbb E\left[
    \sum_{\ell=1}^L e_\ell z_\ell
    (y_\ell^\perp-\beta x_\ell^\perp)
    \right]
    =
    \mathbb E[z'E_L(y^\perp-\beta x^\perp)]
    =0.
    \label{eq:population-moment}
\end{equation}
Since $M_C^eC=0$, the structural equation \eqref{eq:y} implies that this moment condition holds if and only if the orthogonality condition
$\mathbb E[z'E_L\varepsilon^\perp]=0$ is satisfied.
Under the additional relevance condition
$\mathbb E[z'E_Lx^\perp]\neq 0$, $\beta$ is identified by
\begin{equation}
\beta=
\frac{\mathbb E[z'E_Ly^\perp]}
     {\mathbb E[z'E_Lx^\perp]}.
\label{eq:population-identification}
\end{equation}
We maintain relevance for each instrument under consideration and examine the orthogonality condition under the two shock specifications introduced in Section~\ref{sec:model}.

Under the baseline specification,
$\mathbb E[g\mid S,C,\varepsilon]=0$. 
Hence, by the law of iterated expectations,
\[
    \mathbb E[z'E_L\varepsilon^\perp]
    =\mathbb E[g'S'E_L\varepsilon^\perp]
    =\mathbb E\left[
    \mathbb E[g\mid S,C,\varepsilon]'S'E_L
    \varepsilon^\perp\right]=0.
\]
Thus, the conventional SSIV identifies
$\beta$ even when shares are endogenous and structural
errors are dependent across units. Identification does
not require shares to sum to one
\citep{adao2019shift,BorusyakHull2023,Gao2024}.\footnote{
If shocks instead have a common nonzero conditional
mean $\mu$, the conventional instrument contains the
component $\mu q_\ell$, where $q_\ell=\sum_n s_{\ell n}$.
This component is absorbed by an intercept when
$q_\ell$ is constant across units or by controlling
for $q_\ell$ when it varies. See
\citet{borusyak2022quasi} and \citet{BorusyakHull2023}.}

Under endogenous shocks, let $m=(m_1,\ldots,m_N)'$
collect the conditional shock means and define the
\emph{recentered shocks} $g^{\re}:=g-m$. Since
$\mathbb{E}[g^{\re}\mid S,u,v,C,\varepsilon]=0$,
the law of iterated expectations gives
\[
\mathbb{E}[z'E_L\varepsilon^\perp]
=\mathbb{E}[m'S'E_L\varepsilon^\perp].
\]
The right-hand side need not vanish even when
$\mathbb{E}[g]=0$, since the conditional shock means
and exposure shares depend on common latent characteristics.

When $m$ is known, the recentered instrument
$z^{\re}:=Sg^{\re}$ restores orthogonality
\citep{BorusyakHull2023}. When $v_n$ is unobserved,
however, recovering $m_n$ generally requires additional
information or identifying restrictions. The same dependence
that threatens orthogonality also suggests that the observed
share matrix may contain information about $m$.
Section~\ref{sec:dniv_endo} shows how spectral residualization
exploits this information without directly estimating $m$.

\subsection{Estimation and Inference with Exogenous Shocks}\label{sec:ssiv}

In this subsection, we examine the asymptotic properties of the conventional SSIV estimator under exogenous shocks. Replacing the population moments in
\eqref{eq:population-identification} by their sample
counterparts yields the conventional SSIV estimator
\begin{equation}
    \hat\beta_{\iv,e}
    = \beta + 
    \frac{z'E_L\varepsilon^\perp}{z'E_Lx^\perp}.
    \label{eq:conventional-ssiv}
\end{equation}
As shown in Section~\ref{sec:identification}, shock
exogeneity ensures that the IV moment $z'E_L\varepsilon^\perp$
has mean zero conditional on $S$, $C$, and $\varepsilon$.
However, when many units are exposed to the same shocks,
their contributions to this moment may move together,
generating substantial sampling variation even in large
samples. Consistency requires these fluctuations to be
asymptotically negligible relative to the first-stage
moment $z'E_Lx^\perp$.

Throughout our asymptotic analysis, we allow $L$ and $N$
to grow jointly. To state the assumptions, we introduce
the following notation.
Let $\prim_\ell$ collect $u_\ell$ and the primitive components of the control vector $c_\ell$.
Controls constructed from the realized shares, such as
total exposure, remain in $C$ but are excluded from $\prim_\ell$.\footnote{If $q_\ell:=\sum_{n=1}^N s_{\ell n}$ is included as a control,
all residualizations and control-related assumptions are
understood with respect to the augmented control matrix $C$,
while the primitive information set $\mathcal F_L^0$
remains unchanged.}
Write $\chi:=(\chi_\ell)_{\ell\le L}$
and define
\[
\mathcal G_L=\sigma(S,C,\varepsilon), \qquad
\mathcal F_L^0=\sigma(\chi,v), \qquad
\mathcal H_L=\sigma(S,\mathcal F_L^0).
\]
The controls are $\mathcal H_L$-measurable.
We condition on $\mathcal G_L$ to formulate shock
exogeneity. The information set $\mathcal F_L^0$ collects
the latent characteristics and primitive controls, while
$\mathcal H_L$ additionally includes the realized shares.
We use $\mathcal H_L$ to characterize the conditional
moments of the structural errors.

\begin{assumption}
\label{ass:weighted-shocks-errors}
The following conditions hold.

\begin{enumerate}[(i)]

\item Conditional on $\mathcal G_L$, the shocks $\{g_n\}_{n=1}^N$ are
independent with
\[
  \E[g_n\mid \mathcal G_L]=0,
  \qquad
  \E[g_n^2\mid \mathcal G_L]=\sigma_g^2\in(0,\infty),
  \qquad
  \sup_{n,L}\E[g_n^4\mid \mathcal G_L] \leq K_g<\infty.
\]

    \item The structural errors satisfy $\sup_{\ell,L}
    \mathbb E[
    |\varepsilon_\ell|^4
    \mid S,C
    ]
    \leq K_{\varepsilon} <\infty.$

 \item
 For a measurable function $h$,
\[
\E[\varepsilon_\ell\mid\mathcal{H}_L]=h(\prim_\ell)=:h_\ell.
\]
Let $h=(h_1,\ldots,h_L)'$ and
$\xi=\varepsilon-h$.
The conditional covariance is
 \[
  \Omega_L:=\mathbb E[\xi\xi'\mid\mathcal H_L]
           =\Sigma_{0,L}+S\Gamma_LS',
 \]
 where
 \[
  \Sigma_{0,L}=\operatorname{diag}
      \{\sigma_{\ell,L}^2(\prim_\ell)\}_{\ell=1}^L,\qquad
  \Gamma_L=\operatorname{diag}
      \{\gamma_{n,L}(v_n)\}_{n=1}^N,
 \]
 with $0<\underline\sigma^2\leq\sigma_{\ell,L}^2(\prim_\ell)
 \leq\overline\sigma^2<\infty$ and
 $0\leq\gamma_{n,L}(v_n)\leq\overline\gamma<\infty$ uniformly
 in $\ell,n,L$.

    \item The regressors satisfy $\sup_{\ell,L}
\mathbb E\left[
|x_\ell|^4\mid S,C
\right]
\leq K_x <\infty.$

\item 
The collections \(\{\prim_\ell\}_{\ell\le L}\), \(\{v_n\}_{n\le N}\), \(\{t_n\}_{n\le N}\), and
\(\{\omega_{\ell n}\}_{\ell,n}\) are mutually independent, and the random elements
within each collection are mutually independent.
The shares satisfy $s_{\ell n}=\psi(u_\ell,v_n,\omega_{\ell n})\geq 0$.
\end{enumerate}
\end{assumption}

Assumption~\ref{ass:weighted-shocks-errors}(i) strengthens the conditional mean restriction
used for identification in Section~\ref{sec:identification}
by imposing conditional independence and moment restrictions
on the shocks. Assumptions~\ref{ass:weighted-shocks-errors}(ii) and (iv) bound the fourth
moments of the structural errors and regressors,
respectively. 
Assumption~\ref{ass:weighted-shocks-errors}(iii)
allows structural errors to be correlated across
units with overlapping exposure profiles.
For example, if the centered errors $\xi_\ell$ are
conditionally i.i.d.\ given $\mathcal H_L$ with variance
$\sigma_\xi^2$, the covariance restriction holds with
$\Gamma_L=0$ and $\Sigma_{0,L}=\sigma_\xi^2 I_L$.
Assumption~\ref{ass:weighted-shocks-errors}(v) formalizes
the latent exposure structure introduced in
Section~\ref{sec:model}. Although the underlying primitives
are mutually independent, exposure shares may be dependent
across units through common shock-level characteristics
$v_n$ and across shocks through common unit-level
characteristics $u_\ell$.

To distinguish systematic
and idiosyncratic exposure variation, write
\begin{equation}
    s_{\ell n}=p_{\ell n}+\nu_{\ell n},
    \qquad
    p_{\ell n}=\mathbb E[s_{\ell n}\mid u_\ell,v_n].
    \label{eq:share-decomposition}
\end{equation}
The systematic component $p_{\ell n}$ captures exposure
variation associated with unit- and shock-level latent 
characteristics, while $\nu_{\ell n}$ captures variation
specific to a unit--shock pair. This decomposition provides
the basis for the spectral residualization procedure
developed in Section~\ref{sec:denoised ssiv}.\footnote{Under Assumption~\ref{ass:weighted-shocks-errors}(v), conditional independence
of shares given $\mathcal F_L^0$ rules out
nondegenerate idiosyncratic exposure variation
when shares sum to one within each unit.
Appendix~\ref{sec:ssiv-complete-shares} extends
our analysis to complete shares obtained by
normalizing raw exposures within each unit.}

\begin{assumption}
\label{ass:weighted-controls}
The dimension of $c_\ell$ is fixed, and the following
conditions hold.
\begin{enumerate}[(i)]
    \item The controls satisfy
    $\sup_{\ell,L}\mathbb E[\|c_\ell\|^2\mid S]
    \leq K_c<\infty$ a.s.

    \item The weighted Gram matrix satisfies
    $\|(C'E_LC)^{-1}\|_{\mathrm{op}}=O_p(1)$.

    \item The controls are asymptotically orthogonal
    to the structural errors,
    $\|C'E_L\varepsilon\|=o_p(1)$.
\end{enumerate}
\end{assumption}

Assumption~\ref{ass:weighted-controls}(i)--(ii) imposes standard moment and nonsingularity conditions on the controls.
Assumption~\ref{ass:weighted-controls}(iii) permits
individual shares to be endogenous but requires any
function of the shares included as a control, such as
total exposure, to satisfy the same orthogonality
condition.

For inference, let $\hat\gamma_{\iv}
    =(C'E_LC)^{-1}C'E_L(y-x\hat\beta_{\iv,e})$
and define the estimated structural errors as
$\hat\varepsilon^{\iv}
=y-x\hat\beta_{\iv,e}-C\hat\gamma_{\iv}$.
We use the variance estimator 
\begin{align}
\Vest_{\textsc{iv},e}
=
\frac{
\sum_{n=1}^N
g_n^2
\left(
\displaystyle\sum_{\ell=1}^L
e_\ell s_{\ell n}\hat\varepsilon_\ell^{\iv}
\right)^2
}{
\left(
z' E_L x^\perp
\right)^2
}.
\label{eq:V_weighted_ssiv_controls}
\end{align}
To see how exposure patterns affect estimation, define
the aggregate weighted exposure to shock $n$ and the
associated measure of exposure concentration as
\begin{equation}
    s_{n,e}=\sum_{\ell=1}^L e_\ell s_{\ell n},
    \qquad
    r_L^e=\mathbb E\left[\sum_{n=1}^N s_{n,e}^2\right].
    \label{eq:exposure-concentration}
\end{equation}
Under Assumption~\ref{ass:weighted-shocks-errors}(i),
the conventional IV numerator has conditional mean zero
given $\mathcal G_L$ and conditional variance
\begin{equation}
\label{eq:conventional-iv-variance}
\operatorname{Var}(z'E_L\varepsilon^\perp\mid\mathcal G_L)
=\sigma_g^2\|S'E_L\varepsilon^\perp\|^2.
\end{equation}
Under Assumptions~\ref{ass:weighted-shocks-errors}(ii)
and~\ref{ass:weighted-controls}(i)--(ii), the
nonnegativity of exposure shares and conditional
Cauchy--Schwarz imply
$\|S'E_L\varepsilon^\perp\|^2=O_p(r_L^e)$.
Hence, by conditional Chebyshev's inequality,
\[
z'E_L\varepsilon^\perp=O_p(\sqrt{r_L^e}).
\]
We allow the first-stage moment $z'E_Lx^\perp$ to scale
with a deterministic sequence $\kappa_L>0$. Provided
that the normalized first-stage moment converges in
probability to a nonzero limit, the resulting
estimation-error bound is of order
$\sqrt{r_L^e}/\kappa_L$. 
The following conditions ensure
that this bound vanishes and rule out dominant
contributions from individual shocks or units.

\begin{assumption}
\label{ass:weighted-exposure-concentration}
The following conditions hold.

\begin{enumerate}[(i)]
\item Aggregate exposure concentration satisfies
    $r_L^e=o(\kappa_L^2)$.

    \item No single shock dominates, i.e., $\max_{1\leq n\leq N}
    \frac{
    \mathbb E[s_{n,e}^2]
    }{
    r_{L}^e
    }
    \to 0$.
\item Aggregate exposure concentration is asymptotically stable, i.e.,
$\operatorname{Var}\left(\sum_{n=1}^N s_{n,e}^2\right)
=o((r_L^e)^2)$.

    \item
No single unit dominates, i.e.,
    $\max_{\ell\leq L}e_\ell^2\sum_n s_{\ell n}^2=o_p(r_L^e)$.

    \item The aggregate exposures satisfy
    $\mathbb E[s_{n,e}^4]\lesssim
    \{\mathbb E[s_{n,e}^2]\}^2$
    uniformly in $n,L$.
\end{enumerate}
\end{assumption}

Assumption \ref{ass:weighted-exposure-concentration}(i) requires aggregate exposure concentration
to be negligible relative to the squared first-stage scale,
while Assumption \ref{ass:weighted-exposure-concentration}(ii) rules out dominant shocks.
These conditions parallel the exposure-dispersion requirements
in \citet{adao2019shift} and \citet{borusyak2022quasi}.
Assumption \ref{ass:weighted-exposure-concentration}(iv) similarly rules out dominant observations.
Assumptions \ref{ass:weighted-exposure-concentration}(iii) and \ref{ass:weighted-exposure-concentration}(v) impose stability and
moment conditions used to establish asymptotic normality, respectively.

To characterize the asymptotic variance, define the
weighted error exposure to shock $n$ and its normalized
aggregate second moment as
\begin{equation}
    B_{nL}^{\iv,e}
    :=\sum_{\ell=1}^L e_\ell s_{\ell n}\varepsilon_\ell,
    \qquad
    Q_{B,e,L}
    :=\frac{1}{r_L^e}
    \mathbb E\left[
    \sum_{n=1}^N(B_{nL}^{\iv,e})^2
    \right].
 \label{ssiv-eq-expected-error-exposure}
\end{equation}

\begin{theorem}
\label{thm:weighted-ssiv-controls}
Suppose that $\frac{z'E_Lx^\perp}{\kappa_L}  
\xrightarrow{p}
Q_{zx}^e\neq0$.
Under Assumptions \ref{ass:weighted-shocks-errors}(i)--(ii), \ref{ass:weighted-controls}(i)--(ii), and \ref{ass:weighted-exposure-concentration}(i),
\[
\hat\beta_{\iv,e}-\beta
=
O_p\!\left(
\frac{\sqrt{r_L^e}}{\kappa_L}
\right)
=
o_p(1).
\]
Suppose in addition that Assumptions \ref{ass:weighted-shocks-errors}(iii), \ref{ass:weighted-shocks-errors}(v), \ref{ass:weighted-controls}(iii),
\ref{ass:weighted-exposure-concentration}(ii)--(v), Condition \ref{cond:ssiv}, and $Q_{B,e,L}\to Q_{B,e}\in(0,\infty)$ hold.
Then
\[
\frac{\kappa_L}{\sqrt{r_L^e}}
(\hat\beta_{\iv,e}-\beta)
\overset{d}{\longrightarrow}
N\!\left(
0,
\frac{\sigma_g^2 Q_{B,e}}
{(Q_{zx}^e)^2}
\right).
\]
If Assumption \ref{ass:weighted-shocks-errors}(iv) also holds, then
\[
\frac{\kappa_L^2 \Vest_{\iv,e}}{r_L^e}
\overset{p}{\longrightarrow}
\frac{\sigma_g^2 Q_{B,e}}
{(Q_{zx}^e)^2},
\qquad
\text{and}
\qquad
\frac{\hat\beta_{\iv,e}-\beta}
{\sqrt{\Vest_{\iv,e}}}
\overset{d}{\longrightarrow}N(0,1),
\]
where $\Vest_{\iv,e}$ is defined in \eqref{eq:V_weighted_ssiv_controls}.
\end{theorem}

Theorem~\ref{thm:weighted-ssiv-controls} establishes consistency and asymptotic
normality of conventional SSIV under exogenous shocks.
The variance estimator in
\eqref{eq:V_weighted_ssiv_controls} is closely related to
the AKM estimator of \citet{adao2019shift}. Whereas their
design-based analysis conditions on exposure shares,
we establish asymptotic normality and variance consistency
with both random shares and random shocks. Conventional
SSIV also admits an equivalent shock-level IV representation,
using shocks as instruments and aggregate exposure shares
as weights; see \citet{borusyak2022quasi}.

The preceding results highlight the distinction between
identification and consistency. Although shock exogeneity
ensures population orthogonality, the convergence rate of
conventional SSIV depends on aggregate exposure concentration
relative to the first-stage scale.
Proposition~\ref{prop:unadjusted-ssiv-failure} further shows
that, under Assumption~\ref{ass:weighted-shocks-errors}(i)
and the first-stage limit in
Theorem~\ref{thm:weighted-ssiv-controls},
conventional SSIV is consistent if and only if the conditional
variance of the IV numerator is $o_p(\kappa_L^2)$.
In the next section, we examine how the structure of the
share matrix can be exploited to reduce this variance
while preserving first-stage relevance.

\section{Spectral Residualization of SSIV}
\label{sec:denoised ssiv}

This section develops a spectral residualization
procedure that exploits the approximately low-rank
structure of systematic variation in exposure shares.
We first show how spectral residualization can reduce
sampling variation in the IV moment under exogenous
or recentered shocks. We then
use an equivalent shock-level representation to establish
conditions under which the same procedure addresses shock
endogeneity without estimating conditional shock means.

\subsection{Exogenous and Recentered Shocks}\label{sec:dniv_exo}
As shown in \eqref{eq:conventional-iv-variance},
the conditional variance of the conventional IV numerator
depends on both exposure concentration and the alignment
of exposure patterns with structural errors. To isolate
the contribution of systematic exposure variation, we
use the decomposition $S=P+\nu$ to write
\[
z'E_L\varepsilon^\perp
=g'P'E_L\varepsilon^\perp
+g'\nu'E_L\varepsilon^\perp.
\]
Since the same unit-level latent characteristics may
influence both systematic exposure patterns and structural
errors, the first term can generate substantial sampling
variation even under exogenous shocks.

Our approach exploits the approximately low-rank structure
of $P$, which may arise when systematic exposure profiles
cluster around a few distinct patterns. In the ADH setting,
for example, commuting zones with similar factor endowments
may specialize in similar industries. If systematic exposure
profiles are identical within each of $r$ groups of commuting
zones, then $P$ has rank at most $r$.
For any realization of the shocks, the systematic component
of the weighted instrument, $E_L^{1/2}Pg$, lies in the
column space of $E_L^{1/2}P$. When $P$ has rank $r$,
projecting the weighted instrument onto the orthogonal
complement of this $r$-dimensional space eliminates its
systematic component. When $P$ is approximately low rank,
we instead remove the dominant directions of systematic
exposure variation. Since $P$ is unobserved, we estimate
these directions using the leading left singular vectors
of the observed weighted share matrix.
Define
\[
S_e:=E_L^{1/2}S,
\qquad
P_e:=E_L^{1/2}P,
\qquad
\nu_e:=E_L^{1/2}\nu,
\]
so that $S_e=P_e+\nu_e$.
With $d:=\min\{L,N\}$, write
\[
S_e=\sum_{k=1}^{d}\hat\lambda_{k,e}\hat U_{e,k}\hat V_{e,k}',
\qquad 
\hat\lambda_{1,e}\ge\cdots\ge\hat\lambda_{d,e}\ge0.
\]
Let $\lambda_{k,e}$, $U_{e,k}$, and $V_{e,k}$ denote the
corresponding singular values and vectors of $P_e$, with
singular values likewise ordered nonincreasingly.
For a fixed $r<d$, let $U_e^{(r)}$ and $V_e^{(r)}$
collect the leading $r$ left and right singular vectors
of $P_e$, respectively, and let $\hat U_e^{(r)}$ and
$\hat V_e^{(r)}$ denote their sample counterparts.
We choose ordered SVDs measurably as functions
of $P_e$ and $S_e$, respectively, and use the
same singular vectors at all truncation ranks.
With $z_e:=E_L^{1/2}z$, define the spectrally residualized
instrument as
\begin{equation}
    z^{\sr,e}
    :=
    E_L^{-1/2}
    \left[I_L-\hat U_e^{(r)}
    (\hat U_e^{(r)})'\right]z_e.
    \label{eq:denoised-instrument-polished}
\end{equation}
We refer to this procedure as \emph{spectral residualization}
($\sr$) because it removes the component of the weighted
instrument that lies in the estimated leading exposure space.

Under Assumption~\ref{ass:weighted-shocks-errors}(i),
\eqref{eq:conventional-iv-variance} and the sample SVD give
\begin{equation}
\label{eq:denoised-variance-gain}
\begin{aligned}
&\operatorname{Var}(z'E_L\varepsilon^\perp\mid\mathcal G_L)
-\operatorname{Var}\bigl((z^{\sr,e})'E_L\varepsilon^\perp
\mid\mathcal G_L\bigr)
=\sigma_g^2\sum_{k=1}^{r}\hat\lambda_{k,e}^2
\bigl(\hat U_{e,k}'\varepsilon_e^\perp\bigr)^2\ge0,
\end{aligned}
\end{equation}
where $\varepsilon_e^\perp:=E_L^{1/2}\varepsilon^\perp$.
Thus, spectral residualization weakly reduces the conditional
variance of the IV numerator, with larger gains when
structural errors are more strongly aligned with the
dominant exposure directions. 
However, residualization
may also weaken the first stage, so this variance reduction
alone does not guarantee faster convergence.

We next characterize the sampling variation that
remains after spectral residualization. Define the
idiosyncratic exposure concentration as
\[
0<\rho_L^e
:=
\sum_{n=1}^N\sum_{\ell=1}^L
e_\ell^2\mathbb E[\nu_{\ell n}^2]
<\infty.
\]
This quantity measures the exposure variation specific
to individual unit--shock pairs.
The following assumption controls the concentration
of idiosyncratic exposures, the accuracy of the
rank-$r$ approximation to $P_e$, and the estimation
of its leading singular spaces.

\begin{assumption}
\label{ass:weighted-denoising}
The following conditions hold.

\begin{enumerate}[(i)]

    \item
Idiosyncratic exposure concentration satisfies
$\rho_L^e=o(\kappa_L^2)$.

\item No single shock or unit dominates, in the sense that
\[
\max_{n\le N}
\frac{\sum_\ell e_\ell^2\mathbb E[\nu_{\ell n}^2]}
{\rho_L^e}\to 0,
\qquad
\max_{\ell\le L}
\frac{e_\ell^2\sum_n\mathbb E[\nu_{\ell n}^2]}
{\rho_L^e}\to 0.
\]

\item For some $C_s<\infty$, uniformly in $\ell,n,L$,
\[
\begin{aligned}
\mathbb E\!\left[
\left(\sum_\ell e_\ell^2\nu_{\ell n}^2\right)^2
\right]
&\leq C_s
\left(\sum_\ell e_\ell^2
\mathbb E[\nu_{\ell n}^2]\right)^2,
\qquad
\mathbb E\!\left[
\left(\sum_n\nu_{\ell n}^2\right)^2
\right]
\leq C_s
\left(\sum_n\mathbb E[\nu_{\ell n}^2]\right)^2.
\end{aligned}
\]

    \item The low-rank approximation error satisfies $\lambda_{r+1,e}^2
    =
    o_p(\rho_{L}^e)$.

    \item
The perturbation is negligible relative to
the spectral gap,
\[
\Delta_{e,L}
:=
\lambda_{r,e}-\lambda_{r+1,e}>0,
\qquad
\frac{\|\nu_e\|_{\mathrm{op}}}{\Delta_{e,L}}
=o_p(1).
\]

\item The structural errors satisfy $\sup_L \sum_{\ell=1}^L
    e_\ell \mathbb E[\varepsilon_\ell^2]
    < \infty$.

\item The fitted component of the structural error satisfies
\[
    \left\|
    \left[I_L-U_e^{(r)}(U_e^{(r)})'\right]
    E_L^{1/2}(\varepsilon-\varepsilon^\perp)
    \right\|=o_p(1).
\]
\end{enumerate}
\end{assumption}

Assumption \ref{ass:weighted-denoising}(i) parallels Assumption \ref{ass:weighted-exposure-concentration}(i), with idiosyncratic exposure concentration replacing
aggregate exposure concentration.
Assumptions~\ref{ass:weighted-denoising}(ii)--(iii)
rule out dominant shocks and units and impose moment
bounds on idiosyncratic exposures. Together with
Assumption~\ref{ass:weighted-shocks-errors}(v), they imply concentration of the
corresponding exposure measure.
Assumption~\ref{ass:weighted-denoising}(iv) allows
$P_e$ to have full rank, provided that it admits a
sufficiently accurate rank-$r$ approximation in
operator norm. 
Assumption~\ref{ass:weighted-denoising}(v) requires the perturbation to be negligible
relative to the spectral gap, ensuring consistent
estimation of the leading singular spaces of $P_e$.
To quantify the estimation errors, write $\Pi_W:=WW'$ and $M_W:=I-\Pi_W$ for any matrix $W$ with orthonormal columns, and define
\begin{equation}
\label{eq:delta_U_V}
\delta_{U,e}
:=\|M_{\hat U_e^{(r)}}U_e^{(r)}\|_{\mathrm{op}},
\qquad
\delta_{V,e}
:=\|M_{\hat V_e^{(r)}}V_e^{(r)}\|_{\mathrm{op}}.
\end{equation}
Assumption~\ref{ass:weighted-denoising}(vi) replaces Assumption~\ref{ass:weighted-shocks-errors}(ii) with a
weaker weighted second-moment condition.
Under Assumption~\ref{ass:weighted-controls}(ii), Assumption~\ref{ass:weighted-denoising}(vii) relaxes
Assumption~\ref{ass:weighted-controls}(iii) by allowing the controls to explain
a nonnegligible component of the structural error,
provided that this component lies asymptotically in
the leading left singular space of $P_e$ in weighted
coordinates.
Conditions~\ref{cond:fourth-cumulant} and~\ref{cond:share} in Appendix~\ref{append:notaion} impose additional
moment and exposure restrictions.

The spectrally residualized SSIV estimator is
\begin{align}
\hat\beta_{\sr,e}
=
\frac{(z^{\sr,e})'E_Ly^\perp}
{(z^{\sr,e})'E_Lx^\perp}.
\label{eq:beta_dniv}
\end{align}
Let $\hat\varepsilon^{\sr}
:=y^\perp-x^\perp\hat\beta_{\sr,e}$.
For inference, we apply the same spectral projection
to the weighted regression residuals and define
\[
\hat\eta:=E_L^{-1/2}
\bigl(I_L-\hat U_e^{(r)}(\hat U_e^{(r)})'\bigr)
E_L^{1/2}\hat\varepsilon^{\sr}.
\]
To accommodate both shock specifications, we define
the variance estimator as a function of a shock vector
$a=(a_1,\ldots,a_N)'\in\mathbb R^N$,
\begin{equation}
\Vest_{\sr,e}(a)
:=
\frac{
\displaystyle\sum_{n=1}^N a_n^2
\left(
\sum_{\ell=1}^L e_\ell s_{\ell n}
\hat\eta_\ell
\right)^2
}{
\left((z^{\sr,e})'E_Lx^\perp\right)^2
}.
\label{eq:variance-dn}
\end{equation}
We state the following theorem for exogenous shocks,
with inference based on $\Vest_{\sr,e}(g)$.\footnote{
When $m$ is known, the same results hold with $g$ and
$\sigma_g^2$ replaced by $g^{\re}=g-m$ and
$\sigma_{\re}^2$, respectively, provided that $g^{\re}$
satisfies Assumption~\ref{ass:weighted-shocks-errors}(i) conditional on
$\sigma(\mathcal H_L,\varepsilon)$.}

\begin{theorem}\label{thm:weighted-dniv-controls}
Suppose that ${(z^{\sr,e})'E_Lx^\perp/\kappa_L}
\xrightarrow{p}Q_{zx,e}^{\sr}\neq0$.
Under Assumptions~\ref{ass:weighted-shocks-errors}(i), (v),
\ref{ass:weighted-controls}(ii),
\ref{ass:weighted-denoising}(i), (iv), (vi),
and Condition~\ref{cond:share}(ii)--(iii),
\[
\hat\beta_{\sr,e}-\beta
=O_p\!\left(\frac{\sqrt{\rho_L^e}}{\kappa_L}\right)=o_p(1).
\]
Suppose additionally that
Assumptions~\ref{ass:weighted-shocks-errors}(iii),
\ref{ass:weighted-denoising}(ii)--(iii), (v), (vii),
and Conditions~\ref{cond:fourth-cumulant}
and~\ref{cond:share}(i), (iv) hold, with
Condition~\ref{cond:share}(v) also imposed when
$\Gamma_L\not\equiv0$.
If $Q_{B,C,e,L}$ in \eqref{eq:QBCeL} satisfies
$Q_{B,C,e,L}\xrightarrow{p}Q_{B,C,e}\in(0,\infty)$, then
\[
\frac{\kappa_L}{\sqrt{\rho_L^e}}
(\hat\beta_{\sr,e}-\beta)
\xrightarrow{d}
N\!\left(
0,\frac{\sigma_g^2Q_{B,C,e}}{(Q_{zx,e}^{\sr})^2}
\right).
\]
If Assumption~\ref{ass:weighted-shocks-errors}(iv) and Condition \ref{cond:share}(vi) also hold, then
\[
\frac{\kappa_L^2}{\rho_L^e}\Vest_{\sr,e}(g)
\xrightarrow{p}
\frac{\sigma_g^2Q_{B,C,e}}{(Q_{zx,e}^{\sr})^2},
\qquad
\frac{\hat\beta_{\sr,e}-\beta}{\sqrt{\Vest_{\sr,e}(g)}}
\xrightarrow{d}N(0,1),
\]
where $\Vest_{\sr,e}(g)$ is given by
\eqref{eq:variance-dn} with $a=g$.
\end{theorem}

The convergence rate of residualized SSIV depends on
idiosyncratic exposure concentration and the first-stage scale.
Under Assumption~\ref{ass:weighted-shocks-errors}(v),
the decomposition $s_{\ell n}=p_{\ell n}+\nu_{\ell n}$ implies
\[
    r_L^e
    =
    \rho_L^e+
    \sum_{n=1}^N
    \mathbb E\left[
    \left(\sum_{\ell=1}^L e_\ell p_{\ell n}\right)^2
    \right]
    \geq \rho_L^e.
\]
Thus, when Theorems~\ref{thm:weighted-ssiv-controls}
and~\ref{thm:weighted-dniv-controls} yield nondegenerate
asymptotic normal limits under the same first-stage
normalization $\kappa_L$, residualized SSIV converges
strictly faster if $\rho_L^e=o(r_L^e)$.
More generally, Theorem~\ref{thm:weighted-dniv-controls}
allows for consistent estimation even when
$r_L^e/\kappa_L^2$ does not vanish. Spectral
residualization can therefore restore consistency when
fluctuations along the leading exposure directions
render conventional SSIV inconsistent.

These gains depend on the strength of the residualized
first stage. When $r_L^e=o(\kappa_L^2)$,
Proposition~\ref{prop:first_stage_preservation} provides
conditions under which residualization preserves the
nonzero limit of the normalized conventional first-stage
moment. For a linear first-stage model,
Proposition~\ref{prop:dn-original-signal} provides conditions
under which the residualized first-stage moment concentrates
around the conventional conditional first-stage signal,
even when the conventional sample first-stage moment
fails to concentrate.
Appendix~\ref{sec:ssiv-complete-shares} extends the
analysis to row-normalized shares under alternative
conditions on the underlying raw exposures, leaving
the estimator and variance estimator unchanged.

\begin{remark}

Our approach is related to the residualization step in \citet{BorusyakHull2025}, who consider removing variation associated with observed or latent confounders from formula instruments. Spectral residualization offers a feasible way to remove leading latent exposure directions using the observed share matrix. In Section~\ref{sec:dniv_endo}, we exploit an
equivalent shock-level representation of the same
projection to address shock endogeneity.

\end{remark}

\subsection{Endogenous Shocks} \label{sec:dniv_endo}
We now consider endogenous shocks when the conditional
shock means $m_n=\mathbb E[g_n\mid v_n]$ are unknown.
Since the latent characteristics governing these
means also shape exposure shares, the observed share
matrix may contain information about $m$. We exploit
this information through the same spectral
residualization procedure developed in Section~\ref{sec:dniv_exo}.

Define the projected shocks as 
\[
\hat g^{\sr}:=\bigl[I_N-\hat V_e^{(r)}(\hat V_e^{(r)})'\bigr]g.
\]
By the shift-share structure and the SVD of $S_e$,
the residualized instrument admits two equivalent
representations,
\[
z^{\sr,e}
=E_L^{-1/2}
\bigl[I_L-\hat U_e^{(r)}(\hat U_e^{(r)})'\bigr]
E_L^{1/2}Sg
=S\hat g^{\sr}.
\]
Thus, projecting the weighted instrument onto the
orthogonal complement of the leading left singular
space of $S_e$ is equivalent to projecting the shocks
onto the orthogonal complement of the corresponding
right singular space.

Recall the decomposition $g=m+g^{\re}$ from
Section~\ref{sec:identification}. Let $a_L:=M_{\hat V_e^{(r)}}m$ denote
the predictable shock component remaining after
projection. The residualized IV numerator satisfies
\[
    (z^{\sr,e})'E_L\varepsilon^\perp
    =
    (g^{\re})'M_{\hat V_e^{(r)}}S'E_L\varepsilon^\perp
    +a_L'S'E_L\varepsilon^\perp.
\]
The first term is the residualized IV numerator
based on recentered shocks. The second captures
the remaining contribution of shock endogeneity.
If $m$ lies in the span of $\hat V_e^{(r)}$, then
$a_L=0$, and spectral residualization yields the
same instrument for the original and recentered
shocks. First-order equivalence does not require exact alignment.
More generally, under the conditions of
Theorem~\ref{thm:weighted-dniv-controls} for the
recentered estimator, first-order equivalence holds if
\begin{equation}
\label{eq:negligible-shock-mean}
a_L'S'E_L\varepsilon^\perp=o_p(\sqrt{\rho_L^e})
\end{equation}
and both normalized first-stage moments converge in
probability to the same nonzero limit.

To derive sufficient conditions for this restriction,
recall that $h=\mathbb E[\varepsilon\mid\mathcal H_L]$
and $\xi=\varepsilon-h$. We decompose the remaining
contribution of shock endogeneity as
\[
a_L'S'E_L\varepsilon^\perp
=a_L'S'E_Lh^\perp+a_L'S'E_L\xi^\perp.
\]
The first term captures the interaction between the
conditional means of shocks and structural errors.
The second term has conditional mean zero given
$\mathcal H_L$ and can be controlled through its
conditional variance.
To bound the first term, we examine how well the
leading right and left singular spaces of $P_e$
capture the conditional shock and error means,
respectively. 
Let $C_e:=E_L^{1/2}C$ and define the residual maker
in weighted coordinates as
\[
M_C:=I_L-C_e(C_e'C_e)^{-1}C_e'
=E_L^{1/2}M_C^e E_L^{-1/2}.
\]
With $h_{C,e}:=M_C E_L^{1/2}h$, consider the
orthogonal decompositions
\[
m=V_e^{(r)}\mu_m+r_g,
\qquad
h_{C,e}=U_e^{(r)}\mu_{h,e}+r_{h,e},
\]
where $r_g$ and $r_{h,e}$ are orthogonal to the
corresponding singular spaces.
Even when both conditional means lie entirely in their
respective population singular spaces, estimation errors
may leave part of each mean after projection. Using
\eqref{eq:delta_U_V} and the triangle inequality, we obtain
\[
\begin{aligned}
\|M_{\hat U_e^{(r)}}h_{C,e}\|
&\le \delta_{U,e}\|\mu_{h,e}\|+\|r_{h,e}\|
=:A_{h,L},\\
\|M_{\hat V_e^{(r)}}m\|
&\le \delta_{V,e}\|\mu_m\|+\|r_g\|
=:A_{m,L}.
\end{aligned}
\]
These bounds capture both imperfect alignment
of the conditional means with the population
singular spaces and errors in estimating these spaces.
Let $\tilde S_e:=M_{\hat U_e^{(r)}}S_e
=S_eM_{\hat V_e^{(r)}}$ denote the residualized
weighted share matrix. Since
$\|\tilde S_e\|_{\mathrm{op}}=\hat\lambda_{r+1,e}$,
the preceding bounds and Weyl's inequality imply
\[
|a_L'S'E_LM_C^e h|
=|h_{C,e}'\tilde S_e m|
\le (\lambda_{r+1,e}+\|\nu_e\|_{\mathrm{op}})
A_{h,L}A_{m,L}.
\]
This bound controls the remaining predictable component
of the residualized IV moment. The following assumption
requires this component to be asymptotically negligible
and imposes additional conditions on the stochastic
variation arising from the recentered shocks.
Let $e_{\max,L}=\max_{\ell\le L}e_\ell$.

\begin{assumption}
\label{ass:endog-mu-r}
\begin{enumerate}[(i)]
  Suppose the following conditions hold.
\renewcommand{\labelenumi}{(\roman{enumi})}

\item Conditional on $\mathcal H_L^+:=\sigma(\mathcal H_L,\varepsilon)$,
the recentered shocks are independent with
\begin{equation}
\label{eq:t3-recentered-law}
\begin{gathered}
\E[g_n^{\re}\mid\mathcal H_L^+]=0,\qquad
\E[(g_n^{\re})^2\mid\mathcal H_L^+]=\sigma_{\re}^2\in(0,\infty),\\
\sup_{n,L}\E[(g_n^{\re})^4\mid\mathcal H_L^+]
\le K_{\re}<\infty.
\end{gathered}
\end{equation}

\item The following rate conditions hold.
\begin{equation}
    (\lambda_{r+1,e}+\|\nu_e\|_{\mathrm{op}})
    A_{h,L}A_{m,L}=o_p(\sqrt{\rho_L^e}),
    \label{eq:delta_UV_r}
\end{equation}
\begin{equation}
A_{m,L}^2
\left[
 e_{\max,L}
 \bigl(\lambda_{r+1,e}+\|\nu_e\|_{\mathrm{op}}\bigr)^2
 +
 \bigl\|\Gamma_L^{1/2}S_e'M_C\tilde S_e
 \bigr\|_{\mathrm{op}}^2
\right]
=o_p(\rho_L^e).
    \label{eq:e_delta_V_r}
\end{equation}
\end{enumerate}
\end{assumption}
Assumption~\ref{ass:endog-mu-r}(i) imposes the shock
restrictions of Assumption~\ref{ass:weighted-shocks-errors}(i)
on the recentered shocks conditional on $\mathcal H_L^+$.
The enlarged information set includes the latent
shock-level characteristics that determine the
conditional shock means.
Together with Assumption~\ref{ass:weighted-shocks-errors}(iii),
Assumption~\ref{ass:endog-mu-r} (ii) ensures \eqref{eq:negligible-shock-mean}.

We construct the residualized IV estimator and
projected residuals as in Section~\ref{sec:dniv_exo}. For inference,
we evaluate
\eqref{eq:variance-dn} at the projected shocks, yielding
$\Vest_{\sr,e}(\hat g^{\sr})$.
\begin{theorem}
\label{thm:Weighted_denoised_SSIV with_endogenous_shocks}
Suppose Assumptions~\ref{ass:weighted-shocks-errors}(iii) and \ref{ass:weighted-shocks-errors}(v) hold.
Let $\hat Q_{zx,e,L}
:=
(z^{\sr,e})'E_Lx^\perp$.
Suppose that $\frac{1}{\kappa_L} \hat Q_{zx,e,L}
\xrightarrow{p} Q_{zx,e}^{\sr}\neq0$.
Under Assumptions~\ref{ass:weighted-controls}(ii),
\ref{ass:weighted-denoising}(i), \ref{ass:weighted-denoising}(iv), \ref{ass:weighted-denoising}(vi),
\ref{ass:endog-mu-r}(i)--(ii),
and Condition~\ref{cond:share}(ii)--(iii),
\[
\hat\beta_{\textsc{sr},e}-\beta
=O_p\!\left(\frac{\sqrt{\rho_L^e}}{\kappa_L} \right)=o_p(1).
\]
Suppose additionally that
Assumptions \ref{ass:weighted-denoising}(ii)--(iii), \ref{ass:weighted-denoising}(v) and \ref{ass:weighted-denoising}(vii),
and Conditions~\ref{cond:fourth-cumulant}
and~\ref{cond:share}(i), (iv) hold, with
Condition~\ref{cond:share}(v) also imposed when
$\Gamma_L\not\equiv0$.
If $Q_{B,C,e,L}$ in \eqref{eq:QBCeL} satisfies
$Q_{B,C,e,L}\xrightarrow{p}Q_{B,C,e}\in(0,\infty)$, then
\[
\frac{\kappa_L}{\sqrt{\rho_L^e}}
(\hat\beta_{\sr,e}-\beta)
\xrightarrow{d}
\mathcal N\!\left(
0,\frac{\sigma_{\re}^2Q_{B,C,e}}
       {(Q_{zx,e}^{\textsc{sr}})^2}
\right).
\]
If Assumption~\ref{ass:weighted-shocks-errors}(iv) and Condition \ref{cond:share}(vi) also hold, then
\[
\frac{\kappa_L^2}{\rho_L^e}\Vest_{\textsc{sr},e}(\hat g^{\sr})
\xrightarrow{p}
\frac{\sigma_{\re}^2Q_{B,C,e}}
     {(Q_{zx,e}^{\textsc{sr}})^2},
\qquad
\frac{\hat\beta_{\textsc{sr},e}-\beta}
     {\sqrt{\Vest_{\textsc{sr},e}(\hat g^{\textsc{sr}})}}
\xrightarrow{d}\mathcal N(0,1),
\]
where $\Vest_{\sr,e}(\hat g^{\sr})$
is given by \eqref{eq:variance-dn} with
$a=\hat g^{\sr}$.
\end{theorem}

Theorem~\ref{thm:Weighted_denoised_SSIV with_endogenous_shocks}
extends the results of Theorem~\ref{thm:weighted-dniv-controls}
to endogenous shocks. Under the stated alignment and
approximation conditions, the contribution of shock
endogeneity to the IV moment is asymptotically negligible.
The estimation error remains of order
$O_p(\sqrt{\rho_L^e}/\kappa_L)$, with $\sigma_{\re}^2$
replacing $\sigma_g^2$ in the asymptotic variance.
These results highlight two complementary roles of
spectral residualization. Under exogenous shocks,
removing dominant exposure directions can reduce
sampling variation. Under endogenous shocks, the same
projection can also mitigate shock endogeneity without
requiring researchers to observe the latent shock-level
characteristics or directly estimate the conditional
shock means.

The variance estimators in Sections~\ref{sec:dniv_exo} and~\ref{sec:dniv_endo} differ only in their use of original or projected shocks. The following corollary establishes their asymptotic equivalence under exogenous shocks.

\begin{corollary}
\label{cor:variance-equivalence}
Under the conditions for feasible inference in
Theorem~\ref{thm:weighted-dniv-controls},
\[
\frac{\kappa_L^2}{\rho_L^e}
\left\{
\Vest_{\sr,e}(\hat g^{\sr})
-\Vest_{\sr,e}(g)
\right\}
=o_p(1),
\qquad
\frac{\Vest_{\sr,e}(\hat g^{\sr})}
{\Vest_{\sr,e}(g)}
\xrightarrow{p}1.
\]
\end{corollary}

Together, Theorem~\ref{thm:Weighted_denoised_SSIV with_endogenous_shocks}
and Corollary~\ref{cor:variance-equivalence} justify
a unified procedure for estimation and inference under
both shock specifications. Researchers can use the same
residualized instrument $z^{\sr,e}$ and variance estimator
$\Vest_{\sr,e}(\hat g^{\sr})$ without determining
a priori whether shocks are exogenous.

\begin{remark}
Our analysis focuses on SVD because it yields
equivalent unit- and shock-level representations
of spectral residualization. Nonnegative matrix
factorization (NNMF) exploits the nonnegativity
of exposure shares and may yield more interpretable
latent components. Since NNMF generally lacks this
projection identity, our theoretical results do not
directly extend to it. We compare the two methods
in Sections~\ref{sec:simulations}
and~\ref{sec:application}.
\end{remark}

\section{Simulations}
\label{sec:simulations}
We conduct Monte Carlo simulations to compare the
finite-sample performance of conventional SSIV
and residualized SSIV based on SVD and NNMF.
We examine whether residualization reduces variance
under exogenous shocks and bias under endogenous
shocks. For each shock specification, we consider two models of systematic exposure variation and vary the expected fraction of nonzero exposure shares within each model.

We consider economies with $L\in\{400,800\}$
locations and $N=L/4$ industries. The exposure
shares are generated as
\[
    s_{\ell n}=\frac{A_{\ell n}}{\sqrt{Nq}},
    \qquad
    A_{\ell n}=B_{\ell n}W_{\ell n},
\]
where $B_{\ell n}\sim\operatorname{Bernoulli}(\pi_{\ell n})$
determines whether location $\ell$ is exposed to
industry $n$, and $W_{\ell n}\sim U(0.1,1.9)$
determines the exposure intensity. We consider
two specifications for the exposure probabilities,
\begin{align*}
\text{Model 1:}\quad
\pi_{\ell n}
&=q(1+0.9u_\ell v_n), \\
\text{Model 2:}\quad
\pi_{\ell n}
&=q(1+0.9u_\ell v_n)
  [1+0.6\sin(7a_\ell b_n)],
\end{align*}
where $u_\ell=\tau^{u}_\ell r_\ell$ and $v_n=\tau^{v}_n d_n$.
The variables $\tau^{u}_\ell$ and $\tau^{v}_n$ take values
in $\{-1,1\}$ with equal probability, and
$r_\ell,d_n\sim U(0.8,1)$. 
Model~1 yields a systematic share matrix of rank two.
In Model~2, we additionally
draw $a_\ell,b_n\sim U(-1,1)$.
Model~2 introduces nonlinear interactions between
unit- and shock-level characteristics,
generating a generally full-rank systematic share
matrix. This allows us to assess the robustness of
spectral residualization to departures from exact
low rank.\footnote{In Model 2, the latent unit and shock
characteristics in \eqref{eq:share-decomposition} are $(u_\ell,a_\ell)$
and $(v_n,b_n)$, respectively. Thus $p_{\ell n}
=
\mathbb E[s_{\ell n}\mid u_\ell,a_\ell,v_n,b_n]$
includes the nonlinear interaction.}
We vary the density of the exposure matrix, measured
by the expected fraction of nonzero shares, by setting
\[
q=
\begin{cases}
    0.3, & \text{dense shares},\\
    0.08(L/400)^{-1/3}, & \text{sparse shares}.
\end{cases}
\]
Under both models, aggregate exposure concentration
satisfies $r_L^e=q+(1.27-q)\sum_{\ell=1}^L e_\ell^2$.
Thus, aggregate exposure concentration remains
nonvanishing in the dense design and declines with
the number of locations in the sparse design.

We construct the shift-share instrument as
$z_\ell=\sum_{n=1}^N s_{\ell n}g_n$, where $g_n = t_n + \theta(1+v_n)$ with $\qquad t_n\sim N(0,1)$.
We set $\theta=0$ for exogenous shocks and
$\theta=3/4$ for endogenous shocks. In the latter
case, the conditional shock mean
$m_n=\theta(1+v_n)$ depends on the same latent
industry characteristic that shapes exposure shares.

To generate first-stage relevance, define
\[
    \zeta_n=
    \frac{t_n+\frac12(t_n^2-1)}{\sqrt{3/2}}.
\]
The endogenous regressor is generated as
\[
    x_\ell=
    2\frac{\sum_{n=1}^N A_{\ell n}\zeta_n}
    {\sqrt{\max\{\sum_{n=1}^N A_{\ell n},1\}}}
    +2u_\ell+\frac12\eta_\ell+\frac12\psi_\ell,
\]
where $\eta_\ell,\psi_\ell\sim N(0,1)$.
The outcome satisfies
\[
\begin{aligned}
    y_\ell &= 1+\beta x_\ell+c_\ell+\varepsilon_\ell,\\
    \varepsilon_\ell
    &=u_\ell+\eta_\ell+\sum_{n=1}^N s_{\ell n}\delta_n,
\end{aligned}
\]
where $\beta=2$ and $c_\ell,\delta_n\sim N(0,1)$.
The common components $u_\ell$ and $\eta_\ell$
generate regressor endogeneity, while the dependence
of $\zeta_n$ and $g_n$ on $t_n$ generates first-stage
relevance. The industry-level disturbances $\delta_n$
induce correlation in structural errors across
locations exposed to the same industries. This
covariance structure satisfies Assumption~\ref{ass:weighted-shocks-errors}(iii)
with $\Sigma_{0,L}=I_L$ and $\Gamma_L=I_N$.

For each sample size, we draw location weights $e_\ell$ from $U(0,1)$, normalize them to sum to one, and hold
them fixed across simulation designs and replications.
All primitive random variables are drawn independently,
with the exposure indicators drawn independently
conditional on the latent characteristics.

We compare conventional SSIV with two residualized
estimators based on SVD and NNMF. For SVD, we follow
the procedure in Section~\ref{sec:dniv_exo}. For NNMF, we obtain a rank-$r$ nonnegative factorization of the weighted share matrix $S_e$ and project the weighted instrument onto the orthogonal complement of the column space of the estimated left factor matrix.
For inference, we use \eqref{eq:variance-dn} with
$a$ obtained by projecting $g$ onto the orthogonal
complement of the span of the estimated shock-side
factors. We apply the same left projection to the
weighted regression residuals as to the weighted
instrument.
We set $r=3$ for both methods throughout. 
In Model~1,
the systematic share matrix has rank two, allowing
us to examine robustness to mild rank overestimation.\footnote{
Since $h_\ell=u_\ell$, the weighted conditional error
mean lies in the leading two-dimensional left singular
space of $P_e$. Thus, the additional alignment condition
in Corollary~\ref{cor:rank-overestimation} holds,
accommodating our choice of $r=3$.}
In Model~2, the nonlinear component generates a
nonnegligible rank-three approximation error, allowing
us to assess robustness to departures from
Assumption~\ref{ass:weighted-denoising}(iv).
For each model, we consider four designs combining
exogenous or endogenous shocks with sparse or dense
exposure shares. We conduct 5,000 Monte Carlo
replications for each design and sample size.
Tables~\ref{tab:sim_linear} and~\ref{tab:sim_nonlinear} report the results for Models~1 and~2, respectively. For each estimator, we report
the Monte Carlo mean and standard deviation, the
average estimated standard error, and the empirical
coverage of nominal 95\% confidence intervals.
We compare the proposed inference procedure with
conventional heteroskedasticity-robust 2SLS inference.

Several patterns emerge. First, under exogenous shocks,
residualization substantially reduces the dispersion of the
estimates across replications, particularly when exposure
shares are dense. In Model~1 with $L=400$, the Monte Carlo
standard deviation of conventional SSIV increases from
0.163 under sparse shares to 2.015 under dense shares.
The corresponding standard deviations after SVD
residualization are 0.092 and 0.088, respectively.
Although aggregate exposure concentration differs
substantially across the two designs, idiosyncratic
exposure concentration is of the same asymptotic order
in both. This pattern is consistent with our theoretical
finding that, for a given first-stage scale, the convergence
rate of residualized SSIV is governed by idiosyncratic
exposure concentration.

Second, under endogenous shocks, the Monte Carlo means of the residualized estimators are substantially closer to the true value than those of conventional SSIV. In Model~1 with $L=400$,
SVD residualization reduces the Monte Carlo mean
from 2.295 to 2.029 under sparse shares and from
2.464 to 2.002 under dense shares, relative to the
true value of 2. As $L$ increases to 800, the Monte Carlo means of
conventional SSIV remain substantially above the true
parameter, while those of the residualized estimators
remain close to it. This pattern is consistent with the
mechanism in Section~\ref{sec:dniv_endo}, whereby spectral projection attenuates the contribution of the conditional shock means to the IV moment.

Third, the proposed standard errors generally track
the Monte Carlo standard deviations of the
residualized estimators closely. Across both models,
coverage rates range from 91.3\% to 94.3\% for
$L=400$ and from 93.4\% to 95.1\% for $L=800$.
For both residualized estimators, conventional
heteroskedasticity-robust standard errors systematically
understate the dispersion of the estimates, with coverage
rates below 89\% across all designs.
Under endogenous shocks, conventional SSIV also
exhibits severe undercoverage.

Finally, the gains from residualization persist
under the nonlinear full-rank specification of
Model~2. SVD and NNMF deliver remarkably similar
finite-sample performance. Across all designs,
their reported Monte Carlo standard deviations
differ by at most 0.001 and their coverage rates
under the proposed inference procedure by at most
0.3 percentage points.

\begin{sidewaystable}[p]
\centering
\setlength{\tabcolsep}{4pt} 

\caption{Simulation Results: Exact Rank-Two Model}
\label{tab:sim_linear}
\footnotesize

\begin{tabular}{l*{12}{r}}
\toprule
& \multicolumn{6}{c}{Exogenous Shocks}
& \multicolumn{6}{c}{Endogenous Shocks} \\
\cmidrule(lr){2-7}\cmidrule(lr){8-13}
& \multicolumn{3}{c}{Sparse Shares}
& \multicolumn{3}{c}{Dense Shares}
& \multicolumn{3}{c}{Sparse Shares}
& \multicolumn{3}{c}{Dense Shares} \\
\cmidrule(lr){2-4}\cmidrule(lr){5-7}
\cmidrule(lr){8-10}\cmidrule(lr){11-13}
& SSIV & SVD & NNMF
& SSIV & SVD & NNMF
& SSIV & SVD & NNMF
& SSIV & SVD & NNMF \\
\midrule

\multicolumn{13}{l}{\textit{Panel A. $L=400$, $N = 100$}} \\
\addlinespace[4pt]

True Coef.
& 2.000 & 2.000 & 2.000
& 2.000 & 2.000 & 2.000
& 2.000 & 2.000 & 2.000
& 2.000 & 2.000 & 2.000 \\

Mean estimate 
& 1.974 & 1.999 & 1.999
& 1.822 & 1.999 & 1.999
& 2.295 & 2.029 & 2.028
& 2.464 & 2.002 & 2.000 \\

Monte Carlo SD
& 0.163 & 0.092 & 0.092
& 2.015 & 0.088 & 0.088
& 0.109 & 0.089 & 0.090
& 1.541 & 0.088 & 0.088 \\

Proposed SE
& 0.153 & 0.087 & 0.087
& 2.534 & 0.085 & 0.085
& 0.053 & 0.082 & 0.082
& 0.473 & 0.084 & 0.084 \\

Proposed coverage
& 0.927 & 0.938 & 0.939
& 0.861 & 0.943 & 0.942
& 0.021 & 0.913 & 0.914
& 0.027 & 0.940 & 0.940 \\

Robust SE
& 0.067 & 0.064 & 0.064
& 0.557 & 0.069 & 0.069
& 0.041 & 0.061 & 0.061
& 0.291 & 0.069 & 0.070 \\

Robust coverage
& 0.616 & 0.835 & 0.836
& 0.416 & 0.875 & 0.876
& 0.016 & 0.789 & 0.791
& 0.037 & 0.872 & 0.878 \\

\addlinespace[8pt]
\multicolumn{13}{l}{\textit{Panel B. $L=800$, $N=200$}} \\
\addlinespace[4pt]

True Coef.
& 2.000 & 2.000 & 2.000
& 2.000 & 2.000 & 2.000
& 2.000 & 2.000 & 2.000
& 2.000 & 2.000 & 2.000 \\

Mean estimate
& 1.982 & 1.999 & 1.999
& 1.796 & 1.999 & 1.999
& 2.319 & 2.013 & 2.013
& 2.525 & 2.000 & 1.999 \\

Monte Carlo SD
& 0.119 & 0.060 & 0.060
& 4.321 & 0.059 & 0.059
& 0.093 & 0.059 & 0.059
& 0.677 & 0.059 & 0.059 \\

Proposed SE
& 0.114 & 0.058 & 0.058
& 33.957 & 0.058 & 0.058
& 0.034 & 0.057 & 0.057
& 0.059 & 0.058 & 0.058 \\

Proposed coverage
& 0.934 & 0.946 & 0.947
& 0.855 & 0.950 & 0.951
& 0.000 & 0.937 & 0.934
& 0.009 & 0.948 & 0.949 \\

Robust SE
& 0.044 & 0.043 & 0.043
& 3.626 & 0.047 & 0.047
& 0.029 & 0.042 & 0.042
& 0.068 & 0.047 & 0.048 \\

Robust coverage
& 0.558 & 0.846 & 0.848
& 0.316 & 0.878 & 0.881
& 0.000 & 0.830 & 0.833
& 0.022 & 0.878 & 0.880 \\

\bottomrule
\end{tabular}

\caption*{\scriptsize{\textit{Notes.}
Each design is based on 5,000 Monte Carlo replications
with $\beta=2$. SSIV denotes the conventional estimator.
SVD and NNMF denote the residualized estimators
constructed using the corresponding matrix
factorizations with $r=3$. For NNMF, we use the analogous plug-in variance
estimator, whose performance is evaluated numerically. Monte Carlo SD denotes
the empirical standard deviation of the estimates.
Proposed SE and Robust SE report the average standard
errors based on the proposed variance estimator and
conventional heteroskedasticity-robust 2SLS inference,
respectively. Coverage rates refer to nominal 95\%
confidence intervals.}}
\end{sidewaystable}

\begin{sidewaystable}[p]
\centering
\caption{Simulation Results: Nonlinear Full-Rank Model}
\label{tab:sim_nonlinear}
\setlength{\tabcolsep}{4pt} 
\footnotesize

\begin{tabular}{l*{12}{r}}
\toprule
& \multicolumn{6}{c}{Exogenous Shocks}
& \multicolumn{6}{c}{Endogenous Shocks} \\
\cmidrule(lr){2-7}\cmidrule(lr){8-13}
& \multicolumn{3}{c}{Sparse Shares}
& \multicolumn{3}{c}{Dense Shares}
& \multicolumn{3}{c}{Sparse Shares}
& \multicolumn{3}{c}{Dense Shares} \\
\cmidrule(lr){2-4}\cmidrule(lr){5-7}
\cmidrule(lr){8-10}\cmidrule(lr){11-13}
& SSIV & SVD & NNMF
& SSIV & SVD & NNMF
& SSIV & SVD & NNMF
& SSIV & SVD & NNMF \\
\midrule

\multicolumn{13}{l}{\textit{Panel A. $L=400$, $N = 100$}} \\
\addlinespace[4pt]

True Coef.
& 2.000 & 2.000 & 2.000
& 2.000 & 2.000 & 2.000
& 2.000 & 2.000 & 2.000
& 2.000 & 2.000 & 2.000 \\

Mean estimate
& 1.975 & 2.000 & 2.000
& 1.398 & 1.999 & 1.999
& 2.295 & 2.031 & 2.030
& 2.484 & 2.002 & 2.001 \\

Monte Carlo SD
& 0.161 & 0.090 & 0.090
& 33.096 & 0.092 & 0.092
& 0.110 & 0.088 & 0.089
& 1.514 & 0.092 & 0.092 \\

Proposed SE
& 0.153 & 0.087 & 0.087
& 2267.901 & 0.088 & 0.088
& 0.053 & 0.082 & 0.082
& 0.509 & 0.087 & 0.087 \\

Proposed coverage
& 0.927 & 0.940 & 0.939
& 0.861 & 0.940 & 0.941
& 0.023 & 0.914 & 0.915
& 0.027 & 0.938 & 0.936 \\

Robust SE
& 0.067 & 0.064 & 0.064
& 289.137 & 0.070 & 0.070
& 0.041 & 0.061 & 0.061
& 0.364 & 0.070 & 0.071 \\

Robust coverage
& 0.626 & 0.832 & 0.835
& 0.404 & 0.869 & 0.871
& 0.016 & 0.793 & 0.794
& 0.038 & 0.867 & 0.870 \\

\addlinespace[8pt]
\multicolumn{13}{l}{\textit{Panel B. $L=800$, $N=200$}} \\
\addlinespace[4pt]

True Coef.
& 2.000 & 2.000 & 2.000
& 2.000 & 2.000 & 2.000
& 2.000 & 2.000 & 2.000
& 2.000 & 2.000 & 2.000 \\

Mean estimate
& 1.982 & 1.999 & 1.999
& 1.924 & 1.999 & 1.999
& 2.319 & 2.013 & 2.013
& 2.509 & 2.000 & 2.000 \\

Monte Carlo SD
& 0.119 & 0.060 & 0.060
& 2.367 & 0.063 & 0.063
& 0.093 & 0.059 & 0.059
& 1.323 & 0.064 & 0.064 \\

Proposed SE
& 0.115 & 0.058 & 0.058
& 10.507 & 0.062 & 0.062
& 0.034 & 0.057 & 0.057
& 0.857 & 0.062 & 0.062 \\

Proposed coverage
& 0.929 & 0.949 & 0.949
& 0.862 & 0.943 & 0.943
& 0.001 & 0.939 & 0.938
& 0.013 & 0.941 & 0.942 \\

Robust SE
& 0.044 & 0.043 & 0.043
& 1.305 & 0.048 & 0.048
& 0.029 & 0.042 & 0.042
& 0.857 & 0.048 & 0.048 \\

Robust coverage
& 0.571 & 0.842 & 0.842
& 0.307 & 0.858 & 0.859
& 0.001 & 0.817 & 0.821
& 0.023 & 0.857 & 0.860 \\

\bottomrule
\end{tabular}
\caption*{\scriptsize{\textit{Notes.}
Each design is based on 5,000 Monte Carlo replications
with $\beta=2$. SSIV denotes the conventional estimator.
SVD and NNMF denote the residualized estimators
constructed using the corresponding matrix
factorizations with $r=3$. For NNMF, we use the analogous plug-in variance
estimator, whose performance is evaluated numerically. Monte Carlo SD denotes
the empirical standard deviation of the estimates.
Proposed SE and Robust SE report the average standard
errors based on the proposed variance estimator and
conventional heteroskedasticity-robust 2SLS inference,
respectively. Coverage rates refer to nominal 95\%
confidence intervals.}}
\end{sidewaystable}

\section{Empirical Applications} \label{sec:application}
We apply spectral residualization to two empirical settings.
First, we revisit the effects of Chinese import competition on U.S. local labor markets studied by \citet{autor2013china}.
Second, following \citet{adao2019shift}, we estimate the
inverse elasticity of local labor supply using the shift-share instruments of \citet{Bartik1991} and \citet{autor2013china}.

\subsection{Effect of Chinese Import Competition on U.S.\ Labor Market Outcomes}\label{sec:ADH}
We revisit the ADH application using the replication data
of \citet{borusyak2022quasi}. The sample consists of 722
commuting zones and 397 four-digit SIC manufacturing
industries over two periods, 1990--2000 and 2000--2007.
The outcome $y_{\ell t}$ is the change
in the fraction of the working-age population employed
in manufacturing in commuting zone $\ell$ during period $t$.
The endogenous regressor $x_{\ell t}$ measures local exposure to the growth of imports from China in \$1,000 per worker.

The shift-share instrument is
$z_{\ell t}=\sum_n s_{\ell nt}g_{nt}$, where $s_{\ell nt}$ is the ten-year lagged share of manufacturing industry $n$ in total employment in commuting zone $\ell$. The shock $g_{nt}$ measures the growth of imports from China in eight other developed countries in industry $n$.\footnote{Table~\ref{tab:share_summ} reports summary statistics for the exposure shares and shocks.}
All regressions are weighted by the start-of-period population of each commuting zone.

The ADH setting aligns well with our econometric framework. The exposure shares are unlikely to be exogenous. As noted by \cite{borusyak2022quasi}, these shares may be correlated with unobserved local shocks, such as differential automation trends, secular shifts in product demand, or changes in factor prices. In contrast, to the extent that the industry-level shocks are driven by Chinese productivity growth, they may plausibly be viewed as exogenous within each period. The falsification exercises in \cite{borusyak2022quasi} find no statistically significant relationship between the ADH instrument and most candidate confounders, lending support to the assumption of quasi-random shock assignment. Nevertheless, as discussed earlier, the shocks may also be endogenous if persistent industry-level demand shifts influence both historical employment shares and subsequent Chinese export growth. Our residualized approach is designed for both scenarios. It removes the leading latent
exposure component, which reduces sampling variation when the shocks are exogenous and,
under the alignment conditions of Section~\ref{sec:dniv_endo}, also renders the contribution of conditional shock means asymptotically negligible.

We consider the first four specifications in Table~4
of \citet{borusyak2022quasi}, which do not 
include additional industry-level controls.
Table~\ref{tab:adh} reports estimates using the original ADH instrument (Panel~A) and its residualized counterparts based on SVD (Panel~B) and NNMF (Panel~C). For both methods, we decompose the weighted exposure-share matrix separately for each period, setting $r=5$ for 1990--2000 and $r=1$ for 2000--2007. We use the original ADH shocks without demeaning, while imposing a zero-mean restriction on the residualized shocks within each period by including an intercept in the residualization regression. We allow for clustering of shocks at the three-digit SIC level across industries and periods.
This clustering constitutes an empirical extension of
the independent-shock analysis in Section~\ref{sec:denoised ssiv}.
Column~1 replicates the preferred specification of \citet[Table~3, column~6]{autor2013china}, which includes period and Census
division fixed effects, start-of-period covariates,
and the start-of-period manufacturing employment share.
Column~2 replaces the latter with the lagged manufacturing share underlying the instrument. Column~3 further allows the coefficient on the lagged manufacturing share to vary across periods. Column~4 drops the Census division fixed effects and start-of-period covariates.

For the original instrument, our standard errors closely
match those reported by \citet{borusyak2022quasi},
differing by at most 0.001. Both SVD and NNMF
residualization yield smaller standard errors across all
four specifications. Relative to our standard errors for
the original instrument, the reductions range from
8\% to 17\% for SVD and from 1\% to 15\% for NNMF.
SVD consistently yields slightly smaller standard errors
than NNMF, although the two methods perform similarly
overall. These patterns are consistent with our simulation findings. Moreover, 
residualization also affects the point estimates.
Across all four specifications, the estimated effects
remain negative but are smaller in magnitude.
For example, in column~1, the estimated coefficient
changes from $-0.596$ with the original instrument
to $-0.172$ and $-0.159$ with SVD and NNMF
residualization, respectively. 
Despite the reductions in standard errors, the residualized point estimates are much
smaller in magnitude, and the 95\% confidence intervals include zero in all four
specifications.
These results illustrate
the sensitivity of the estimates to the removal
of dominant exposure directions. However, the lack of statistical significance of the residualized estimates does not, by itself, establish whether residualization reduces estimation bias.

\begin{sidewaystable}[p]
\centering
\footnotesize
\setlength{\tabcolsep}{4pt}

\caption{Effect of Chinese import competition on manufacturing employment}
\label{tab:adh}

\begin{tabular}{lcccc}
\toprule
 & (1) & (2) & (3) & (4) \\
\midrule
\textit{Panel A: Original Estimates} & \vspace*{2pt}\\
IV Estimate & -0.596 & -0.489 & -0.267 & -0.314 \\
\cite{borusyak2022quasi} & (0.114) & (0.100) & (0.099) & (0.107) \\
Proposed & (0.115) & (0.100) & (0.100) & (0.107) \vspace*{6pt} \\

\textit{Panel B: SVD Decomposition} & \vspace{2pt}\\
IV Estimate & -0.172 & -0.133 & -0.033 & -0.039 \\
& (0.095) & (0.084) & (0.087) & (0.098) \vspace{6pt}\\

\textit{Panel C: NNMF Decomposition} & \vspace{2pt}\\
IV Estimate & -0.159 & -0.120 & -0.019 & -0.024 \\
& (0.098) & (0.087) & (0.092) & (0.106) \\
\midrule

\multicolumn{5}{l}{\textit{\underline{Regional controls}}} \vspace*{2pt}\\
\cite{autor2013china} controls
    & $\checkmark$ & $\checkmark$ & $\checkmark$ & \\
Start-of-period mfg.\ share
    & $\checkmark$ & & & \\
Lagged mfg.\ share
    & & $\checkmark$ & $\checkmark$ & $\checkmark$ \\
Period-specific lagged mfg.\ share
    & & & $\checkmark$ & $\checkmark$ \\

\midrule

No.\ of region-periods & 1,444 & 1,444 & 1,444 & 1,444 \\
No.\ of industry-periods & 794 & 794 & 794 & 794 \\
\bottomrule
\end{tabular}

\caption*{\footnotesize \textit{Notes:}
This table reports SSIV estimates using the original and residualized instruments from regressions of U.S. regional manufacturing employment growth on the growth of import competition from China. The original estimates use predicted Chinese import growth as an instrument, while Panels B and C use instruments residualized using SVD and NNMF, respectively. The specifications correspond to those in Table 4 of \cite{borusyak2022quasi}. 
For all three instruments, we sum the shock scores across
industries and periods within each three-digit SIC group
before squaring the group totals. For SVD and NNMF,
the shock scores are constructed using regression residuals projected onto the same orthogonal complement used to construct the respective instruments. This clustering procedure extends the independent-shock analysis in Section~\ref{sec:denoised ssiv}.
Column~1 replicates column~6 of Table~3 in \cite{autor2013china} by controlling for period fixed effects, Census division fixed effects, start-of-period conditions (\% college educated, \% foreign-born, \% employment among women, \% employment in routine occupations, and the average offshorability index), and the start-of-period manufacturing share. Column~2 replaces the start-of-period manufacturing shares control with the lagged manufacturing shares underlying the instrument, while column~3 interacts this control with period indicators. Column~4 removes the Census division fixed effects and start-of-period covariates. 
Standard errors are reported in parentheses.
For comparison, Panel~A also reports the standard errors
from \citet[Table~4]{borusyak2022quasi}.
}
\end{sidewaystable}

\subsection{Estimating the Inverse Elasticity of Local Labor Supply}
Following \citet{adao2019shift}, we estimate the inverse elasticity of local labor supply by regressing the change in log mean weekly earnings, $y_{\ell t}$, on the change in the log employment rate, $x_{\ell t}$. 
As in the first application, the sample covers 722 commuting zones over two periods, 1990--2000 and 2000--2007. All regressions include the controls in the preferred specification of \citet[Table~3, column~6]{autor2013china} and are weighted by commuting zone population at the start of each period.

Local labor supply shocks affect both wages and employment, making $x_{\ell t}$ endogenous. To isolate variation in employment driven by labor demand, we use two shift-share instruments in separate regressions. The first instrument, following \citet{Bartik1991}, is
$z_{\ell t}=\sum_n s_{\ell nt}g_{nt}$, where $s_{\ell nt}$ is industry $n$'s initial share of total employment in commuting zone $\ell$ and $g_{nt}$ is national employment growth in industry $n$ during period $t$. The second is the ADH instrument described in Section \ref{sec:ADH}. We construct the Bartik and ADH instruments using 398 and 397 four-digit SIC manufacturing industries, respectively.\footnote{We use the replication data of \citet{adao2019shift} for the Bartik instrument. To keep the construction of the ADH instrument consistent across applications, we use the replication data of \citet{borusyak2022quasi} for that instrument.}
As discussed in the first application, the ADH instrument is consistent with our framework. The Bartik setting also aligns well with our econometric framework. As illustrated by the labor market model in \citet{adao2019shift}, both historical employment shares and national industry employment growth are determined in equilibrium and may reflect underlying labor demand and labor supply shifters. To the extent that these factors are persistent, the exposure shares and shocks may contain common latent components that are correlated with the structural error term in the inverse labor supply equation, potentially giving rise to endogeneity in both. Our residualized approach is designed to address this source of endogeneity.

Table~\ref{tab:adao} follows the specifications in \citet[Table~6, Panels~A and~C]{adao2019shift}.\footnote{We omit Panel~B of their table because the leave-one-out correction has a negligible effect on shift-share IV point estimates. Specifically, \citet[Table~6]{adao2019shift} report an estimate of 0.80 using the original Bartik instrument and 0.82 using its leave-one-out counterpart. See also \citet{goldsmith2020bartik} and \citet{borusyak2022quasi}.} Panel~A reports the 2SLS estimates using the original (non-leave-one-out) Bartik instrument and its residualized counterparts, while Panel~B reports the corresponding estimates using the ADH instrument.
For both instruments, we set $r=2$ for SVD and NNMF in
1990--2000 and retain no latent factors for residualization in 2000--2007 ($r=0$). As in the first application, we use the original shocks without demeaning, while imposing a zero-mean restriction on the residualized shocks within each period. The $\hat{\beta}$ row reports the second-stage 
coefficient on $x_{\ell t}$, which estimates the 
inverse labor supply elasticity. Standard errors 
are reported in parentheses, with five variance 
estimators shown in separate rows: the 
\textit{Robust} row gives the Eicker--Huber--White 
standard error; the \textit{State-clustered} row shows 
the standard error that clusters commuting zones 
in the same state; the \textit{AKM} and 
\textit{AKM0} rows are standard errors proposed 
by \citet{adao2019shift}; and the \textit{Proposed} 
row reports standard errors derived from our proposed framework.

For the original instruments, our standard errors are close to
the state-clustered standard errors. 
Compared with our standard errors for the original instruments, residualization yields substantial reductions in standard errors for both instruments. For the Bartik instrument, the standard error falls from 0.09 to 0.05 under both decomposition methods, a reduction of approximately 44\%. For the ADH instrument, the standard error falls from 0.16 to 0.13 under SVD and to 0.12 under NNMF, corresponding to reductions of approximately 19\% and 25\%, respectively.
Relative to the AKM standard
errors for the original instruments, the standard errors
obtained using our proposed procedure are approximately 44\% smaller for the Bartik
instrument and 35--40\% smaller for the ADH instrument. Residualization also affects the point estimates. Both decomposition methods increase the estimated inverse labor supply elasticity from 0.80 to 0.84 for the Bartik instrument. For the ADH instrument, the estimate increases from 0.67 to 0.75 under SVD and to 0.74 under NNMF. Consequently, the gap between the Bartik and ADH estimates narrows from 0.13 to 0.09 under SVD and to 0.10 under NNMF. Overall, the two decomposition methods yield broadly similar results in terms of both point estimates and standard errors, consistent with our simulation findings.

\begin{table}[h]
\centering
\caption{Estimation of the Inverse Elasticity of Local Labor Supply}
\label{tab:adao}
\footnotesize
\setlength{\tabcolsep}{10pt}
\captionsetup{width=0.9\linewidth}
\begin{tabular}{lccc}
\toprule
 & SSIV & SVD & NNMF \\
 & (1) & (2) & (3) \\
\midrule
\multicolumn{4}{l}{\textit{Panel A. Bartik IV}} \\
\addlinespace[3pt]
$\hat{\beta}$    & 0.80   & 0.84   & 0.84   \\
Robust           & (0.08) & (0.08) & (0.08) \\
State-clustered  & (0.10) & (0.10) & (0.10) \\
AKM              & (0.09) & (0.09) & (0.09) \\
AKM0             & (0.11) & (0.10) & (0.10) \\
Proposed         & (0.09) & (0.05) & (0.05) \\
\addlinespace[6pt]
\multicolumn{4}{l}{\textit{Panel B. ADH IV}} \\
\addlinespace[3pt]
$\hat{\beta}$    & 0.67   & 0.75   & 0.74   \\
Robust           & (0.16) & (0.14) & (0.14) \\
State-clustered  & (0.16) & (0.15) & (0.14) \\
AKM              & (0.20) & (0.19) & (0.19) \\
AKM0             & (0.24) & (0.22) & (0.22) \\
Proposed         & (0.16) & (0.13) & (0.12) \\
\midrule
No.\ of region-periods & 1,444 & 1,444 & 1,444 \\
\bottomrule
\end{tabular}

\caption*{\footnotesize \textit{Notes:}
This table reports 2SLS estimates of the inverse elasticity
of local labor supply from regressions of the change in log
mean weekly earnings on the change in the log employment
rate. Panels~A and~B use the Bartik and ADH instruments,
respectively, following the specifications in Panels~A
and~C of \citet[Table~6]{adao2019shift}.
The Bartik instrument is constructed without the
leave-one-out adjustment.
Column~(1) uses the original instrument, while columns~(2)
and~(3) use instruments residualized via SVD and NNMF,
respectively. Both methods use $r=2$ for 1990--2000
and $r=0$ for 2000--2007.
Standard errors are reported in parentheses.
\textit{Robust} and \textit{State-clustered} denote
Eicker--Huber--White and state-clustered standard errors,
respectively. \textit{AKM} and \textit{AKM0} refer to
the inference procedures of \citet{adao2019shift}.
For \textit{AKM0}, we report the effective standard error,
defined as the length of the 95\% confidence interval
divided by $2\times 1.96$.
\textit{Proposed} reports standard errors computed using
our variance estimator, with shocks clustered
at the three-digit SIC level across industries
and periods.}
\end{table}

\subsection{Comparison across Applications}
Table~\ref{tab:share_summ} reports summary statistics
for the exposure shares and shocks underlying the Bartik
and ADH instruments. Both exposure matrices are sparse,
with zero entries accounting for 73.4\% and 76.6\%
of their respective entries. The reduction in estimated standard errors is larger for the Bartik instrument. The two instruments differ in several respects, including the shocks and the construction of the shares, so we do not attribute this difference to any single feature of the exposure matrices. This pattern is consistent with our
simulation findings that residualization can yield
larger precision gains when exposure shares are denser.
As noted earlier, the shocks underlying both instruments have nonzero sample means because we use the original shocks without demeaning. Since we use manufacturing employment shares without
normalization, the shares need not sum to one across
industries within a commuting zone and period.
Consequently, a common component of the shocks can
generate cross-sectional variation in the instrument. Moreover, even after
centering the shocks, their conditional means may
vary systematically with industry characteristics
that also shape exposure shares. Such dependence
motivates the spectral residualization approach
developed in Section~\ref{sec:dniv_endo}.

\begin{table}[h]
\centering
\caption{Summary Statistics for Exposure Shares and Shocks}
\label{tab:share_summ}
\footnotesize
\setlength{\tabcolsep}{6pt}
\captionsetup{width=0.95\linewidth}

\begin{tabular}{lrrrrrrr}
\toprule
Instrument & Mean & SD & Min & Max & Total & Zeros & Zeros (\%) \\
\midrule
\multicolumn{8}{l}{\textit{Panel A. Exposure shares}} \\
\addlinespace[3pt]
Bartik IV & 0.001 & 0.004 & 0.000 & 0.470
          & 574,712 & 421,752 & 73.4 \\
ADH IV    & 0.001 & 0.005 & 0.000 & 0.470
          & 573,268 & 439,332 & 76.6 \\
\addlinespace[6pt]
\multicolumn{8}{l}{\textit{Panel B. Shocks}} \\
\addlinespace[3pt]
Bartik IV & $-0.285$ & 0.302 & $-1.000$ & 1.393
          & 796 & --- & --- \\
ADH IV    & 11.071 & 28.725 & $-51.083$ & 407.725
          & 794 & --- & --- \\
\bottomrule
\end{tabular}

\caption*{\footnotesize \textit{Notes:}
Panel~A reports summary statistics for the exposure
shares across commuting zones, industries, and periods.
Panel~B reports summary statistics for the shocks across
industries and periods. The Bartik IV uses national
industry employment growth as shocks, while the ADH IV
uses the growth of imports from China in eight other
high-income economies. The same original ADH instrument is used
in both empirical applications. The last two columns
of Panel~A report the number and percentage of zero
exposure shares, respectively.}
\end{table}

\section{Conclusion} \label{sec:conclusion}
Conventional shock-based SSIV analysis allows for endogenous
exposure shares but typically relies on shock exogeneity and
sufficient dispersion of aggregate exposure across shocks.
Both conditions may fail in practice. Our analysis shows how
spectral residualization can relax these requirements.
Even under exogenous shocks, dominant exposure directions
can generate substantial sampling variation in the IV moment
while contributing little to first-stage relevance. Removing
these directions can therefore restore consistency or
accelerate convergence, provided that the residualized first
stage remains sufficiently strong. When the latent
characteristics that shape exposure shares also predict the
shocks, the same procedure can mitigate shock endogeneity
under suitable alignment conditions without directly
estimating conditional shock means. Our results provide a
unified approach to estimation and inference without
requiring researchers to determine a priori whether shocks
are exogenous.

A natural direction for future research is to
characterize semiparametric efficiency bounds for
the structural parameter in shift-share designs
with dependent observations. Such bounds would
provide a benchmark for evaluating the efficiency
of spectral residualization and guide the construction
of feasible estimators that attain these bounds.

\bibliographystyle{ecta}  
\bibliography{ref}

\newpage
\appendix

\clearpage
\appendix

\begin{center}
    {\Large\bfseries Appendix to}\\[0.5em]
    {\Large\bfseries ``Spectrally Residualized Shift-Share Instruments''}
\end{center}

\vspace{1em}

Section~\ref{app:conventional} provides the proof of the main
result for conventional SSIV. Section~\ref{appendix:dniv}
establishes the main results for residualized SSIV and
presents additional results on first-stage relevance,
rank overestimation, and complete shares.
Section~\ref{app:auxiliary} collects auxiliary lemmas and
proofs. Section~\ref{App:empirical} presents an additional
empirical application examining the effects of rural--urban
migration on urban labor markets in Brazil.

\section{Proofs for conventional SSIV}\label{app:conventional}
Recall that $B_{nL}^{\iv,e}=(S'E_L\varepsilon)_n$ and
$s_{n,e}=\sum_\ell e_\ell s_{\ell n}$. The conditional variance of
$z'E_L\varepsilon$ given $\mathcal G_L$ is
$\sigma_g^2\sum_n(B_{nL}^{\iv,e})^2$ under Assumption~\ref{ass:weighted-shocks-errors}(i).
To study the concentration of this sum, write
\[
 \rhat=\sum_n s_{n,e}^2,
 \qquad
 A_L=(E_LS)(E_LS)',
 \qquad 
 \GramS=S'E_LS.
\]
Then $\mathbb E (\rhat)=r_L^e$ and
$\sum_n(B_{nL}^{\iv,e})^2=\varepsilon'A_L\varepsilon$.
Under Assumption~\ref{ass:weighted-shocks-errors}(iii), the conditional covariance of the error
exposures is
\[
 \Sigma_{B,L}:=\operatorname{Var}(S'E_L\varepsilon\mid\mathcal H_L)
 = S'E_L\Sigma_{0,L}E_LS + \GramS \Gamma_L \GramS.
\]
\begin{condition}\label{cond:ssiv}
The following conditions hold.
\begin{enumerate}[(i)]
\item \(\|\Gamma_L^{1/2}\GramS\|_{\op}^2/r_L^e\xrightarrow{p}0\).
\item For some nonnegative, \(\mathcal H_L\)-measurable \(K_L=O_p(1)\), 
$\Var(\xi'A_L \xi\mid\mathcal H_L)\le K_L \tr(\Sigma_{B,L}^2)$.
\end{enumerate}
\end{condition}
Condition \ref{cond:ssiv}(i) bounds the contribution of common errors along any single
direction. Condition \ref{cond:ssiv}(ii) controls the variation in
$\|S'E_L\xi\|^2$ and holds with $K_L=2$ if $\xi$ is conditionally
Gaussian given $\mathcal H_L$.
\medskip
\begin{lemma}\label{lem:weighted Gram concentration}
Let $F=\|\Gamma_L^{1/2}\GramS\|_F^2$.
Under Assumptions~\ref{ass:weighted-shocks-errors}(iii) and~\ref{ass:weighted-shocks-errors}(v) and Condition~\ref{cond:ssiv}(i),
if $F/r_L^e$ is uniformly integrable, then
$\mathbb E|F-\mathbb E F|=o(r_L^e)$.
\end{lemma}

\begin{proof}[Proof of Lemma~\ref{lem:weighted Gram concentration}]
Write $M=\Gamma_L^{1/2}\GramS$. By Assumption~\ref{ass:weighted-shocks-errors}(v), the row primitives $\prim_\ell$ and column blocks $(v_n,\omega_{1n},\ldots,\omega_{Ln})$ are independent. 
Let $F_{-i}$ denote the value of $F$ after setting the corresponding row or column of $S$ to zero, keeping the weights fixed. Since $\Gamma_L$ is diagonal and its $n$th entry depends only on $v_n$, $F_{-i}$ depends only on the remaining blocks.

Deleting column $n$ of $S$ sets row $n$ and column $n$ of $M$ to zero.
Hence
\[
 0\le F-F_{-n}=\sum_j(M_{nj}^2+M_{jn}^2)-M_{nn}^2
 \le 2\|M\|_{\mathrm{op}}^2,
 \qquad \sum_n(F-F_{-n})\le 2F.
\]
Deleting row $\ell$ subtracts
$D_\ell=e_\ell\Gamma_L^{1/2}
s_{\ell\cdot}'s_{\ell\cdot}$ from $M$, where
$s_{\ell\cdot}=(s_{\ell1},\ldots,s_{\ell N})$.
Since $M=\sum_\ell D_\ell$ and each $D_\ell$
is entrywise nonnegative, $0\leq M-D_\ell\leq M$
entrywise. Moreover, since $D_\ell$ has rank at most
one, writing $D_\ell=ab'$ gives
\[
\langle M,D_\ell\rangle_F
=a'Mb
\leq \|M\|_{\op}\|a\|\|b\|
=\|M\|_{\op}\|D_\ell\|_F.
\]
Hence,
\begin{align*}
0\leq F-F_{-\ell}
&=2\langle M,D_\ell\rangle_F-\|D_\ell\|_F^2
\leq 2\|M\|_{\op}\|D_\ell\|_F-\|D_\ell\|_F^2
\leq \|M\|_{\op}^2,
\end{align*}
where the last inequality follows from
$2ab-b^2\leq a^2$. Summing over $\ell$ gives
\[
\sum_\ell(F-F_{-\ell})
\leq 2\left\langle M,\sum_\ell D_\ell\right\rangle_F
=2F.
\]
Combining the row and column bounds gives
\[
 \sum_i(F-F_{-i})^2
 \le\max_i(F-F_{-i})\sum_i(F-F_{-i})
 \le 8\|M\|_{\mathrm{op}}^2 F .
\]
For $F>0$, we have
\[
(\sqrt F-\sqrt{F_{-i}})^2
=\frac{(F-F_{-i})^2}
{(\sqrt F+\sqrt{F_{-i}})^2}
\leq \frac{(F-F_{-i})^2}{F}.
\]
Since all deletion differences vanish when $F=0$,
the preceding bound implies
\[
\sum_i(\sqrt F-\sqrt{F_{-i}})^2
\leq 8\|M\|_{\op}^2.
\]
Applying the deletion form of the Efron--Stein
inequality to $\sqrt F$ therefore yields
\[
\Var(\sqrt F)
\leq \sum_i\mathbb E[
(\sqrt F-\sqrt{F_{-i}})^2]
\leq 8\mathbb E\|M\|_{\op}^2
=o(r_L^e),
\]
where the last equality follows from
Condition~\ref{cond:ssiv}(i) and uniform
integrability of $F/r_L^e$, since
$\|M\|_{\op}^2\leq F$.
Since $\mathbb E F=O(r_L^e)$, factoring $F-\mathbb E F$ as
$(\sqrt F-\sqrt{\mathbb E F})(\sqrt F+\sqrt{\mathbb E F})$ and
applying Cauchy--Schwarz yields
$\mathbb E|F-\mathbb E F|\le
2\sqrt{\mathbb E F\,\operatorname{Var}(\sqrt F)}=o(r_L^e)$.

\end{proof}

\begin{lemma}\label{lem:Concentration of error exposures}
Under Assumptions~\ref{ass:weighted-shocks-errors}(ii), \ref{ass:weighted-exposure-concentration}(ii), and \ref{ass:weighted-exposure-concentration}(v),
\begin{equation}
\frac{\sum_n (B_{nL}^{\iv,e})^4}{(r_L^e)^2}
\xrightarrow{p}0,
\qquad
\frac{\max_n (B_{nL}^{\iv,e})^2}{r_L^e}
\xrightarrow{p}0.
\label{eq:ssiv-b2}
\end{equation}
If, in addition, Assumptions~\ref{ass:weighted-shocks-errors}(iii), \ref{ass:weighted-shocks-errors}(v), \ref{ass:weighted-exposure-concentration}(iii), and \ref{ass:weighted-exposure-concentration}(iv)
and Condition~\ref{cond:ssiv} hold, then
\begin{equation}
\frac{\sum_n (B_{nL}^{\iv,e})^2
  -\mathbb E\!\left[\sum_n (B_{nL}^{\iv,e})^2\right]}
 {r_L^e}
\xrightarrow{p}0.
\label{eq:ssiv-b1}
\end{equation}
\end{lemma}

\begin{proof}[Proof of Lemma~\ref{lem:Concentration of error exposures}]
By conditional Minkowski's inequality and Assumption~\ref{ass:weighted-shocks-errors}(ii),
$\mathbb E[(B_{nL}^{\iv,e})^4\mid S]\le K_\varepsilon s_{n,e}^4$.
Assumptions~\ref{ass:weighted-exposure-concentration}(ii) and~\ref{ass:weighted-exposure-concentration}(v) give
\[
\begin{aligned}
\sum_n\mathbb E[s_{n,e}^4]
\lesssim\sum_n\{\mathbb E[s_{n,e}^2]\}^2
\leq
\max_n\mathbb E[s_{n,e}^2]
\sum_n\mathbb E[s_{n,e}^2]
=\max_n\mathbb E[s_{n,e}^2]r_L^e
=o((r_L^e)^2).
\end{aligned}
\]
Markov's inequality and $\max_n(B_{nL}^{\iv,e})^4\le\sum_n(B_{nL}^{\iv,e})^4$
give \eqref{eq:ssiv-b2}. We also have
\begin{equation}\label{eq:eAe}
\{\mathbb E[(\varepsilon'A_L\varepsilon)^2]\}^{1/2}
\le\sum_n\{\mathbb E[(B_{nL}^{\iv,e})^4]\}^{1/2}
\lesssim
\sum_n\{\mathbb E[s_{n,e}^4]\}^{1/2}
\lesssim\sum_n\mathbb E[s_{n,e}^2]=r_L^e .
\end{equation}
We now establish \eqref{eq:ssiv-b1}. Since
$\sum_n(B_{nL}^{\iv,e})^2=\varepsilon'A_L\varepsilon$,
it suffices to show that
\[
\varepsilon'A_L\varepsilon
-\mathbb E[\varepsilon'A_L\varepsilon]
=o_p(r_L^e).
\]
To this end, we decompose
\begin{align*}
\varepsilon'A_L\varepsilon
-\mathbb E[\varepsilon'A_L\varepsilon]
&= \varepsilon'A_L\varepsilon
-\mathbb E[\varepsilon'A_L\varepsilon
\mid\mathcal H_L]
+
\mathbb E[\varepsilon'A_L\varepsilon
\mid\mathcal H_L]
-\mathbb E[\varepsilon'A_L\varepsilon].
\end{align*}
We show that both terms are $o_p(r_L^e)$.
We first bound fluctuations around the conditional mean.
Since $\varepsilon=h+\xi$ and $\mathbb E[\xi\mid\mathcal H_L]=0$,
\begin{equation}\label{eq:recentered_eAe}
 \varepsilon'A_L\varepsilon-
 \mathbb E[\varepsilon'A_L\varepsilon\mid\mathcal H_L]
 =2h'A_L\xi+\xi'A_L\xi-\operatorname{tr}(\Sigma_{B,L}).
\end{equation}
The entries of $A_L$ are nonnegative, sum to $\hat{r}_L^e$, and are bounded
by $\max_\ell(A_L)_{\ell\ell}$ by Cauchy--Schwarz. Thus
$\|A_L\|_{\mathrm{op}}^2\le\|A_L\|_F^2
\le \hat{r}_L^e\max_\ell(A_L)_{\ell\ell}=o_p((r_L^e)^2)$
by Assumption~\ref{ass:weighted-exposure-concentration}(iv) and $\mathbb E(\hat{r}_L^e)=r_L^e$.
Condition~\ref{cond:ssiv}(i) now yields
\begin{equation}\label{eq:SigmaB}
 \|\Sigma_{B,L}\|_{\mathrm{op}}
 \le \bar\sigma^2\|A_L\|_{\mathrm{op}}
 +\|\Gamma_L^{1/2}\GramS\|_{\mathrm{op}}^2=o_p(r_L^e).
\end{equation}
By \eqref{eq:eAe} and Markov's inequality,
\[
 h'A_Lh+\operatorname{tr}(\Sigma_{B,L})
 =\mathbb E[\varepsilon'A_L\varepsilon\mid\mathcal H_L]
 =O_p(r_L^e).
\]
Both terms are nonnegative. Since
$h'A_L\xi=(S'E_Lh)'(S'E_L\xi)$, \eqref{eq:SigmaB} and
Condition~\ref{cond:ssiv}(ii) imply
\begin{align*}
 \operatorname{Var}(h'A_L\xi\mid\mathcal H_L)
 &\le \|\Sigma_{B,L}\|_{\mathrm{op}}h'A_Lh=o_p((r_L^e)^2),\\
 \operatorname{Var}(\xi'A_L\xi\mid\mathcal H_L)
 &\le K_L\|\Sigma_{B,L}\|_{\mathrm{op}}
 \operatorname{tr}(\Sigma_{B,L})=o_p((r_L^e)^2).
\end{align*}
Applying conditional Chebyshev's inequality to \eqref{eq:recentered_eAe} gives
\begin{equation}\label{eq:eAe_conditional}
 \varepsilon'A_L\varepsilon-
 \mathbb E[\varepsilon'A_L\varepsilon\mid\mathcal H_L]=o_p(r_L^e).
\end{equation}
It remains to show that
\begin{equation}\label{eq:eAe_unconditional}
 \mathbb E[\varepsilon'A_L\varepsilon\mid\mathcal H_L]
 -\mathbb E[\varepsilon'A_L\varepsilon]=o_p(r_L^e).
\end{equation}
The conditional mean equals $D_L+F$, where
$D_L=h'A_Lh+\operatorname{tr}(\Sigma_{0,L}A_L)$
and $F=\|\Gamma_L^{1/2}\GramS\|_F^2$.
For each block $b$ in Lemma~\ref{lem:weighted Gram concentration}, let
$A_L^{(-b)}$ and $D_L^{(-b)}$ be the corresponding quantities after
deletion. Deleting row $\ell$ eliminates all terms involving $h_\ell$
or $\sigma_{\ell,L}^2(\prim_\ell)$. Hence $D_L^{(-b)}$ depends only on the
remaining blocks by Assumption~\ref{ass:weighted-shocks-errors}(iii).

Write $J_b=A_L-A_L^{(-b)}$, which is entrywise nonnegative.
Since $\sigma(S)\subseteq\mathcal H_L$, conditional Jensen's inequality
and Assumption~\ref{ass:weighted-shocks-errors}(ii) yield
$\mathbb E[h_\ell^4\mid S]\le\mathbb E[\varepsilon_\ell^4\mid S]
\le K_\varepsilon$. By conditional Cauchy--Schwarz and the triangle inequality,
\[
 \big\{\mathbb E[(D_L-D_L^{(-b)})^2\mid S]\big\}^{1/2}
 \le \sum_{\ell,k}(J_b)_{\ell k}\{\mathbb E[h_\ell^2h_k^2\mid S]\}^{1/2}
 +\bar\sigma^2\operatorname{tr}(J_b)
 \lesssim\mathbf 1'J_b\mathbf 1 .
\]
Deleting row $\ell$ removes row and column $\ell$ of $A_L$,
whereas deleting column $n$ removes the outer product of column $n$
of $E_LS$ with itself. Hence
\[
 \mathbf 1'J_b\mathbf 1=
 \begin{cases}
 2(A_L\mathbf 1)_\ell-(A_L)_{\ell\ell}, & \text{for row }\ell,\\
 s_{n,e}^2, & \text{for column }n .
 \end{cases}
\]
Taking expectations and applying the Efron--Stein inequality gives
\[
 \operatorname{Var}(D_L)
 \lesssim\mathbb E\|A_L\mathbf 1\|^2+\sum_n\mathbb E[s_{n,e}^4].
\]
The second term is $o((r_L^e)^2)$ by Assumptions~\ref{ass:weighted-exposure-concentration}(ii) and~\ref{ass:weighted-exposure-concentration}(v).
For the first, $\|A_L\mathbf 1\|^2\le\|A_L\|_{\mathrm{op}}\rhat
=o_p((r_L^e)^2)$ since $A_L$ is positive semidefinite.
Also, $\|A_L\mathbf 1\|^2\le (\rhat)^2$ by nonnegativity.
Assumption~\ref{ass:weighted-exposure-concentration}(iii) gives $\rhat/r_L^e\to1$ in $L^2$, so
$(\rhat/r_L^e)^2$ is uniformly integrable. Thus
$\mathbb E\|A_L\mathbf 1\|^2=o((r_L^e)^2)$, and Chebyshev's inequality gives
\begin{equation}\label{eq:mAm+SES}
 D_L-\mathbb E D_L=o_p(r_L^e).
\end{equation}
Finally, $0\le F\le\mathbb E[\varepsilon'A_L\varepsilon\mid\mathcal H_L]$.
By conditional Jensen's inequality and \eqref{eq:eAe},
$\mathbb E[(F/r_L^e)^2]\lesssim1$. Thus $F/r_L^e$ is uniformly
integrable, and Lemma~\ref{lem:weighted Gram concentration} and Markov's inequality give
\begin{equation}\label{eq:GammaG}
 F-\mathbb E (F)=o_p(r_L^e).
\end{equation}
Adding \eqref{eq:mAm+SES} and \eqref{eq:GammaG} gives
\eqref{eq:eAe_unconditional}, which together with \eqref{eq:eAe_conditional}
proves \eqref{eq:ssiv-b1}.

\end{proof}

\begin{proof}[Proof of Theorem~\ref{thm:weighted-ssiv-controls}]
\emph{Consistency and convergence rate.}
Let $D_g=\operatorname{diag}(g_1,\ldots,g_N)$. For $w=\varepsilon$
or any column of $C$, Assumptions~\ref{ass:weighted-shocks-errors}(ii) and~\ref{ass:weighted-controls}(i) and conditional
Cauchy--Schwarz give
$\mathbb E[(S'E_Lw)_n^2\mid S]\le
s_{n,e}\sum_\ell e_\ell s_{\ell n}\mathbb E[w_\ell^2\mid S]
\lesssim s_{n,e}^2$.
Conditioning first on $\mathcal G_L$, Assumption~\ref{ass:weighted-shocks-errors}(i) therefore yields
\[
 \mathbb E[(z'E_Lw)^2]=\mathbb E\|D_g S'E_Lw\|^2
 =\sigma_g^2\mathbb E\|S'E_Lw\|^2\lesssim r_L^e.
\]
In particular, $z'E_L\varepsilon$ and $\|z'E_LC\|$ are
$O_p(\sqrt{r_L^e})$. Weighted Cauchy--Schwarz gives
$\|C'E_L\varepsilon\|\le\|E_L^{1/2}C\|_F\|E_L^{1/2}\varepsilon\|
=O_p(1)$. By Assumption~\ref{ass:weighted-controls}(ii),
\[
 z'E_L\varepsilon^\perp
 =z'E_L\varepsilon-z'E_LC(C'E_LC)^{-1}C'E_L\varepsilon
 =O_p(\sqrt{r_L^e}).
\]
The weighted Frisch--Waugh--Lovell identity, the first-stage limit
$z'E_Lx^\perp/\kappa_L\xrightarrow{p}Q_{zx}^e\ne0$, and
Assumption~\ref{ass:weighted-exposure-concentration}(i) give
\[
 \hat\beta_{\iv,e}-\beta
 =\frac{z'E_L\varepsilon^\perp}{z'E_Lx^\perp}
 =O_p\!\left(\frac{\sqrt{r_L^e}}{\kappa_L}\right)=o_p(1).
\]

\noindent
\emph{Asymptotic normality.}
Under Assumption~\ref{ass:weighted-controls}(iii), the control adjustment in
$z'E_L\varepsilon^\perp$ is $o_p(\sqrt{r_L^e})$.
Conditional on $\mathcal G_L$, the variables
$X_{nL}=g_n B_{nL}^{\iv,e}/\sqrt{r_L^e}$ are independent and centered.
By Assumption~\ref{ass:weighted-shocks-errors}(i), \eqref{eq:ssiv-b1}, and \eqref{eq:ssiv-b2},
\begin{align*}
 \sum_n\operatorname{Var}(X_{nL}\mid\mathcal G_L)
 &=\sigma_g^2\frac{\sum_n(B_{nL}^{\iv,e})^2}{r_L^e}
 =\sigma_g^2 Q_{B,e,L}+o_p(1)\xrightarrow{p}\sigma_g^2 Q_{B,e}>0,\\
 \sum_n\mathbb E[|X_{nL}|^4\mid\mathcal G_L]
 &=\frac{1}{(r_L^e)^2}
\sum_n(B_{nL}^{\iv,e})^4
\mathbb E[g_n^4\mid\mathcal G_L]
\le K_g\frac{\sum_n(B_{nL}^{\iv,e})^4}{(r_L^e)^2}\xrightarrow{p}0 .
\end{align*}
Since the total conditional variance converges in
probability to a strictly positive constant, we have
\[
\frac{
\sum_n\mathbb E[|X_{nL}|^4\mid\mathcal G_L]
}{
\left\{\sum_n\operatorname{Var}
(X_{nL}\mid\mathcal G_L)\right\}^2
}
\xrightarrow{p}0,
\]
which verifies the conditional Lyapunov condition.
Every subsequence has a further subsequence along which both limits
hold almost surely. Along this further subsequence, Lyapunov's theorem
gives almost sure convergence of the conditional distribution of
$\sum_n X_{nL}$ to $N(0,\sigma_g^2 Q_{B,e})$. Thus the conditional
distribution functions converge in probability at every point.
Since they are bounded, taking expectations gives the same unconditional
limit. Slutsky's theorem now yields
\[
 \frac{\kappa_L}{\sqrt{r_L^e}}(\hat\beta_{\iv,e}-\beta)
 =\frac{\sum_n X_{nL}+o_p(1)}{z'E_Lx^\perp/\kappa_L}
 \xrightarrow{d}N\!\left(0,\frac{\sigma_g^2 Q_{B,e}}{(Q_{zx}^e)^2}\right).
\]

\noindent
\emph{Feasible variance.}
By conditional independence and the fourth-moment bound above,
\[
\operatorname{Var}\!\left(\sum_n X_{nL}^2\,\middle|\,\mathcal G_L\right)
=\sum_n\operatorname{Var}(X_{nL}^2\mid\mathcal G_L)
\le\sum_n\mathbb E[|X_{nL}|^4\mid\mathcal G_L]=o_p(1).
\]
Conditional Chebyshev's inequality and \eqref{eq:ssiv-b1} give
\[
 \frac{\|D_g S'E_L\varepsilon\|^2}{r_L^e}
 =\sum_n X_{nL}^2
 =\sum_n\operatorname{Var}(X_{nL}\mid\mathcal G_L)+o_p(1)
 \xrightarrow{p}\sigma_g^2 Q_{B,e}.
\]
It remains to replace $\varepsilon$ by $\hat\varepsilon^\iv$.
Assumptions~\ref{ass:weighted-shocks-errors}(iv) and~\ref{ass:weighted-controls}(i) give $C'E_Lx=O_p(1)$ by weighted
Cauchy--Schwarz. By Assumptions~\ref{ass:weighted-controls}(ii)--(iii) and consistency of
$\hat\beta_{\iv,e}$,
\[
 \hat\gamma_{\iv}-\gamma
 =(C'E_LC)^{-1}\{C'E_L\varepsilon-C'E_Lx(\hat\beta_{\iv,e}-\beta)\}
 =o_p(1).
\]
The second-moment bound for the columns of $C$ gives
$\|D_g S'E_L C\|_F=O_p(\sqrt{r_L^e})$.
Since $x$ may depend on the shocks, we use conditional Cauchy--Schwarz
and Minkowski's inequality with Assumptions~\ref{ass:weighted-shocks-errors}(i) and~\ref{ass:weighted-shocks-errors}(iv) to obtain
\[
 \mathbb E[g_n^2(S'E_Lx)_n^2\mid S]
 \le\{\mathbb E[g_n^4\mid S]\,\mathbb E[(S'E_Lx)_n^4\mid S]\}^{1/2}
 \lesssim s_{n,e}^2.
\]
Thus $\|D_g S'E_Lx\|=O_p(\sqrt{r_L^e})$. By the residual identity
and the reverse triangle inequality,
\begin{align*}
\big|\|D_g S'E_L\hat\varepsilon^\iv\|-\|D_g S'E_L\varepsilon\|\big|
& \leq
\|D_gS'E_L(\hat\varepsilon^\iv-\varepsilon)\| \\
& \le \|D_g S'E_Lx\|\,|\hat\beta_{\iv,e}-\beta|
+\|D_g S'E_LC\|_F\,\|\hat\gamma_{\iv}-\gamma\|
=o_p(\sqrt{r_L^e}).
\end{align*}
Thus $\|D_g S'E_L\hat\varepsilon^\iv\|/\sqrt{r_L^e}$ and
$\|D_g S'E_L\varepsilon\|/\sqrt{r_L^e}$ both converge in probability to
$(\sigma_g^2 Q_{B,e})^{1/2}$. By the definition of $ \Vest_{\iv,e}$ and the first-stage limit,
\[
 \frac{\kappa_L^2 \Vest_{\iv,e}}{r_L^e}
 =\frac{\|D_g S'E_L\hat\varepsilon^\iv\|^2/r_L^e}
 {(z'E_Lx^\perp/\kappa_L)^2}
 \xrightarrow{p}\frac{\sigma_g^2 Q_{B,e}}{(Q_{zx}^e)^2}>0.
\]
Combining this limit with asymptotic normality gives
$(\hat\beta_{\iv,e}-\beta)/\sqrt{ \Vest_{\iv,e}}
\xrightarrow{d}N(0,1)$ by Slutsky's theorem.
\end{proof}

\section{Proofs and additional results for residualized SSIV}\label{appendix:dniv}

\subsection{Notation and additional conditions}\label{append:notaion}

Using the notation in Section~\ref{sec:dniv_exo}, define the rank-$r$
truncation of $P_e$ and the two $E_L$-orthonormal bases in the original
coordinates by
\[
P_e^{(r)}=\sum_{j=1}^r\lambda_{j,e}U_{e,j}V_{e,j}',
\qquad
U^{(r)}=E_L^{-1/2}U_e^{(r)},\qquad
\hat U^{(r)}=E_L^{-1/2}\hat U_e^{(r)}.
\]
In weighted coordinates, define
\begin{equation}\label{eq:Pi_def}
\Pi_{U_e^{(r)}}:=U_e^{(r)}(U_e^{(r)})',
\qquad M_{U_e^{(r)}}:=I_L-\Pi_{U_e^{(r)}}.
\end{equation}
In the original coordinates,
\begin{align}
\Pi_{U^{(r)}}^e
&:=U^{(r)}(U^{(r)})'E_L
=E_L^{-1/2}\Pi_{U_e^{(r)}}E_L^{1/2},
\label{eq:Pi_identity}\\
M_{U^{(r)}}^e
&:=I_L-\Pi_{U^{(r)}}^e
=E_L^{-1/2}M_{U_e^{(r)}}E_L^{1/2}.
\label{eq:M_identity}
\end{align}
The same identities hold for the estimated bases.
For $M=M_{U^{(r)}}^e$ or $M=M_{\hat U^{(r)}}^e$, we have
$M^2=M$ and $M'E_L=E_LM$. Hence, for any $a,b\in\mathbb R^L$,
\[
(Ma)'E_Lb=a'E_LMb=(Ma)'E_L(Mb).
\]
Write $a^{\sr,e}:=M_{\hat U^{(r)}}^e a$ and
$a^{{\sr}^{*},e}:=M_{U^{(r)}}^e a$ for the estimated and oracle
residuals of $a$, respectively. 
Recall that $C_e=E_L^{1/2}C$ and
$M_C=I_L-\Pi_{C,e}$, where
$\Pi_{C,e}:=C_e(C_e'C_e)^{-1}C_e'$.
With $\varepsilon_e^\perp=E_L^{1/2}\varepsilon^\perp$,
the oracle residual after partialling out the controls is
\begin{equation}\label{eq:oracle-eta}
\eta_C^\varepsilon:=M_{U^{(r)}}^e\varepsilon^\perp,
\qquad
\eta_{C,e}^\varepsilon:=E_L^{1/2}\eta_C^\varepsilon
=M_{U_e^{(r)}}\varepsilon_e^\perp.
\end{equation}

To study quadratic forms in the centered errors $\xi$, let
$\operatorname{cum}_{ijkm,L}$ denote the fourth cumulant of
$(\xi_i,\xi_j,\xi_k,\xi_m)$ conditional on $\mathcal H_L$.

\begin{condition}\label{cond:fourth-cumulant}
Suppose $\E[\|\xi\|^4\mid\mathcal H_L]<\infty$ almost surely for each $L$.
There exists an $\mathcal H_L$-measurable $K_L=O_p(1)$ such that,
for every symmetric $A\in\mathbb R^{L\times L}$,
\[
\left|\sum_{i,j,k,m=1}^L\operatorname{cum}_{ijkm,L}A_{ij}A_{km}\right|
\le K_L\big(\|A\|_F^2+\|AS\|_F^2+\|S'AS\|_F^2\big).
\]
\end{condition}

\begin{lemma}\label{lem:quadratic-form}
Suppose $\E[\xi\mid\mathcal H_L]=0$,
$\E[\xi\xi'\mid\mathcal H_L]=\Omega_L$, and
$\E[\|\xi\|^4\mid\mathcal H_L]<\infty$ almost surely.
For any $\mathcal H_L$-measurable symmetric $A\in\mathbb R^{L\times L}$,
\begin{equation}\label{eq:quadratic-form-variance}
\operatorname{Var}(\xi'A\xi\mid\mathcal H_L)
=2\operatorname{tr}(A\Omega_L A\Omega_L)
+\sum_{i,j,k,m}\operatorname{cum}_{ijkm,L}A_{ij}A_{km}.
\end{equation}
If Condition~\ref{cond:fourth-cumulant} also holds, then
\begin{equation}\label{eq:quadratic-form-bound}
\operatorname{Var}(\xi'A\xi\mid\mathcal H_L)
\le 2\operatorname{tr}(A\Omega_L A\Omega_L)
+K_L\big(\|A\|_F^2+\|AS\|_F^2+\|S'AS\|_F^2\big).
\end{equation}
\end{lemma}

For the residual shares, define
\begin{equation}
v_{\ell n,L}:=\E[\nu_{\ell n}^2\mid\mathcal F_L^0],
\qquad R_{\ell L}:=\sum_{n=1}^N v_{\ell n,L},
\qquad C_{nL}:=\sum_{\ell=1}^L e_\ell v_{\ell n,L}.
\end{equation}

\begin{condition}\label{cond:share}
The following conditions hold.
\begin{enumerate}
\item[(i)] $e_{\max,L}:=\max_{\ell\le L}e_\ell\to0$ and
$\sum_{\ell=1}^L e_\ell R_{\ell L}=O_p(1)$.

\item[(ii)] For some deterministic $K_s<\infty$, with probability
approaching one,
\[
\max_{\ell\le L}e_\ell R_{\ell L}\le K_s\rho_L^e,
\qquad
\max_{n\le N}C_{nL}\le K_s\rho_L^e.
\]

\item[(iii)] For some deterministic $b_L$,
\[
\max_{\ell,n}\sqrt{e_\ell}|\nu_{\ell n}|\le b_L
\quad\text{a.s.},\qquad
b_L^2\log(2+L+N)\le K_s\rho_L^e.
\]

\item[(iv)] The weighted systematic share matrix satisfies $\|P_e\|_F=O_p(1)$.

\item[(v)] If $\Gamma_L\not\equiv0$, then for some $K_v<\infty$,
$\{\E[v_{\ell n,L}^4]\}^{1/4}\le K_v\E[v_{\ell n,L}]$
uniformly in $\ell,n,L$.
\item[(vi)] For feasible inference,
\[
\|\tilde S_e\|_{\mathrm{op}}
\|\tilde S_e\|_F=o_p(\kappa_L^2).
\]
Under endogenous shocks, additionally suppose that
\[
A_{m,L}\|\tilde S_e\|_{\mathrm{op}}=o_p(\kappa_L).
\]
\end{enumerate}
\end{condition}

Condition~\ref{cond:share} supplements
Assumption~\ref{ass:weighted-denoising}.
Condition~\ref{cond:share}(i) requires the largest unit weight to vanish
and the weighted average of idiosyncratic exposure
variation to remain bounded in probability.
Condition~\ref{cond:share}(iv) imposes a corresponding bound on systematic
exposure variation. The bounds on idiosyncratic and systematic exposure variation
hold automatically when total exposure is uniformly bounded
across units.
Condition~\ref{cond:share}(ii) and (iii)
control the row and column variance sums and
the individual entries of $\nu_e$. Together with
Assumption~\ref{ass:weighted-shocks-errors}(v),
they imply
$\|\nu_e\|_{\mathrm{op}}=O_p(\sqrt{\rho_L^e})$
by Lemma~\ref{lem:nu_op}.
Condition~\ref{cond:share}(v) imposes an additional moment restriction
on conditional share variances in the presence of
common errors.
For feasible inference, Condition~\ref{cond:share}(vi) bounds the residual
exposure variation and approximation error relative
to the first-stage scale $\kappa_L$. 
Under the remaining conditions for asymptotic normality
in Theorems \ref{thm:weighted-dniv-controls} and \ref{thm:Weighted_denoised_SSIV with_endogenous_shocks}, Condition \ref{cond:share}(vi) holds whenever
$\kappa_L$ is bounded away from zero.
Under Assumptions~\ref{ass:weighted-shocks-errors}(v)
and~\ref{ass:weighted-denoising}(iv) and
Condition~\ref{cond:share}(ii)--(iii),
a sufficient condition for the first restriction
in Condition~\ref{cond:share}(vi) is
\[
\rho_L^e
\left(
\sum_{\ell=1}^L e_\ell R_{\ell L}
+\|P_e-P_e^{(r)}\|_F^2
\right)
=o_p(\kappa_L^4).
\]
This follows from Lemma~\ref{lem:nu_op},
Weyl's inequality, conditional Markov's inequality,
and the bound
\[
\|\tilde S_e\|_F
\leq \|S_e-P_e^{(r)}\|_F
\leq \|\nu_e\|_F+\|P_e-P_e^{(r)}\|_F.
\]
The following corollary shows that, under conditionally i.i.d. structural errors, asymptotic normality does not require a spectral gap. For feasible inference, we retain Condition \ref{cond:share}(vi).

\begin{corollary}
\label{cor:iid-errors}
Suppose that, conditional on $\mathcal H_L$,
the structural errors are i.i.d.\ with mean zero,
variance $\sigma_\xi^2\in(0,\infty)$, and uniformly
bounded fourth moments.
In the conditions for asymptotic normality and
feasible inference in
Theorems~\ref{thm:weighted-dniv-controls} and
\ref{thm:Weighted_denoised_SSIV with_endogenous_shocks},
Assumption~\ref{ass:weighted-denoising}(v)--(vii)
and Conditions~\ref{cond:fourth-cumulant} and
\ref{cond:share}(i)--(v) can be replaced by
\[
e_{\max,L}\|\nu_e\|_{\mathrm{op}}^2=o_p(\rho_L^e).
\]
All conclusions hold with $Q_{B,C,e}=\sigma_\xi^2$,
including Corollary~\ref{cor:variance-equivalence}
under exogenous shocks.
\end{corollary}

If $e_{\max,L}/\min_{\ell\le L}e_\ell=O(1)$,
the displayed condition follows from
Lemma~\ref{lem:weighted_share_bounds}.
Thus, under comparable weights, neither
Condition~\ref{cond:share}(i)--(v) nor the spectral
gap requirement in Assumption~\ref{ass:weighted-denoising}(v)
is needed.

\subsection{Exogenous and recentered shocks}
We first give two sets of sufficient conditions under which spectral
residualization preserves the first stage. Throughout, $r$ is fixed.
Write
\[
\tilde S_e
:=M_{\hat U_e^{(r)}}S_e
=(\tilde s_{e,1},\ldots,\tilde s_{e,N}),
\qquad
x_e:=E_L^{1/2}x,
\qquad
x_e^\perp:=M_Cx_e=E_L^{1/2}x^\perp.
\]
Then $E_L^{1/2}z^{\sr,e}=\tilde S_e g$.

\begin{proposition}\label{prop:first_stage_preservation}
Under Assumptions~\ref{ass:weighted-shocks-errors}(i), \ref{ass:weighted-shocks-errors}(iv) and
\ref{ass:weighted-controls}(i)--(ii),
\begin{equation}
\label{eq:first_stage_preservation_bound}
(z^{\sr,e})'E_Lx^\perp-z'E_Lx^\perp=O_p(\sqrt{r_L^e}).
\end{equation}
Consequently, if $r_L^e=o(\kappa_L^2)$ and
$z'E_Lx^\perp/\kappa_L\xrightarrow{p}Q_{zx}^e\ne0$, then
$(z^{\sr,e})'E_Lx^\perp/\kappa_L\xrightarrow{p}Q_{zx}^e$.
\end{proposition}

When $r_L^e/\kappa_L^2$ does not vanish, \eqref{eq:first_stage_preservation_bound} alone
cannot establish first-stage preservation. Consider the linear first
stage $x=A\zeta+w$, where $\zeta\in\mathbb R^N$ collects sectoral shocks to
treatment, $A\in\mathbb R^{L\times N}$ contains their loadings, and
$w\in\mathbb R^L$ is the remaining component of $x$.
Write $A_e^\perp=M_CE_L^{1/2}A$ and $w_e^\perp=M_CE_L^{1/2}w$.

\begin{proposition}
\label{prop:dn-original-signal}
Suppose $x=A\zeta+w$. Conditional on
$\mathcal D_L:=\sigma(S,C,A,w)$, suppose the pairs
$(g_n,\zeta_n)$ are independent across $n$ and satisfy
\[
\begin{aligned}
\E[g_n\mid\mathcal D_L]
&=\E[\zeta_n\mid\mathcal D_L]=0,
&\E[g_n^2\mid\mathcal D_L]&=\sigma_g^2,\\
\E[g_n\zeta_n\mid\mathcal D_L]&=\pi,
&\E[|g_n|^4+|\zeta_n|^4\mid\mathcal D_L]&\le K
\end{aligned}
\]
uniformly in $n,L$, for constants $\sigma_g^2>0$,
$\pi\neq0$, and $K<\infty$. Let
\[
\begin{aligned}
\mu_L
&:=\E[z'E_Lx^\perp\mid\mathcal D_L]
=\pi\langle S_e,A_e^\perp\rangle_F,\\
\mu_L^{\sr}
&:=\E[(z^{\sr,e})'E_Lx^\perp\mid\mathcal D_L]
=\pi\langle\tilde S_e,A_e^\perp\rangle_F.
\end{aligned}
\]
Suppose $\Pr(\mu_L^{\sr}\neq0)\to1$ and
$\|A_e^\perp\|_F+\|w_e^\perp\|=O_p(1)$.
If $\|\tilde S_e\|_{\mathrm{op}} / |\mu_L^{\sr}| \xrightarrow{p}0 $,
then $(z^{\sr,e})'E_Lx^\perp/\mu_L^{\sr}
\xrightarrow{p}1$.
If, in addition, $\Pr(\mu_L\neq0)\to1$ and
\begin{equation}
\label{eq:dn-first-stage-preservation}
\frac{\pi\langle S_e-\tilde S_e,A_e^\perp\rangle_F}
{\mu_L}\xrightarrow{p}0,
\end{equation}
then $(z^{\sr,e})'E_Lx^\perp/\mu_L
\xrightarrow{p}1$.
In particular, if $\mu_L/\kappa_L\xrightarrow{p}Q\neq0$,
then $(z^{\sr,e})'E_Lx^\perp/\kappa_L\xrightarrow{p}Q$.
\end{proposition}

In Proposition~\ref{prop:dn-original-signal}, the operator
norm condition ensures concentration of the residualized
first-stage moment, while \eqref{eq:dn-first-stage-preservation}
ensures that residualization preserves the conventional
first-stage signal even when the conventional first-stage
moment fails to concentrate.

We next derive the bounds on the residual shares and error exposures used in Theorem \ref{thm:weighted-dniv-controls}.

\begin{lemma}\label{lem:subspace-perturbation}
If $\Delta_{e,L}>0$ and
$\|\nu_e\|_{\mathrm{op}}/\Delta_{e,L}=o_p(1)$,
then, for $W\in\{U,V\}$,
\[
\bigl\|\Pi_{\hat W_e^{(r)}}-\Pi_{W_e^{(r)}}\bigr\|_{\mathrm{op}}
=\delta_{W,e}
=O_p\!\left(
\frac{\|\nu_e\|_{\mathrm{op}}}{\Delta_{e,L}}
\right),
\]
where $\delta_{W,e}$ is defined in \eqref{eq:delta_U_V}.
\end{lemma}

Lemma~\ref{lem:subspace-perturbation} is a version of the $\sin\Theta$ theorem of \cite{wedin1972} for the leading left and
right singular spaces.
\begin{lemma}
\label{lem:conditional_share_energy}
Under Assumptions~\ref{ass:weighted-shocks-errors}(v), \ref{ass:weighted-denoising}(ii)--(iii),
$Z_L^0 := \mathbb E[ \|E_L\nu\|_F^2 \mid\mathcal F_L^0 ]$
satisfies
\begin{equation}
\mathbb E\left[
\left(
\frac{Z_L^0-\rho_L^e}{\rho_L^e}
\right)^2
\right]
\longrightarrow0.
\label{eq:conditional_energy_concentration}
\end{equation}
Hence $Z_L^0/\rho_L^e\xrightarrow{p}1$.
If Condition \ref{cond:share}(i) also holds, then $\rho_L^e\to0$.
\end{lemma}

\begin{lemma}
\label{lem:weighted_share_bounds}
Under Assumptions~\ref{ass:weighted-shocks-errors}(v)
and~\ref{ass:weighted-denoising}(ii)--(iii),
\begin{align}
\frac{\|E_L\nu\|_F^2}{\rho_L^e}
&\xrightarrow{L^2}1,
\label{eq:weighted_frobenius}\\
\frac{\|E_L\nu\|_{\mathrm{op}}^2}{\rho_L^e}
&\xrightarrow{L^2}0.
\label{eq:weighted_operator}
\end{align}
\end{lemma}

\begin{lemma}\label{lem:nu_op}
Suppose Assumption~\ref{ass:weighted-shocks-errors}(v) and Condition~\ref{cond:share}(ii)--(iii)
hold. Then
\begin{equation}\label{eq:nu_op_rate}
\|\nu_e\|_{\mathrm{op}}^2=O_p(\rho_L^e).
\end{equation}
Moreover, letting
$\tau_L^2:=\max\{\max_\ell e_\ell R_{\ell L},
\max_n C_{nL}\}$, we have
\[
\E[\|\nu_e\|_{\mathrm{op}}^8\mid\mathcal F_L^0]
\lesssim
\tau_L^8+b_L^8\log^4(2+L+N).
\]
\end{lemma}

To compare the shares after the population projection with $E_L\nu$, let
\[
\mathcal T_L:=E_L^{1/2}M_{U_e^{(r)}}S_e,\qquad
H_L^\gamma:=\Gamma_L^{1/2}S'\mathcal T_L .
\]

\begin{lemma}
\label{lem:oracle_share_bounds}
Suppose Assumptions~\ref{ass:weighted-shocks-errors}(iii), \ref{ass:weighted-shocks-errors}(v) and \ref{ass:weighted-denoising}(ii)--(iv) hold. Under Condition~\ref{cond:share}(i)--(iv),
\begin{equation}
\frac{\|\mathcal T_L\|_F^2}{\rho_L^e}
\xrightarrow{p}1,
\qquad
\frac{\|\mathcal T_L\|_{\mathrm{op}}^2}{\rho_L^e}
\xrightarrow{p}0.
\label{eq:Tfrob_op}
\end{equation}
The common-error component satisfies
\begin{equation}
\frac{\|H_L^\gamma\|_F^2}{\rho_L^e}
=O_p(1),
\qquad
\frac{\|H_L^\gamma\|_{\mathrm{op}}^2}{\rho_L^e}
\xrightarrow{p}0.
\label{eq:Hbounds}
\end{equation}
\end{lemma}

Using the true error $\varepsilon_e^\perp=M_CE_L^{1/2}\varepsilon$,
define the exposures under the population and sample projections,
respectively, by
\[
B_L^e:=\mathcal T_L'\varepsilon^\perp
=S_e'M_{U_e^{(r)}}\varepsilon_e^\perp,\qquad
\breve B_L^e:=\tilde S_e'\varepsilon_e^\perp.
\]
Let $h_e:=E_L^{1/2}h$ and $a_{h,L}:=M_{U_e^{(r)}}h_e$.
The idiosyncratic errors, common errors, and remaining conditional
error mean contribute, respectively,
\[
\begin{aligned}
\Psi_L^0
&:=\sum_{\ell=1}^L e_\ell^2\sigma_{\ell,L}^2(\prim_\ell)R_{\ell L},
\quad
\Psi_L^\gamma
:=\E\!\left[
\|\Gamma_L^{1/2}(\nu_e'\nu_e)\|_F^2\mid\mathcal F_L^0\right],
\quad
\Psi_L^h
:=\sum_{\ell=1}^L e_\ell R_{\ell L}(a_{h,L})_\ell^2.
\end{aligned}
\]
Define
\begin{equation}
\label{eq:QBCeL}
Q_{B,C,e,L}:=\frac{\E[\Psi_L^0+\Psi_L^\gamma]+\Psi_L^h}{\rho_L^e}.
\end{equation}
The term $\Psi_L^h$ is $\mathcal F_L^0$-measurable and remains
outside the expectation, so $Q_{B,C,e,L}$ may be random. If $\Gamma_L=0$ and $\Sigma_{0,L}=\sigma_\xi^2I_L$, then $Q_{B,C,e,L}=\sigma_\xi^2+\Psi_L^h/\rho_L^e$.

\begin{lemma}\label{lem:c10}
Suppose the dimension of $c_\ell$ is fixed and Assumptions~\ref{ass:weighted-shocks-errors}(iii), \ref{ass:weighted-shocks-errors}(v),
\ref{ass:weighted-controls}(ii), and \ref{ass:weighted-denoising}(ii)--(vii)
hold. Impose Conditions~\ref{cond:fourth-cumulant} and
\ref{cond:share}(i)--(iv), and also Condition~\ref{cond:share}(v) if
$\Gamma_L\not\equiv0$. If $Q_{B,C,e,L}\xrightarrow{p}Q_{B,C,e}\in(0,\infty)$,
then
\begin{align}
\frac{\|B_L^e\|^2}{\rho_L^e}&\xrightarrow{p}Q_{B,C,e},
\label{eq:B8energy}\\
\frac{\sum_{n=1}^N(B_{nL}^e)^4}{(\rho_L^e)^2}&\xrightarrow{p}0.
\label{eq:B8fourth}
\end{align}
\end{lemma}

\begin{lemma}
\label{lem:oracle_sample_transfer}
Suppose Assumptions \ref{ass:weighted-shocks-errors}(iii), \ref{ass:weighted-shocks-errors}(v), \ref{ass:weighted-controls}(ii), and
\ref{ass:weighted-denoising}(iv)--(vii) hold.
Under Condition~\ref{cond:share}(i)--(iv),
\begin{equation}
\|\breve B_L^e-B_L^e\|
=o_p(\sqrt{\rho_L^e}).
\label{eq:oracle_sample_transfer}
\end{equation}
\end{lemma}

To bound the effect of estimating $\beta$ on the variance estimator, let
$X_L^{\sr,e}:=\tilde S_e'x_e^\perp$, with
$X_{nL}^{\sr,e}=\tilde s_{e,n}'x_e^\perp$, and define
\[
a^X_{e,L}:=\|\tilde S_e\|_{\mathrm{op}}^2+
\left(\sum_{n=1}^N\|\tilde s_{e,n}\|^4\right)^{1/2}.
\]

\begin{lemma}\label{lem:residual-regressor-exposure}
Under Assumptions~\ref{ass:weighted-shocks-errors}(i), \ref{ass:weighted-shocks-errors}(iv)
and~\ref{ass:weighted-controls}(ii),
\begin{equation}
\sum_{n=1}^N g_n^2(X_{nL}^{\sr,e})^2
=O_p(a_{e,L}^X)
=O_p\!\left(
\|\tilde S_e\|_{\mathrm{op}}\|\tilde S_e\|_F
\right).
\label{eq:residual-product-bound}  
\end{equation}
Thus the sum is $o_p(1)$ if $a_{e,L}^X=o_p(1)$, in particular if
$\|\tilde S_e\|_{\mathrm{op}}\|\tilde S_e\|_F=o_p(1)$.

\end{lemma}

\begin{lemma}\label{lem:B15}
Under the conditions of Lemmas~\ref{lem:c10}
and~\ref{lem:oracle_sample_transfer},
\begin{align}
\frac{\|\breve B_L^e\|^2}{\rho_L^e}
&\xrightarrow{p}Q_{B,C,e},
\label{eq:sample_energy}\\
\frac{\sum_{n=1}^N(\breve B_{nL}^e)^4}
{(\rho_L^e)^2}
&\xrightarrow{p}0.
\label{eq:sample_fourth}
\end{align}
\end{lemma}

\begin{proof}[Proof of Theorem~\ref{thm:weighted-dniv-controls}]
Since $E_L^{1/2}z^{\sr,e}=\tilde S_e g$, the weighted
Frisch--Waugh--Lovell identity gives
\begin{equation}\label{eq:thm3-representation}
\hat\beta_{\sr,e}-\beta=\frac{g'\breve B_L^e}{\hat Q_{zx,e,L}},
\qquad
\hat Q_{zx,e,L}:=(z^{\sr,e})'E_Lx^\perp.
\end{equation}

\medskip
\noindent\emph{Consistency and rate.}
By Weyl's inequality, Assumption~\ref{ass:weighted-denoising}(iv),
and Lemma~\ref{lem:nu_op},
\[
\|\tilde S_e\|_{\mathrm{op}}=\hat\lambda_{r+1,e}
\le\lambda_{r+1,e}+\|\nu_e\|_{\mathrm{op}}=O_p(\sqrt{\rho_L^e}).
\]
Assumption~\ref{ass:weighted-denoising}(vi) gives
$\|\varepsilon_e^\perp\|\le\|E_L^{1/2}\varepsilon\|=O_p(1)$,
so $\|\breve B_L^e\|\le\|\tilde S_e\|_{\mathrm{op}}\|\varepsilon_e^\perp\|
=O_p(\sqrt{\rho_L^e})$.
Since $\breve B_L^e$ is $\mathcal G_L=\sigma(S,C,\varepsilon)$-measurable,
Assumption~\ref{ass:weighted-shocks-errors}(i) yields
\[
\E[g'\breve B_L^e\mid\mathcal G_L]=0,\qquad
\operatorname{Var}(g'\breve B_L^e\mid\mathcal G_L)
=\sigma_g^2\|\breve B_L^e\|^2=O_p(\rho_L^e).
\]
Thus $g'\breve B_L^e=O_p(\sqrt{\rho_L^e})$ by conditional Chebyshev's
inequality. Since $\hat Q_{zx,e,L}/\kappa_L\xrightarrow{p}Q_{zx,e}^{\sr}\ne0$,
\eqref{eq:thm3-representation} and Assumption~\ref{ass:weighted-denoising}(i)
give
\[
\hat\beta_{\sr,e}-\beta
=O_p\!\left(\frac{\sqrt{\rho_L^e}}{\kappa_L}\right)=o_p(1).
\]

\medskip
\noindent\emph{Asymptotic normality.}
Under the additional hypotheses, Lemma~\ref{lem:B15} gives
\begin{equation}\label{eq:thm3-oracle-transfer}
\frac{\|\breve B_L^e\|^2}{\rho_L^e}\xrightarrow{p}Q_{B,C,e},
\qquad
\frac{\sum_{n=1}^N(\breve B_{nL}^e)^4}{(\rho_L^e)^2}\xrightarrow{p}0.
\end{equation}
By Assumption~\ref{ass:weighted-shocks-errors}(i), conditional on
$\mathcal G_L$, the summands $Y_{nL}:=g_n\breve B_{nL}^e/\sqrt{\rho_L^e}$
are independent and centered, with
\begin{align}
\sum_{n=1}^N\E[Y_{nL}^2\mid\mathcal G_L]
&=\sigma_g^2\frac{\|\breve B_L^e\|^2}{\rho_L^e}
\xrightarrow{p}\sigma_g^2Q_{B,C,e}>0,
\label{eq:thm3-cond-var}\\
\sum_{n=1}^N\E[Y_{nL}^4\mid\mathcal G_L]
&\le K_g\frac{\sum_{n=1}^N(\breve B_{nL}^e)^4}{(\rho_L^e)^2}
=o_p(1).
\label{eq:thm3-fourth}
\end{align}
Dividing the sum of conditional fourth moments by the square of the
conditional variance of $\sum_n Y_{nL}$ gives $o_p(1)$.
Along any subsequence, take a further subsequence on which both moment
limits hold almost surely. The conditional Lyapunov theorem then gives
almost sure convergence of the conditional distribution functions to
the $N(0,\sigma_g^2Q_{B,C,e})$ distribution function. Bounded convergence
and the subsequence principle yield
$g'\breve B_L^e/\sqrt{\rho_L^e}\xrightarrow{d}N(0,\sigma_g^2Q_{B,C,e})$.
By \eqref{eq:thm3-representation} and Slutsky's theorem,
\[
\frac{\kappa_L}{\sqrt{\rho_L^e}}(\hat\beta_{\sr,e}-\beta)
\xrightarrow{d}N\!\left(0,\frac{\sigma_g^2Q_{B,C,e}}{(Q_{zx,e}^{\sr})^2}\right).
\]

\medskip
\noindent\emph{Feasible inference.}
Let $D_g:=\operatorname{diag}(g)$. By conditional independence,
\[
\operatorname{Var}\!\left(\sum_nY_{nL}^2\,\middle|\,\mathcal G_L\right)
\le\sum_n\E[Y_{nL}^4\mid\mathcal G_L]=o_p(1).
\]
The conditional mean of the sum converges in probability to
$\sigma_g^2Q_{B,C,e}$. Conditional Chebyshev's inequality therefore gives
\[
\frac{\|D_g\breve B_L^e\|^2}{\rho_L^e}
=\sum_nY_{nL}^2\xrightarrow{p}\sigma_g^2Q_{B,C,e}.
\]
To replace the structural errors by regression residuals,
Lemma~\ref{lem:residual-regressor-exposure} and
Condition~\ref{cond:share}(vi) give
\[
\|D_gX_L^{\sr,e}\|^2
=O_p\left(
\|\tilde S_e\|_{\mathrm{op}}\|\tilde S_e\|_F
\right)
=o_p(\kappa_L^2).
\]
Since $\hat\varepsilon^\sr=\varepsilon^\perp-x^\perp(\hat\beta_{\sr,e}-\beta)$,
the exposures entering the variance estimator satisfy
\[
\hat B_L^e:=S'E_L\hat\eta
=\tilde S_e'E_L^{1/2}\hat\varepsilon^\sr
=\breve B_L^e-(\hat\beta_{\sr,e}-\beta)X_L^{\sr,e}.
\]
Since $\hat\beta_{\sr,e}-\beta=O_p(\sqrt{\rho_L^e}/\kappa_L)$,
the reverse triangle inequality yields
\[
\left|\|D_g\hat B_L^e\|-\|D_g\breve B_L^e\|\right|
\le |\hat\beta_{\sr,e}-\beta|\,\|D_g X_L^{\sr,e}\|
=o_p(\sqrt{\rho_L^e}).
\]
It follows that
\[
\frac{\kappa_L^2}{\rho_L^e} \Vest_{\sr,e}(g)
=\frac{\|D_g\hat B_L^e\|^2/\rho_L^e}{(\hat Q_{zx,e,L}/\kappa_L)^2}
\xrightarrow{p}\frac{\sigma_g^2Q_{B,C,e}}{(Q_{zx,e}^{\sr})^2}>0.
\]
Slutsky's theorem now gives
\[
\frac{\hat\beta_{\sr,e}-\beta}{\sqrt{ \Vest_{\sr,e}(g)}}
\xrightarrow{d}N(0,1).\qedhere
\]
\end{proof}

For recentered shocks, the same proof applies under the
corresponding first-stage condition and
Assumption~\ref{ass:endog-mu-r}(i) in place of
Assumption~\ref{ass:weighted-shocks-errors}(i).
Replace $g$ and $\sigma_g^2$ by $g^{\re}$ and
$\sigma_{\re}^2$, respectively, and condition on
$\mathcal H_L^+$ instead of $\mathcal G_L$ in all shock
calculations, including those in
Lemma~\ref{lem:residual-regressor-exposure}.

We conclude this subsection by characterizing when conventional
SSIV fails to be consistent, highlighting the distinct roles
of recentering and spectral residualization.

\begin{proposition}\label{prop:unadjusted-ssiv-failure}
Under exogenous shocks, suppose
Assumption~\ref{ass:weighted-shocks-errors}(i) holds
and set $m=0$. Under endogenous shocks, suppose
Assumption~\ref{ass:endog-mu-r}(i) holds.
Suppose further that $z'E_Lx^\perp / \kappa_L = O_p(1)$ and $\Pr(z'E_Lx^\perp\ne0)\to1$.
Consistency of $\hat\beta_{\iv,e}$ for $\beta$ requires
\begin{equation}\label{eq:unadjusted-necessary}
m'S'E_L\varepsilon^\perp=o_p(\kappa_L),
\qquad
\|S'E_L\varepsilon^\perp\|^2=o_p(\kappa_L^2).
\end{equation}
If $z'E_Lx^\perp/\kappa_L\xrightarrow{p}Q_{zx}^e\ne0$,
these conditions are also sufficient.
\end{proposition}

Proposition~\ref{prop:unadjusted-ssiv-failure} shows that
recentering eliminates $m'S'E_L\varepsilon^\perp$ but
leaves the conditional variance of the IV numerator
unchanged. Even under exogenous shocks, consistency
requires this variance to be $o_p(\kappa_L^2)$.

\subsection{Endogenous shocks}\label{app:endogenous-shocks}

Recall that $\mathcal F_L^0=\sigma(\prim,v)$,
$\mathcal H_L=\sigma(S,\mathcal F_L^0)$, and
$\mathcal H_L^+=\sigma(\mathcal H_L,\varepsilon)$.
The controls are $\mathcal H_L$-measurable. By
Assumption~\ref{ass:weighted-shocks-errors}(iii) and iterated expectations,
$h=\E[\varepsilon\mid\mathcal H_L]=\E[\varepsilon\mid\mathcal F_L^0]$.
Writing $\xi=\varepsilon-h$, we have
\[
\varepsilon_e^\perp=h_{C,e}+\xi_{C,e},\qquad
h_{C,e}=M_C E_L^{1/2}h,\qquad
\xi_{C,e}=M_C E_L^{1/2}\xi.
\]
Let $a_L:=M_{ \hat V_e^{(r)} }m$ and recall the bounds $A_{h,L}$ and $A_{m,L}$ defined before Assumption~\ref{ass:endog-mu-r}.
The next lemma controls the contribution of $m$ to the IV numerator and the variance estimator.
\begin{lemma}\label{lem:endogenous-leading-term}
Under Assumptions~\ref{ass:weighted-shocks-errors}(iii),
\ref{ass:weighted-controls}(ii), and \ref{ass:endog-mu-r},
\[
m'\breve B_L^e=o_p(\sqrt{\rho_L^e}),\qquad
\sum_{n=1}^N a_{nL}^2(\breve B_{nL}^e)^2=o_p(\rho_L^e).
\]
If the conditions of Lemma~\ref{lem:oracle_sample_transfer} also hold, then
\begin{equation}\label{eq:endog-score-transfer}
(z^{\sr,e})'E_L\varepsilon^\perp
=(z^{\re})'E_L\eta_C^\varepsilon+o_p(\sqrt{\rho_L^e}).
\end{equation}
\end{lemma}

\begin{proof}[Proof of Theorem~\ref{thm:Weighted_denoised_SSIV with_endogenous_shocks}]

By the weighted Frisch--Waugh--Lovell identity and $g=g^{\re}+m$,
\[
\hat\beta_{\sr,e}-\beta
=\frac{(g^{\re})'\breve B_L^e+m'\breve B_L^e}{\hat Q_{zx,e,L}},
\qquad
\hat Q_{zx,e,L}=(z^{\sr,e})'E_Lx^\perp.
\]

\medskip
\noindent\emph{Consistency and rate.}
Weyl's inequality, Assumption~\ref{ass:weighted-denoising}(iv), and
Lemma~\ref{lem:nu_op} give
\[
\|\tilde S_e\|_{\mathrm{op}}
\le \lambda_{r+1,e}+\|\nu_e\|_{\mathrm{op}}=O_p(\sqrt{\rho_L^e}).
\]
By Assumption~\ref{ass:weighted-denoising}(vi),
$\|\varepsilon_e^\perp\|\le\|E_L^{1/2}\varepsilon\|=O_p(1)$,
so $\|\breve B_L^e\|\le\|\tilde S_e\|_{\mathrm{op}}
\|\varepsilon_e^\perp\|=O_p(\sqrt{\rho_L^e})$.
Since $\breve B_L^e$ is $\mathcal H_L^+$-measurable,
Assumption~\ref{ass:endog-mu-r}(i) implies
\[
\E\!\left[\big((g^{\re})'\breve B_L^e\big)^2\mid\mathcal H_L^+\right]
=\sigma_{\re}^2\|\breve B_L^e\|^2=O_p(\rho_L^e).
\]
Thus $(g^{\re})'\breve B_L^e=O_p(\sqrt{\rho_L^e})$ by conditional
Markov's inequality. The first conclusion of
Lemma~\ref{lem:endogenous-leading-term} gives
$m'\breve B_L^e=o_p(\sqrt{\rho_L^e})$.
Since $\hat Q_{zx,e,L}/\kappa_L\xrightarrow{p}Q_{zx,e}^{\sr}\ne0$,
Assumption~\ref{ass:weighted-denoising}(i) yields
\[
\hat\beta_{\sr,e}-\beta
=O_p\!\left(\frac{\sqrt{\rho_L^e}}{\kappa_L}\right)=o_p(1).
\]

\medskip
\noindent\emph{Asymptotic normality.}
Under the additional hypotheses, Lemma~\ref{lem:B15} gives
\begin{equation}\label{eq:thm32-exposure-limits}
\frac{\|\breve B_L^e\|^2}{\rho_L^e}\xrightarrow{p}Q_{B,C,e},
\qquad
\frac{\sum_n(\breve B_{nL}^e)^4}{(\rho_L^e)^2}\xrightarrow{p}0.
\end{equation}
These limits already account for the fitted component of the structural
error through Assumption~\ref{ass:weighted-denoising}(vii) and
\eqref{eq:chi-control-transfer}.
Conditional on $\mathcal H_L^+$, the summands
$Y_{nL}:=g_n^{\re}\breve B_{nL}^e/\sqrt{\rho_L^e}$
are independent and centered. By Assumption~\ref{ass:endog-mu-r}(i)
and \eqref{eq:thm32-exposure-limits},
\begin{align*}
\sum_n\E[Y_{nL}^2\mid\mathcal H_L^+]
&=\sigma_{\re}^2\frac{\|\breve B_L^e\|^2}{\rho_L^e}
\xrightarrow{p}\sigma_{\re}^2Q_{B,C,e}>0,\\
\sum_n\E[Y_{nL}^4\mid\mathcal H_L^+]
&\le K_{\re}\frac{\sum_n(\breve B_{nL}^e)^4}{(\rho_L^e)^2}=o_p(1).
\end{align*}
The conditional Lyapunov ratio is therefore $o_p(1)$.
Every subsequence admits a further subsequence along which both
moment limits hold almost surely. Applying the conditional Lyapunov
theorem along that subsequence and integrating the bounded conditional
distribution functions gives
$\sum_nY_{nL}\xrightarrow{d}N(0,\sigma_{\re}^2 Q_{B,C,e})$
for the full sequence. Since $m'\breve B_L^e=o_p(\sqrt{\rho_L^e})$,
Slutsky's theorem yields
\begin{equation}\label{eq:dniv_normality}
\frac{\kappa_L}{\sqrt{\rho_L^e}}(\hat\beta_{\sr,e}-\beta)
=\frac{\sum_n Y_{nL}+o_p(1)}{\hat Q_{zx,e,L}/\kappa_L}
\xrightarrow{d}N\!\left(0,\frac{\sigma_{\re}^2 Q_{B,C,e}}
{(Q_{zx,e}^{\sr})^2}\right).
\end{equation}

\medskip
\noindent\emph{Feasible inference.}
Let $\odot$ denote componentwise multiplication.
Given $\mathcal H_L^+$, $\sum_nY_{nL}^2$ has mean
$\sigma_{\re}^2 Q_{B,C,e}+o_p(1)$ and, by independence, variance
at most $\sum_n\E[Y_{nL}^4\mid\mathcal H_L^+]=o_p(1)$.
Conditional Chebyshev's inequality gives
\begin{equation}\label{eq:thm32-recentered-variance}
\frac{\|g^{\re}\odot\breve B_L^e\|^2}{\rho_L^e}
=\sum_nY_{nL}^2\xrightarrow{p}\sigma_{\re}^2 Q_{B,C,e}.
\end{equation}
We first replace $g^{\re}$ by $\hat g^{\sr}$.
Since $\hat g^{\sr}-g^{\re}=a_L-\Pi_{ \hat V_e^{(r)}}g^{\re}$ and
\[
\E[\|\Pi_{ \hat V_e^{(r)}}g^{\re}\|^2\mid\mathcal H_L^+]
=\sigma_{\re}^2\operatorname{tr}(\Pi_{ \hat V_e^{(r)}})=r\sigma_{\re}^2,
\]
the projected component $\Pi_{ \hat V_e^{(r)}}g^{\re}$ has norm $O_p(1)$
for fixed $r$. By \eqref{eq:thm32-exposure-limits},
$\|\breve B_L^e\|_\infty\le(\sum_n(\breve B_{nL}^e)^4)^{1/4}
=o_p(\sqrt{\rho_L^e})$. Hence Lemma~\ref{lem:endogenous-leading-term} gives
\[
\|(\hat g^{\sr}-g^{\re})\odot\breve B_L^e\|
\le\|a_L\odot\breve B_L^e\|
+\|\Pi_{ \hat V_e^{(r)}}g^{\re}\|\,\|\breve B_L^e\|_\infty
=o_p(\sqrt{\rho_L^e}).
\]
To replace the structural errors by regression residuals, write
\[
\hat B_L^e:=S'E_L\hat\eta
=\breve B_L^e-(\hat\beta_{\sr,e}-\beta)X_L^{\sr,e},
\qquad X_L^{\sr,e}=\tilde S_e'x_e^\perp.
\]
Since $\tilde S_e$ is $\mathcal H_L^+$-measurable,
Lemma~\ref{lem:residual-regressor-exposure} applies
to $g^{\re}$ under Assumption~\ref{ass:endog-mu-r}(i).
Together with Condition~\ref{cond:share}(vi), it gives
\[
\|g^{\re}\odot X_L^{\sr,e}\|^2
=O_p\left(
\|\tilde S_e\|_{\mathrm{op}}\|\tilde S_e\|_F
\right)
=o_p(\kappa_L^2).
\]
Moreover, Condition~\ref{cond:share}(vi) implies
\[
\|\tilde S_e\|_{\mathrm{op}}^2
\leq
\|\tilde S_e\|_{\mathrm{op}}\|\tilde S_e\|_F
=o_p(\kappa_L^2),
\qquad
A_{m,L}\|\tilde S_e\|_{\mathrm{op}}
=o_p(\kappa_L).
\]
Since $\|x_e^\perp\|=O_p(1)$ by Assumption~\ref{ass:weighted-shocks-errors}(iv)
and $\|X_L^{\sr,e}\|_\infty\le\|\tilde S_e\|_{\mathrm{op}}\|x_e^\perp\|$,
\[
\|\hat g^{\sr}\odot X_L^{\sr,e}\|
\le \|g^{\re}\odot X_L^{\sr,e}\|
+(A_{m,L}+\|\Pi_{ \hat V_e^{(r)}}g^{\re}\|)
\|\tilde S_e\|_{\mathrm{op}}\|x_e^\perp\|=o_p(\kappa_L).
\]
Combining the two replacements with the estimation rate gives
\begin{align*}
\|\hat g^{\sr}\odot\hat B_L^e-g^{\re}\odot\breve B_L^e\|
&\le\|(\hat g^{\sr}-g^{\re})\odot\breve B_L^e\|
+|\hat\beta_{\sr,e}-\beta|\,\|\hat g^{\sr}\odot X_L^{\sr,e}\|
=o_p(\sqrt{\rho_L^e}).
\end{align*}
The reverse triangle inequality and the first-stage limit now yield
\[
\frac{\kappa_L^2}{\rho_L^e} \Vest_{\sr,e}(\hat g^{\sr})
=\frac{\|\hat g^{\sr}\odot\hat B_L^e\|^2/\rho_L^e}
{(\hat Q_{zx,e,L}/\kappa_L)^2}
\xrightarrow{p}\frac{\sigma_{\re}^2Q_{B,C,e}}{(Q_{zx,e}^{\sr})^2}>0.
\]
By Slutsky's theorem,
\[
\frac{\hat\beta_{\sr,e}-\beta}{\sqrt{ \Vest_{\sr,e}(\hat g^{\sr})}}
\xrightarrow{d}N(0,1).\qedhere
\]
\end{proof}

\begin{proof}[Proof of Corollary~\ref{cor:variance-equivalence}]
Both variance estimators use the same residuals and denominator.
It therefore suffices to control the change in the weighted exposures.
Under Assumption~\ref{ass:weighted-shocks-errors}(i),
\[
\E[\|\Pi_{ \hat V_e^{(r)}}g\|^2\mid\mathcal G_L]=r\sigma_g^2,
\]
so $\|\hat g^{\sr}-g\|=\|\Pi_{ \hat V_e^{(r)}}g\|=O_p(1)$ for fixed $r$.
Lemma~\ref{lem:B15} gives
$\|\breve B_L^e\|_\infty\le(\sum_n(\breve B_{nL}^e)^4)^{1/4}
=o_p(\sqrt{\rho_L^e})$. By Assumptions~\ref{ass:weighted-shocks-errors}(iv)
and \ref{ass:weighted-denoising}(iv), Weyl's inequality, and
Lemma~\ref{lem:nu_op},
\[
\|X_L^{\sr,e}\|_\infty
\le(\lambda_{r+1,e}+\|\nu_e\|_{\mathrm{op}})\|x_e^\perp\|
=O_p(\sqrt{\rho_L^e}).
\]
Consistency in Theorem~\ref{thm:weighted-dniv-controls} then implies
\[
\|\hat B_L^e\|_\infty
\le\|\breve B_L^e\|_\infty+
|\hat\beta_{\sr,e}-\beta|\,\|X_L^{\sr,e}\|_\infty
=o_p(\sqrt{\rho_L^e}).
\]
Consequently,
\begin{equation}\label{eq:shock-replacement-exogenous}
\|(\hat g^{\sr}-g)\odot\hat B_L^e\|
\le\|\hat g^{\sr}-g\|\,\|\hat B_L^e\|_\infty=o_p(\sqrt{\rho_L^e}).
\end{equation}
By the reverse triangle inequality, \eqref{eq:shock-replacement-exogenous},
and $\hat Q_{zx,e,L}/\kappa_L\xrightarrow{p}Q_{zx,e}^{\sr}\ne0$,
\[
\frac{\kappa_L}{\sqrt{\rho_L^e}}
\left|\sqrt{ \Vest_{\sr,e}(\hat g^{\sr})}-\sqrt{ \Vest_{\sr,e}(g)}\right|
\le\frac{\|(\hat g^{\sr}-g)\odot\hat B_L^e\|}
{\sqrt{\rho_L^e}\,|\hat Q_{zx,e,L}/\kappa_L|}=o_p(1).
\]
Theorem~\ref{thm:weighted-dniv-controls} gives a strictly positive
probability limit for $\kappa_L^2 \Vest_{\sr,e}(g)/\rho_L^e$.
The two normalized standard errors therefore converge to the same
positive limit. It follows that
\[
\frac{\kappa_L^2}{\rho_L^e}
\big[ \Vest_{\sr,e}(\hat g^{\sr})- \Vest_{\sr,e}(g)\big]=o_p(1),
\qquad
\frac{ \Vest_{\sr,e}(\hat g^{\sr})}{ \Vest_{\sr,e}(g)}\xrightarrow{p}1.
\qedhere
\]

\end{proof}

\subsection{Robustness to rank overestimation}
\label{sec:rank-overestimation}
In practice, researchers may remove more singular
directions than necessary. The following corollary
establishes that asymptotic normality and feasible
inference remain valid under fixed rank overestimation,
even when the additional singular directions cannot
be consistently estimated.

\begin{corollary}
\label{cor:rank-overestimation}
Let $1\leq r_0<r$ be fixed and suppose
$\|M_{U_e^{(r_0)}}h_e\|=o_p(1)$.
Impose the conditions for asymptotic normality in
Theorem~\ref{thm:weighted-dniv-controls} or
Theorem~\ref{thm:Weighted_denoised_SSIV with_endogenous_shocks}
at rank $r_0$, except for the first-stage condition,
which is imposed at rank $r$.
Then the corresponding asymptotic normality result holds
at rank $r$, with $Q_{B,C,e}$ evaluated at $r_0$ and
$Q_{zx,e}^{\sr}$ at $r$.
Under the additional inference conditions at $r_0$,
variance consistency and studentization also hold at $r$,
as does Corollary~\ref{cor:variance-equivalence}
under exogenous shocks.
\end{corollary}

\begin{proof}[Proof of Corollary \ref{cor:rank-overestimation}]
For $j\in\{r_0,r\}$, write
\[
\tilde S_{e,j}:=M_{\hat U_e^{(j)}}S_e,
\qquad
\breve B_{L,j}^e:=\tilde S_{e,j}'\varepsilon_e^\perp.
\]
We use the same ordered sample singular vectors at
both ranks. We first show that
\begin{equation}
\label{eq:rank-overestimation-exposure}
\|\breve B_{L,r}^e-\breve B_{L,r_0}^e\|
=o_p(\sqrt{\rho_L^e}).
\end{equation}
Let $D=\tilde S_{e,r_0}-\tilde S_{e,r}$.
By the sample singular value decomposition,
\[
\operatorname{rank}(D)\leq r-r_0,
\qquad
S_e'D=D'D,
\qquad
D=M_{\hat U_e^{(r_0)}}D.
\]
Moreover, by Weyl's inequality, Assumption \ref{ass:weighted-denoising}(iv),
and Lemma \ref{lem:nu_op},
\[
\|D\|_{\mathrm{op}}
\leq \hat\lambda_{r_0+1,e}
\leq \lambda_{r_0+1,e}+\|\nu_e\|_{\mathrm{op}}
=O_p(\sqrt{\rho_L^e}).
\]
Since $\varepsilon=h+\xi$, we have
\[
\breve B_{L,r_0}^e-\breve B_{L,r}^e
=D'h_e+D'E_L^{1/2}\xi
-D'\Pi_{C,e}E_L^{1/2}\varepsilon.
\]
By Assumption \ref{ass:weighted-denoising}(vi) and conditional Jensen's inequality,
\[
\|h_e\|+\|\Pi_{C,e}E_L^{1/2}\varepsilon\|=O_p(1).
\]
Together with Lemma \ref{lem:subspace-perturbation}, Assumption \ref{ass:weighted-denoising}(vii),
and $\|M_{U_e^{(r_0)}}h_e\|=o_p(1)$, this gives
\[
\|M_{\hat U_e^{(r_0)}}h_e\|
+\|M_{\hat U_e^{(r_0)}}\Pi_{C,e}
E_L^{1/2}\varepsilon\|=o_p(1).
\]
Since $D=M_{\hat U_e^{(r_0)}}D$, it follows that
\[
\|D'h_e\|
+\|D'\Pi_{C,e}E_L^{1/2}\varepsilon\|
=o_p(\sqrt{\rho_L^e}).
\]
For the centered errors, Assumption \ref{ass:weighted-shocks-errors}(iii) gives
\begin{align*}
\E[\|D'E_L^{1/2}\xi\|^2\mid\mathcal H_L]
&=\operatorname{tr}
(D'E_L^{1/2}\Omega_LE_L^{1/2}D)\\
&\leq \bar\sigma^2 e_{\max,L}\|D\|_F^2
+\bar\gamma\|S_e'D\|_F^2\\
&\leq (r-r_0)
\left(
\bar\sigma^2 e_{\max,L}\|D\|_{\mathrm{op}}^2
+\bar\gamma\|D\|_{\mathrm{op}}^4
\right)\\
&=O_p\left(e_{\max,L}\rho_L^e
+(\rho_L^e)^2\right)
=o_p(\rho_L^e),
\end{align*}
where the second inequality uses $S_e'D=D'D$
and the last equality follows from Condition \ref{cond:share}(i)
and Lemma \ref{lem:conditional_share_energy}.
Conditional Markov's inequality therefore establishes
\eqref{eq:rank-overestimation-exposure}.

For $p=2,4$, the reverse triangle inequality gives
\[
\left|
\|\breve B_{L,r}^e\|_p
-\|\breve B_{L,r_0}^e\|_p
\right|
\leq
\|\breve B_{L,r}^e-\breve B_{L,r_0}^e\|_2
=o_p(\sqrt{\rho_L^e}).
\]
Hence, by Lemma \ref{lem:B15} at rank $r_0$,
\begin{equation}
\label{eq:rank-overestimation-moments}
\frac{\|\breve B_{L,r}^e\|^2}{\rho_L^e}
\xrightarrow{p} Q_{B,C,e},
\qquad
\frac{\sum_n(\breve B_{nL,r}^e)^4}
{(\rho_L^e)^2}
\xrightarrow{p}0.
\end{equation}
Under endogenous shocks, let
$R_r=M_{\hat V_e^{(r)}}$.
By nesting of the estimated singular spaces,
\[
\tilde S_{e,r}=\tilde S_{e,r_0}R_r,
\qquad
\breve B_{L,r}^e=R_r\breve B_{L,r_0}^e,
\qquad
\|R_rm\|\leq A_{m,L},
\]
where $A_{m,L}$ is evaluated at rank $r_0$.
Since $R_r$ is $\mathcal H_L$-measurable,
both
\[
\E[(m'\breve B_{L,r}^e)^2\mid\mathcal H_L]
\quad\text{and}\quad
\E[\|(R_rm)\odot\breve B_{L,r}^e\|^2
\mid\mathcal H_L]
\]
are bounded by
\[
A_{m,L}^2
\left\|
\E[\breve B_{L,r_0}^e(\breve B_{L,r_0}^e)'
\mid\mathcal H_L]
\right\|_{\mathrm{op}}
=o_p(\rho_L^e),
\]
by the conditional second-moment bound in the proof of
Lemma \ref{lem:endogenous-leading-term}.
Conditional Markov's inequality thus yields
\[
|m'\breve B_{L,r}^e|
+\|(R_rm)\odot\breve B_{L,r}^e\|
=o_p(\sqrt{\rho_L^e}).
\]
Under either shock specification,
\eqref{eq:rank-overestimation-moments}
and the conditional fourth-moment bound imply
that the conditional Lyapunov ratio is bounded
by a constant times
\[
\frac{\sum_n(\breve B_{nL,r}^e)^4}
{\|\breve B_{L,r}^e\|^4}
=o_p(1).
\]
The conditional Lyapunov theorem, the first-stage
limit at rank $r$, and Slutsky's theorem establish
the stated asymptotic normality.

For feasible inference, both the operator and
Frobenius norms of $\tilde S_{e,r}$ are bounded
by their counterparts at rank $r_0$.
The first restriction in Condition \ref{cond:share}(vi) therefore holds
at rank $r$. Under endogenous shocks, nesting gives
\[
\|R_r m\|\|\tilde S_{e,r}\|_{\mathrm{op}}
\le A_{m,L}\|\tilde S_{e,r_0}\|_{\mathrm{op}}
=o_p(\kappa_L),
\]
where $A_{m,L}$ is evaluated at rank $r_0$.
Moreover, \eqref{eq:rank-overestimation-moments}
implies
$\|\breve B_{L,r}^e\|_\infty=o_p(\sqrt{\rho_L^e})$.
Since $r$ is fixed, the projected component of
the centered shocks has norm $O_p(1)$.
Together with the preceding bound on
$\|(R_rm)\odot\breve B_{L,r}^e\|$,
replacing the centered shocks by the projected
shocks therefore contributes
$o_p(\sqrt{\rho_L^e})$ in Euclidean norm.
By \eqref{eq:residual-product-bound}, Condition \ref{cond:share}(vi), and the estimation
rate, replacing the structural errors by regression
residuals contributes at most
\[
O_p(\sqrt{\rho_L^e}/\kappa_L)o_p(\kappa_L)
=o_p(\sqrt{\rho_L^e}).
\]
Conditional Chebyshev's inequality,
\eqref{eq:rank-overestimation-moments},
and the reverse triangle inequality establish
variance consistency.
Studentization and the variance equivalence
under exogenous shocks follow by Slutsky's theorem.
\end{proof}

\subsection{Complete shares by row normalization}
\label{sec:ssiv-complete-shares}

We extend the results of Section~\ref{sec:denoised ssiv} to shares
that sum to one within each unit. For example, dividing employment in
each industry by total local employment gives a set of shares with a
common denominator. Even if the underlying employment counts are
conditionally independent, the shares generally depend on one another.
If the shares were conditionally independent as in
Assumption~\ref{ass:weighted-shocks-errors}(v), then
\[
0=\operatorname{Var}\!\left(\sum_n s_{\ell n}\,\middle|\,\mathcal F_L^0\right)
=\sum_n\operatorname{Var}(s_{\ell n}\mid\mathcal F_L^0).
\]
Each conditional variance would therefore be zero, implying $\rho_L^e=0$.

Retaining the independence of the primitives in
Assumption~\ref{ass:weighted-shocks-errors}(v), define
\[
A_{\ell n}=\psi_A(u_\ell,v_n,\omega_{\ell n}),\qquad
T_\ell=\sum_n A_{\ell n},\qquad
s_{\ell n}=
\begin{cases}
 A_{\ell n}/T_\ell & \text{if }T_\ell>0,\\
 1/N & \text{if }T_\ell=0.
\end{cases}
\]
The raw exposures $A_{\ell n}$ are thus conditionally
independent given $u$ and $v$. Under the conditions below,
fluctuations in row totals have no first-order effect on
the residualized IV moment. The same estimator and variance
formula~\eqref{eq:variance-dn} remain valid without
observing the raw exposures.

Write $\E_0$ and $\operatorname{Var}_0$ for moments conditional on
$\mathcal F_L^0$. In place of \eqref{eq:share-decomposition}, use
$P=\E_0 (S)$ and $\nu=S-P$, so $p_{\ell n}$ may depend on all the $v_j$.
Define
\[
\mu_{\ell n}=\E_0 (A_{\ell n}),\quad d_\ell=\sum_n\mu_{\ell n},\quad
p_{\ell n}^*=\frac{\mu_{\ell n}}{d_\ell},\quad
Z_{\ell n}=\frac{A_{\ell n}-\mu_{\ell n}}{d_\ell},\quad
R_\ell^*=\sum_n\E_0 (Z_{\ell n}^2).
\]
The entries of $Z$ are conditionally independent.
The ratio of conditional means $P^*=(p_{\ell n}^*)$ generally differs
from $P$. For any matrix $D$ with $L$ rows, write $D_e=E_L^{1/2}D$.

We impose the following conditions on the raw exposures and weights.
Let $L\asymp N$ and $k=Nq$, where $q\in(0,1]$
governs the sparsity of raw exposures and may
decrease with $N$. Assume $k/\log(L+N)\to\infty$.
The deterministic weights are positive, sum to one, and satisfy
$e_{\max,L}=O(L^{-1})$. For fixed $c_0,C_0>0$, assume almost surely, uniformly in $\ell,n,L$,
\[
0\le A_{\ell n}\le C_0,\quad \mu_{\ell n}\le C_0q,\quad
c_0k\le d_\ell\le C_0k,\quad
c_0k\le\sum_n\operatorname{Var}_0(A_{\ell n})\le C_0k.
\]
For fixed $r_0\ge1$, assume
\[
\Pr\{\lambda_{r_0}(P_e^*)\ge c_0/\sqrt N\}\to1,\qquad
\lambda_{r_0+1}(P_e^*)=o_p((Lk)^{-1/2}).
\]
Use rank $r_0$ for the population objects in
Assumption~\ref{ass:weighted-denoising}(vii) and \eqref{eq:QBCeL},
and a fixed rank $r\ge r_0$ for estimation.
Retain $\rho_L^e=\sum_\ell e_\ell^2\E\|\nu_{\ell\cdot}\|^2$.

\begin{proposition}\label{prop:ssiv-complete}
Suppose the preceding conditions, Assumptions~\ref{ass:weighted-shocks-errors}(iii),
\ref{ass:weighted-controls}(ii), \ref{ass:weighted-denoising}(vi)--(vii),
and Condition~\ref{cond:fourth-cumulant} hold.
Let the controls be $\mathcal H_L$-measurable with fixed dimension.
If $r>r_0$, also suppose $\|M_{U_e^{(r_0)}}h_e\|=o_p(1)$.
Let $Q_{B,C,e,L}$ in \eqref{eq:QBCeL} converge in probability to
$Q_{B,C,e}\in(0,\infty)$. For deterministic $\kappa_L>0$, assume
\[
\hat Q_{zx,e,L}:=(z^{\sr,e})'E_Lx^\perp,\qquad
\hat Q_{zx,e,L}/\kappa_L\xrightarrow{p}Q_{zx,e}^{\sr}\ne0,\qquad
\rho_L^e=o(\kappa_L^2).
\]
For exogenous shocks impose Assumption~\ref{ass:weighted-shocks-errors}(i)
and set $\sigma_0^2=\sigma_g^2$. For endogenous shocks impose
Assumption~\ref{ass:endog-mu-r} at rank $r_0$ and set
$\sigma_0^2=\sigma_{\re}^2$. Then $\rho_L^e\asymp(Lk)^{-1}$ and
\[
\frac{\kappa_L}{\sqrt{\rho_L^e}}(\hat\beta_{\sr,e}-\beta)
\xrightarrow{d}N\!\left(0,\frac{\sigma_0^2Q_{B,C,e}}{(Q_{zx,e}^{\sr})^2}\right).
\]
If $\|E_L^{1/2}x^\perp\|=O_p(1)$ and $k^{-1}=O(\kappa_L^2)$, then
for $a=\hat g^{\sr}$ under either specification, or $a=g$ under exogeneity,
\[
\frac{\kappa_L^2}{\rho_L^e} \Vest_{\sr,e}(a)
\xrightarrow{p}\frac{\sigma_0^2Q_{B,C,e}}{(Q_{zx,e}^{\sr})^2},
\qquad
\frac{\hat\beta_{\sr,e}-\beta}{\sqrt{ \Vest_{\sr,e}(a)}}
\xrightarrow{d}N(0,1).
\]
\end{proposition}

\begin{proof}[Proof of Proposition~\ref{prop:ssiv-complete}]
To isolate the effect of row normalization, observe that
\begin{equation}\label{eq:cs-rowidentity}
\operatorname{diag}(T_\ell/d_\ell)S_e=P_e^*+Z_e
\end{equation}
even on zero rows. Conditional Bernstein's inequality gives
$\Pr(T_\ell<d_\ell/2\mid\mathcal F_L^0)\le e^{-ck}$ for some $c>0$
and, by a union bound, $\max_\ell|T_\ell/d_\ell-1|=o_p(1)$.
Since $\E_0[(T_\ell/d_\ell-1)^2]\lesssim k^{-1}$ and
$\|s_{\ell\cdot}\|^2\le C_0/T_\ell$ on $T_\ell\ge d_\ell/2$,
centering \eqref{eq:cs-rowidentity} gives
$\E_0\|\nu_{\ell\cdot}-Z_{\ell\cdot}\|^2
\le\E_0[(T_\ell/d_\ell-1)^2\|s_{\ell\cdot}\|^2]\lesssim k^{-2}$.
Thus $R_\ell^*\asymp k^{-1}$ and $\sum_\ell e_\ell^2\asymp L^{-1}$ imply
\begin{equation}\label{eq:cs-R}
R_{\ell L}=R_\ell^*+O(k^{-3/2}),\qquad
\rho_L^e\asymp (Lk)^{-1}.
\end{equation}
For any unit vector $b$, $\E_0|Z_{\ell\cdot}b|^2\lesssim(Nk)^{-1}$
by conditional independence and
$\operatorname{Var}_0(A_{\ell n})\le C_0\mu_{\ell n}\lesssim k/N$.
On $T_\ell\ge d_\ell/2$,
$|(s_{\ell\cdot}-p_{\ell\cdot}^*)b|
\le 2|Z_{\ell\cdot}b-(T_\ell/d_\ell-1)p_{\ell\cdot}^*b|$.
Since $\|p_{\ell\cdot}^*\|\lesssim N^{-1/2}$ and the left side is
always at most two,
$\sup_{\|b\|=1}\E_0|(s_{\ell\cdot}-p_{\ell\cdot}^*)b|^2\lesssim(Nk)^{-1}$.
Applying conditional Cauchy--Schwarz to
$p_{\ell\cdot}^*-p_{\ell\cdot}
=\E_0[(T_\ell/d_\ell-1)(s_{\ell\cdot}-p_{\ell\cdot}^*)]$
in each direction yields
\begin{equation}\label{eq:cs-bias}
\|P_e-P_e^*\|_F\le\max_\ell\|p_{\ell\cdot}-p_{\ell\cdot}^*\|
\lesssim\frac{1}{\sqrt N\,k}=o(\sqrt{\rho_L^e}).
\end{equation}
The conditional row and column variance sums of $Z_e$ are $O((Lk)^{-1})$
and $\max_{\ell,n}|(Z_e)_{\ell n}|\lesssim1/(\sqrt L\,k)$.
Applying \citet[Corollary 3.12 and Remark 3.13]{BandeiraHandel2016}
to its symmetric dilation gives $\|Z_e\|_{\mathrm{op}}=O_p(\sqrt{\rho_L^e})$
since $\log(L+N)=o(k)$.
As $\E_0\|\operatorname{diag}(T_\ell/d_\ell-1)P_e^*\|_F^2\lesssim(Nk)^{-1}$,
\eqref{eq:cs-rowidentity} and \eqref{eq:cs-bias} imply
$\|\nu_e\|_{\mathrm{op}}=O_p(\sqrt{\rho_L^e})$.
By Weyl's inequality, $\lambda_{r_0+1,e}=o_p(\sqrt{\rho_L^e})$ and
the rank-$r_0$ gap of $P_e$ exceeds $c_0/(2\sqrt N)$ with probability
tending to one. Hence Lemma~\ref{lem:subspace-perturbation} gives
$\delta_{U,e}+\delta_{V,e}=O_p(k^{-1/2})$ at rank $r_0$.

Applying both sample projections to \eqref{eq:cs-rowidentity} gives
\begin{equation}\label{eq:cs-two-sided}
\tilde S_e=M_{\hat U_e^{(r)}}(P_e^*+Z_e)M_{\hat V_e^{(r)}}
-M_{\hat U_e^{(r)}}\operatorname{diag}(T_\ell/d_\ell-1)\tilde S_e.
\end{equation}
The last term is $o_p(\sqrt{\rho_L^e})$ in operator norm since
$\|\tilde S_e\|_{\mathrm{op}}\le\lambda_{r_0+1,e}+\|\nu_e\|_{\mathrm{op}}$.
By nesting, the projection of $P_e$ on both sides has operator norm at most
$\delta_{U,e}\delta_{V,e}\|P_e\|_{\mathrm{op}}+\lambda_{r_0+1,e}
=o_p(\sqrt{\rho_L^e})$, since $\|P_e\|_{\mathrm{op}}=O(N^{-1/2})$.
Thus \eqref{eq:cs-bias} gives
\begin{equation}\label{eq:cs-linear}
\|\tilde S_e-M_{\hat U_e^{(r)}}Z_e M_{\hat V_e^{(r)}}\|_{\mathrm{op}}
=o_p(\sqrt{\rho_L^e}),\qquad
\|E_L^{1/2}\tilde S_e-E_LZ\|_F=o_p(\sqrt{\rho_L^e}).
\end{equation}
For the second bound, use $\|E_L^{1/2}\|_F=1$ on the first difference.
Projecting $Z_e$ changes it by a matrix of rank at most $2r$,
whose weighted Frobenius norm is at most
$2\sqrt{2re_{\max,L}}\|Z_e\|_{\mathrm{op}}$.

Recall that $a_{h,L}=M_{U_e^{(r_0)}}h_e$. We show that
\begin{equation}\label{eq:cs-mean}
\|\tilde S_e'h_e-Z_e'a_{h,L}\|
+\|\tilde S_e'\Pi_{C,e}E_L^{1/2}\varepsilon\|=o_p(\sqrt{\rho_L^e}).
\end{equation}
Assumption~\ref{ass:weighted-denoising}(vi)--(vii) and the subspace
bound give $\|h_e\|=O_p(1)$ and
$\|M_{\hat U_e^{(r)}}\Pi_{C,e}E_L^{1/2}\varepsilon\|=o_p(1)$,
proving the second bound. If $r>r_0$, alignment and nesting likewise give
$\|M_{\hat U_e^{(r)}}h_e\|+\|a_{h,L}\|=o_p(1)$.
If $r=r_0$, \eqref{eq:cs-linear} and the subspace bound give
$\tilde S_e'h_e=M_{V_e^{(r_0)}}Z_e'a_{h,L}+o_p(\sqrt{\rho_L^e})$.
Conditional on $\mathcal F_L^0$, the entries of $Z_e'a_{h,L}$ are
independent and centered, so
$\E_0\|\Pi_{V_e^{(r_0)}}Z_e'a_{h,L}\|^2
\le r_0\max_n\E_0[(Z_e'a_{h,L})_n^2]
\lesssim\|a_{h,L}\|^2/(Lk^2)=o_p(\rho_L^e)$.
This proves \eqref{eq:cs-mean}.

By \eqref{eq:cs-R}, $\E_0\|Z_e'a_{h,L}\|^2
=\sum_\ell e_\ell(a_{h,L})_\ell^2R_\ell^*
=\Psi_L^h+o_p(\rho_L^e)=O_p(\rho_L^e)$.
Expanding fourth moments using the entry bound on $Z_e$ gives
\[
\operatorname{Var}_0(\|Z_e'a_{h,L}\|^2)
\le\sum_n\E_0[(Z_e'a_{h,L})_n^4]
\lesssim\frac{\|a_{h,L}\|^2}{Lk^2}\E_0\|Z_e'a_{h,L}\|^2
=o_p((\rho_L^e)^2).
\]
Together with \eqref{eq:cs-mean}, conditional Chebyshev's and Markov's
inequalities give $\|\tilde S_e'h_e\|^2=\Psi_L^h+o_p(\rho_L^e)$
and $\sum_n(\tilde S_e'h_e)_n^4=o_p((\rho_L^e)^2)$.

For the centered errors, we apply Lemma~\ref{lem:quadratic-form} as in
\eqref{eq:exposure-bounds}--\eqref{eq:fourth}, replacing $T_L$ by
$E_L^{1/2}\tilde S_e$. Indeed, $\|E_L^{1/2}\tilde S_e\|_F^2
\le\|\tilde S_e\|_{\mathrm{op}}^2=O_p(\rho_L^e)$ and
$\|E_L^{1/2}\tilde S_e\|_{\mathrm{op}}^2\le
e_{\max,L}\|\tilde S_e\|_{\mathrm{op}}^2=o_p(\rho_L^e)$.
Since $\|\tilde S_e\|_F\le\|S_e\|_F=O_p(k^{-1/2})$ by the row bounds,
$\|S_e'\tilde S_e\|_F^2=\|\tilde S_e'\tilde S_e\|_F^2
\le\|\tilde S_e\|_{\mathrm{op}}^2\|\tilde S_e\|_F^2=O_p(\rho_L^e/k)$.
Thus the common errors contribute $o_p(\rho_L^e)$ to the conditional
second moment, and \eqref{eq:cs-linear} gives
\[
\|\tilde S_e'E_L^{1/2}\xi\|^2
=\sum_\ell e_\ell^2\sigma_{\ell,L}^2(\prim_\ell)\|Z_{\ell\cdot}\|^2
+o_p(\rho_L^e),\qquad
\sum_n(\tilde S_e'E_L^{1/2}\xi)_n^4=o_p((\rho_L^e)^2).
\]
The cross product with $\tilde S_e'h_e$ is $o_p(\rho_L^e)$ since the
conditional covariance of $\tilde S_e'E_L^{1/2}\xi$ given $\mathcal H_L$
has operator norm $o_p(\rho_L^e)$.

By \eqref{eq:cs-R}, the weighted sum has expectation $\E\Psi_L^0+o(\rho_L^e)$.
Its variance given $\mathcal F_L^0$ is $O(k^{-3}\sum_\ell e_\ell^4)$
by conditional independence and $|Z_{\ell n}|\lesssim k^{-1}$.
In its conditional mean, resampling $\prim_\ell$ changes one term by
$O(e_\ell^2/k)$. Resampling $v_n$ changes each $d_\ell$ and row variance
sum of $A$ by $O(k/N)$, hence each $R_\ell^*$ by $O((Nk)^{-1})$.
The Efron--Stein inequality bounds the variance of this mean by
$O(k^{-2}\{\sum_\ell e_\ell^4+N^{-1}(\sum_\ell e_\ell^2)^2\})
=o((\rho_L^e)^2)$.
Moreover, $\E_0\|\nu_{\ell\cdot}\|^4\lesssim k^{-2}$ and, for $\ell\ne j$,
$\E_0[(\nu_{\ell\cdot}\nu_{j\cdot}')^2]\lesssim R_{jL}/(Nk)$
by conditional independence across rows and the directional bound above. Thus
$\Psi_L^\gamma\le\bar\gamma\,\E_0\|\nu_e'\nu_e\|_F^2=O(\rho_L^e/k)$.
By \eqref{eq:cs-mean},
$\breve B_L^e=\tilde S_e'h_e+\tilde S_e'E_L^{1/2}\xi+o_p(\sqrt{\rho_L^e})$.
Combining these bounds with \eqref{eq:QBCeL} yields
\begin{equation}\label{eq:cs-stability}
\frac{\|\breve B_L^e\|^2}{\rho_L^e}\xrightarrow{p}Q_{B,C,e},\qquad
\frac{\sum_n(\breve B_{nL}^e)^4}{(\rho_L^e)^2}\xrightarrow{p}0.
\end{equation}
Under exogeneity, set $m=0$ so $g^{\re}=g$. Under endogeneity, nesting gives
$\breve B_L^e=M_{\hat V_e^{(r)}}\breve B_{L,r_0}^e$ and
$\|a_L\|=\|M_{\hat V_e^{(r)}}m\|\le A_{m,L}$ with $A_{m,L}$
evaluated at rank $r_0$.
Applying the conditional second-moment bound in the proof of
Lemma~\ref{lem:endogenous-leading-term} at rank $r_0$ as in the proof of
Corollary~\ref{cor:rank-overestimation} gives
$|m'\breve B_L^e|+\|a_L\odot\breve B_L^e\|=o_p(\sqrt{\rho_L^e})$.
Condition on $\mathcal G_L$ under exogeneity and $\mathcal H_L^+$
under endogeneity. By \eqref{eq:cs-stability}, the sum of conditional
fourth moments of $g_n^{\re}\breve B_{nL}^e/\sqrt{\rho_L^e}$ is $o_p(1)$.
The conditional Lyapunov theorem and Chebyshev's inequality therefore give
\[
\frac{g'\breve B_L^e}{\sqrt{\rho_L^e}}
\xrightarrow{d}N(0,\sigma_0^2Q_{B,C,e}),\qquad
\frac{\|g^{\re}\odot\breve B_L^e\|^2}{\rho_L^e}
\xrightarrow{p}\sigma_0^2Q_{B,C,e}.
\]
Since $\hat\beta_{\sr,e}-\beta=g'\breve B_L^e/\hat Q_{zx,e,L}$,
the first-stage limit gives the stated asymptotic normality.

For feasible inference, $\hat g^{\sr}-g^{\re}
=a_L-\Pi_{\hat V_e^{(r)}}g^{\re}$, where the projected component has
conditional expected squared norm $r\sigma_0^2$.
Since $\|\breve B_L^e\|_\infty=o_p(\sqrt{\rho_L^e})$,
$\|(a-g^{\re})\odot\breve B_L^e\|=o_p(\sqrt{\rho_L^e})$
for either admissible $a$.
Since $\|g^{\re}\|_\infty^4\le\sum_n(g_n^{\re})^4=O_p(N)$,
$\|a\|_\infty\le\|a_L\|+O_p(N^{1/4})$.
Also, Assumption~\ref{ass:endog-mu-r}(ii) at rank $r_0$ gives
$\|a_L\|\|\tilde S_e\|_{\mathrm{op}}
=o_p(\sqrt{\rho_L^e/e_{\max,L}})=o_p(k^{-1/2})$
under endogeneity. Since $L\asymp N$ and $k^{-1}=O(\kappa_L^2)$,
\[
\|a\odot X_L^{\sr,e}\|
\le\|a\|_\infty\|\tilde S_e\|_{\mathrm{op}}\|x_e^\perp\|
=O_p(N^{1/4}\sqrt{\rho_L^e})+o_p(k^{-1/2})=o_p(\kappa_L).
\]
Since $\hat B_L^e-\breve B_L^e=-(\hat\beta_{\sr,e}-\beta)X_L^{\sr,e}$,
the estimation rate gives
$\|a\odot\hat B_L^e-g^{\re}\odot\breve B_L^e\|=o_p(\sqrt{\rho_L^e})$.
The variance and studentized limits follow from
\eqref{eq:variance-dn} and Slutsky's theorem.
\end{proof}

\section{Auxiliary lemmas and proofs}\label{app:auxiliary}

\begin{proof}[Proof of Lemma~\ref{lem:quadratic-form}]
Since $\xi$ is conditionally centered, the fourth cumulant identity gives
\[
\operatorname{Cov}(\xi_i\xi_j,\xi_k\xi_m\mid\mathcal H_L)
=\Omega_{ik,L}\Omega_{jm,L}+\Omega_{im,L}\Omega_{jk,L}
 +\operatorname{cum}_{ijkm,L}.
\]
Multiply by $A_{ij}A_{km}$ and sum over $i,j,k,m$. By symmetry of
$A$ and $\Omega_L$, each covariance product contributes
$\operatorname{tr}(A\Omega_L A\Omega_L)$. This proves
\eqref{eq:quadratic-form-variance}. Condition~\ref{cond:fourth-cumulant}
bounds the remaining sum and gives \eqref{eq:quadratic-form-bound}.
\end{proof}

\begin{proof}[Proof of Corollary~\ref{cor:iid-errors}]
With comparable weights,
Lemma~\ref{lem:weighted_share_bounds} gives
\[
e_{\max,L}\|\nu_e\|_{\mathrm{op}}^2
\le
\frac{e_{\max,L}}{\min_\ell e_\ell}
\|E_L\nu\|_{\mathrm{op}}^2
=o_p(\rho_L^e).
\]
By Weyl's inequality,
$\|\tilde S_e\|_{\mathrm{op}}
\le\lambda_{r+1,e}+\|\nu_e\|_{\mathrm{op}}$.
Since
\[
M_C\tilde S_e-\nu_e-(P_e-P_e^{(r)})
=
P_e^{(r)}-\Pi_{\hat U_e^{(r)}}S_e
-\Pi_{C,e}\tilde S_e
\]
has bounded rank and operator norm at most
$2(\lambda_{r+1,e}+\|\nu_e\|_{\mathrm{op}})$,
using $\|E_L^{1/2}\|_F=1$ gives
\[
\begin{aligned}
\|E_L^{1/2}M_C\tilde S_e-E_L\nu\|_F
&\lesssim
\lambda_{r+1,e}
+\sqrt{e_{\max,L}}\|\nu_e\|_{\mathrm{op}}
=o_p(\sqrt{\rho_L^e})
\end{aligned}
\]
by Assumption~\ref{ass:weighted-denoising}(iv).
Lemma~\ref{lem:weighted_share_bounds} and the
triangle inequality therefore yield
\[
\frac{\|E_L^{1/2}M_C\tilde S_e\|_F^2}{\rho_L^e}
\xrightarrow{p}1,
\qquad
\|E_L^{1/2}M_C\tilde S_e\|_{\mathrm{op}}^2
=o_p(\rho_L^e).
\]
Since $\breve B_L^e=\tilde S_e'M_C E_L^{1/2}\varepsilon$,
conditional independence and homoskedasticity imply
\[
\E[\|\breve B_L^e\|^2\mid\mathcal H_L]
=\sigma_\xi^2\|E_L^{1/2}M_C\tilde S_e\|_F^2.
\]
Moreover, conditional independence and the fourth-moment
bound give
\[
\begin{aligned}
&\operatorname{Var}(\|\breve B_L^e\|^2\mid\mathcal H_L)
+\sum_n\E[(\breve B_{nL}^e)^4\mid\mathcal H_L]
\lesssim
\|E_L^{1/2}M_C\tilde S_e\|_{\mathrm{op}}^2
\|E_L^{1/2}M_C\tilde S_e\|_F^2
=o_p((\rho_L^e)^2).
\end{aligned}
\]
Indeed, only the diagonal fourth cumulants remain
in \eqref{eq:quadratic-form-variance}, and the sum
of fourth powers of the column norms is bounded by
the largest squared column norm times the squared
Frobenius norm.
Conditional Chebyshev's and Markov's inequalities
therefore yield
\[
\frac{\|\breve B_L^e\|^2}{\rho_L^e}
\xrightarrow{p}\sigma_\xi^2,
\qquad
\frac{\sum_n(\breve B_{nL}^e)^4}{(\rho_L^e)^2}
\xrightarrow{p}0.
\]
These establish \eqref{eq:sample_energy} and
\eqref{eq:sample_fourth} with $Q_{B,C,e}=\sigma_\xi^2$.
Conditional on $\mathcal G_L$ for $g$ or
$\mathcal H_L^+$ for $g^{\re}$, the Lyapunov ratio
is bounded by a constant times
\[
\frac{\sum_n(\breve B_{nL}^e)^4}
{\|\breve B_L^e\|^4}=o_p(1).
\]
Under endogenous shocks,
Lemma~\ref{lem:endogenous-leading-term} also gives
$m'\breve B_L^e=o_p(\sqrt{\rho_L^e})$.
The conditional Lyapunov theorem, the corresponding
first-stage limit, and Slutsky's theorem establish
the stated asymptotic normality.
Consistency follows from
Assumption~\ref{ass:weighted-denoising}(i).

For feasible inference, Condition \ref{cond:share}(vi) gives
\[
\|\tilde S_e\|_{\mathrm{op}}^2
\leq
\|\tilde S_e\|_{\mathrm{op}}\|\tilde S_e\|_F
=o_p(\kappa_L^2).
\]
By \eqref{eq:sample_fourth}, the sum of squared
normalized shock contributions concentrates around
its conditional mean, and
$\|\breve B_L^e\|_\infty=o_p(\sqrt{\rho_L^e})$.
Lemma~\ref{lem:residual-regressor-exposure} gives
\[
\|g\odot X_L^{\sr,e}\|^2
=O_p\left(
\|\tilde S_e\|_{\mathrm{op}}\|\tilde S_e\|_F
\right)
=o_p(\kappa_L^2)
\]
under exogenous shocks, with the same bound for
$g^{\re}$ under Assumption~\ref{ass:endog-mu-r}(i).

The projected component of either centered shock
vector has norm $O_p(1)$ by its conditional second
moment and fixed $r$. Moreover,
\[
\|X_L^{\sr,e}\|_\infty
\le\|\tilde S_e\|_{\mathrm{op}}\|x_e^\perp\|
=o_p(\kappa_L).
\]
Under endogenous shocks, Lemma \ref{lem:endogenous-leading-term} and Condition \ref{cond:share}(vi)
further imply
\[
\|a_L\odot\breve B_L^e\|=o_p(\sqrt{\rho_L^e}),\qquad
A_{m,L}\|\tilde S_e\|_{\mathrm{op}}=o_p(\kappa_L).
\]
Hence replacing the centered shocks by the projected
shocks changes the weighted exposure vector by
$o_p(\sqrt{\rho_L^e})$.
Replacing the structural errors by regression
residuals contributes at most
\[
|\hat\beta_{\sr,e}-\beta|\,o_p(\kappa_L)
=o_p(\sqrt{\rho_L^e}).
\]
The reverse triangle inequality and Slutsky's theorem
establish variance consistency, studentization, and
the asserted variance equivalence.
\end{proof}

\begin{proof}[Proof of Proposition~\ref{prop:first_stage_preservation}]
We first bound the contribution of the leading singular directions
to the first-stage moment.
By Assumption~\ref{ass:weighted-shocks-errors}(i),
$\E[gg'\mid S]=\sigma_g^2 I_N$.
Since the sample singular vectors are measurable with respect to $S$,
\[
\E[( \hat V_{e,k}'g)^2\mid S]=\sigma_g^2.
\]
Moreover, Assumptions~\ref{ass:weighted-shocks-errors}(iv) and
\ref{ass:weighted-controls}(i) imply
\[
\max_\ell\E[x_\ell^2+\|C_{\ell\cdot}\|^2\mid S]\lesssim 1.
\]
Hence, by conditional Cauchy--Schwarz,
\[
\E\!\left[
| \hat V_{e,k}'g|(|x_\ell|+\|C_{\ell\cdot}\|)
\mid S
\right]\lesssim 1
\]
uniformly in $k$ and $\ell$. This bound allows $x$ to depend on $g$.

Since $z_e=S_eg$, the singular value decomposition gives
\[
\begin{aligned}
&\E\!\left[
|z_e'\Pi_{\hat U_e^{(r)}}x_e|
+\|z_e'\Pi_{\hat U_e^{(r)}}C_e\|
\mid S
\right]
\lesssim
\sum_{k=1}^r\hat\lambda_{k,e}
\sum_\ell\sqrt{e_\ell}\,|\hat U_{e,k}(\ell)|.
\end{aligned}
\]
Using $S_e \hat V_{e,k}=\hat\lambda_{k,e}\hat U_{e,k}$
and the nonnegativity of the shares, we obtain
\[
\begin{aligned}
\hat\lambda_{k,e}\sum_\ell\sqrt{e_\ell}\,
|\hat U_{e,k}(\ell)|
&=\sum_\ell e_\ell
\left|\sum_n s_{\ell n} \hat V_{e,k}(n)\right|
\le\sum_n s_{n,e}| \hat V_{e,k}(n)|
\le\left(\sum_n s_{n,e}^2\right)^{1/2}.
\end{aligned}
\]
Since $r$ is fixed and $\E[\sum_n s_{n,e}^2]=r_L^e$,
taking expectations and applying Jensen's and Markov's inequalities
gives
\begin{equation}\label{eq:removed_moment_rate}
|z_e'\Pi_{\hat U_e^{(r)}}x_e|
+\|z_e'\Pi_{\hat U_e^{(r)}}C_e\|
=O_p(\sqrt{r_L^e}).
\end{equation}
Assumptions~\ref{ass:weighted-shocks-errors}(iv) and
\ref{ass:weighted-controls}(i) also imply
$\|x_e\|+\|C_e\|_F=O_p(1)$.
Together with Assumption~\ref{ass:weighted-controls}(ii),
this gives
\[
\|(C_e'C_e)^{-1}C_e'x_e\|=O_p(1).
\]
Substituting
$x_e^\perp=x_e-C_e(C_e'C_e)^{-1}C_e'x_e$
and using \eqref{eq:removed_moment_rate}, we obtain
\[
\begin{aligned}
(z^{\sr,e})'E_Lx^\perp-z'E_Lx^\perp
&=-z_e'\Pi_{\hat U_e^{(r)}}x_e
+z_e'\Pi_{\hat U_e^{(r)}}C_e
(C_e'C_e)^{-1}C_e'x_e
=O_p(\sqrt{r_L^e}).
\end{aligned}
\]
This proves \eqref{eq:first_stage_preservation_bound}.
If $r_L^e=o(\kappa_L^2)$, dividing both sides by $\kappa_L$
shows that the two normalized first-stage moments have the
same probability limit whenever either limit exists.
\end{proof}

\begin{proof}[Proof of Proposition~\ref{prop:dn-original-signal}]
Since
\[
(z^{\sr,e})'E_Lx^\perp
=g'\tilde S_e'A_e^\perp \zeta + g'\tilde S_e'w_e^\perp,
\]
conditional independence across shocks and the moment
restrictions imply the stated conditional means and
\[
\begin{aligned}
\operatorname{Var}\bigl(
(z^{\sr,e})'E_Lx^\perp\mid\mathcal D_L\bigr)
&\lesssim
\|\tilde S_e'A_e^\perp\|_F^2
+\|\tilde S_e'w_e^\perp\|^2\\
&\le
\|\tilde S_e\|_{\mathrm{op}}^2
\bigl(\|A_e^\perp\|_F^2+\|w_e^\perp\|^2\bigr)
=o_p((\mu_L^{\sr})^2).
\end{aligned}
\]
Indeed, in the variance expansion of
$g'\tilde S_e'A_e^\perp \zeta$, the covariance
between two off-diagonal terms vanishes unless
their index pairs coincide up to permutation.
The remaining terms are bounded by the uniform
fourth-moment restriction.
Conditional Chebyshev's inequality therefore gives
\[
\frac{(z^{\sr,e})'E_Lx^\perp}{\mu_L^{\sr}}
\xrightarrow{p}1.
\]
Moreover, by \eqref{eq:dn-first-stage-preservation},
\[
\frac{\mu_L^{\sr}}{\mu_L}
=1-\frac{\pi\langle S_e-\tilde S_e,A_e^\perp\rangle_F}
{\mu_L}
\xrightarrow{p}1.
\]
The remaining conclusions follow by Slutsky's theorem.
\end{proof}

\begin{proof}[Proof of Lemma~\ref{lem:subspace-perturbation}]
Since the population and sample singular spaces have the same
dimension, the operator norm of the difference of their projectors
equals the sine of the largest principal angle. Thus, by
\eqref{eq:delta_U_V},
\[
\begin{aligned}
\delta_{U,e}
&=\|\Pi_{\hat U_e^{(r)}}-\Pi_{U_e^{(r)}}\|_{\mathrm{op}}
=\|M_{\hat U_e^{(r)}}U_e^{(r)}\|_{\mathrm{op}},\\
\delta_{V,e}
&=\|\Pi_{ \hat V_e^{(r)}}-\Pi_{V_e^{(r)}}\|_{\mathrm{op}}
=\|M_{ \hat V_e^{(r)}}V_e^{(r)}\|_{\mathrm{op}}.
\end{aligned}
\]
Using the population singular value decomposition,
$P_e=S_e-\nu_e$, and the identity
\[
M_{\hat U_e^{(r)}}S_e
=M_{\hat U_e^{(r)}}S_e M_{ \hat V_e^{(r)}},
\]
we obtain
\[
\begin{aligned}
\lambda_{r,e}\delta_{U,e}
&\le\|M_{\hat U_e^{(r)}}P_eV_e^{(r)}\|_{\mathrm{op}}\\
&\le\|M_{\hat U_e^{(r)}}S_e\|_{\mathrm{op}}
\|M_{ \hat V_e^{(r)}}V_e^{(r)}\|_{\mathrm{op}}
+\|\nu_e\|_{\mathrm{op}}
=\hat\lambda_{r+1,e}\delta_{V,e}
+\|\nu_e\|_{\mathrm{op}}.
\end{aligned}
\]
Applying the same argument to $P_e'$ and $S_e'$ gives
\[
\lambda_{r,e}\delta_{V,e}
\le\hat\lambda_{r+1,e}\delta_{U,e}
+\|\nu_e\|_{\mathrm{op}}.
\]
Combining the two inequalities and using Weyl's inequality,
$\hat\lambda_{r+1,e}\le\lambda_{r+1,e}+\|\nu_e\|_{\mathrm{op}}$,
yields
\[
\big(\Delta_{e,L}-\|\nu_e\|_{\mathrm{op}}\big)
\max\{\delta_{U,e},\delta_{V,e}\}
\le\|\nu_e\|_{\mathrm{op}}.
\]
Since $\|\nu_e\|_{\mathrm{op}}/\Delta_{e,L}=o_p(1)$,
with probability approaching one,
\[
\max\{\delta_{U,e},\delta_{V,e}\}
\le
\frac{\|\nu_e\|_{\mathrm{op}}}
{\Delta_{e,L}-\|\nu_e\|_{\mathrm{op}}}
\le
\frac{2\|\nu_e\|_{\mathrm{op}}}{\Delta_{e,L}}.
\]
This proves the lemma.
\end{proof}

\begin{proof}[Proof of Lemma~\ref{lem:conditional_share_energy}]
By conditional Jensen's inequality and
Lemma~\ref{lem:local-energy} with $w_\ell=1$,
\[
\E[(Z_L^0-\rho_L^e)^2]
\le
\E[(\|E_L\nu\|_F^2-\rho_L^e)^2]
=o((\rho_L^e)^2).
\]
Thus $Z_L^0/\rho_L^e\to1$ in $L^2$ and in probability.
Condition~\ref{cond:share}(i) further implies
\[
Z_L^0=\sum_\ell e_\ell^2R_{\ell L}
\le e_{\max,L}\sum_\ell e_\ell R_{\ell L}=o_p(1).
\]
It follows that $\rho_L^e\to0$.
\end{proof}

For the following arguments, define the row and column
contributions to $\|E_L\nu\|_F^2$ as
\[
A_{\ell L}:=e_\ell^2\sum_n\nu_{\ell n}^2,
\qquad
D_{nL}:=\sum_\ell e_\ell^2\nu_{\ell n}^2,
\qquad
\bar A_{\ell L}:=\E[A_{\ell L}],
\qquad
\bar D_{nL}:=\E[D_{nL}].
\]
Then
$\sum_\ell\bar A_{\ell L}
=\sum_n\bar D_{nL}=\rho_L^e$.

\begin{proof}[Proof of Lemma~\ref{lem:weighted_share_bounds}]
Lemma~\ref{lem:local-energy} with $w_\ell=1$
gives \eqref{eq:weighted_frobenius}.
To establish \eqref{eq:weighted_operator}, note that
\[
\|E_L\nu\|_{\mathrm{op}}^4
\le\operatorname{tr}[(E_L\nu\nu'E_L)^2]
=\sum_{\ell,j}\sum_{n,m}
e_\ell^2e_j^2\nu_{\ell n}\nu_{jn}\nu_{jm}\nu_{\ell m}.
\]
By Assumption~\ref{ass:weighted-shocks-errors}(v),
conditional independence and centering imply that each summand
has zero conditional expectation given $\mathcal F_L^0$
unless $\ell=j$ or $n=m$.
Counting the terms for which both equalities hold only once, we obtain
\[
\begin{aligned}
\E\|E_L\nu\|_{\mathrm{op}}^4
&\le\sum_\ell\E[A_{\ell L}^2]
+\sum_n\E[D_{nL}^2]
-\sum_{\ell,n}e_\ell^4\E[\nu_{\ell n}^4]\\
&\le C_s\left(
\sum_\ell\bar A_{\ell L}^2+\sum_n\bar D_{nL}^2
\right)\\
&\le C_s\rho_L^e
\left(\max_\ell\bar A_{\ell L}+\max_n\bar D_{nL}\right)
=o((\rho_L^e)^2),
\end{aligned}
\]
where the second inequality follows from
Assumption~\ref{ass:weighted-denoising}(iii),
the third uses
$\sum_\ell\bar A_{\ell L}=\sum_n\bar D_{nL}=\rho_L^e$,
and the last equality follows from
Assumption~\ref{ass:weighted-denoising}(ii).
This proves \eqref{eq:weighted_operator}.
\end{proof}

\begin{proof}[Proof of Lemma~\ref{lem:nu_op}]
Conditional on $\mathcal F_L^0$, the upper triangular entries of the
symmetric dilation of $\nu_e$ are independent, centered, and bounded
in absolute value by $b_L$. Its largest row variance sum is $\tau_L^2$,
and its operator norm is $\|\nu_e\|_{\mathrm{op}}$. If $b_L>0$,
\citet[Corollary~3.12 and Remark~3.13]{BandeiraHandel2016} give
\[
\Pr\big(\|\nu_e\|_{\mathrm{op}}>C\tau_L+t\mid\mathcal F_L^0\big)
\le\min\{1,(L+N)\exp(-ct^2/b_L^2)\},\qquad t>0.
\]
Integrating this bound against $8t^7$, splitting at
$b_L\sqrt{\log(2+L+N)/c}$, gives the moment bound. It also holds
when $b_L=0$ and after row deletion, which cannot increase the norm.
By Condition~\ref{cond:share}(ii)--(iii), the conditional eighth
moment is $O_p((\rho_L^e)^4)$. Conditional Markov's inequality
gives \eqref{eq:nu_op_rate}.
\end{proof}

\begin{proof}[Proof of Lemma~\ref{lem:oracle_share_bounds}]
Lemma~\ref{lem:conditional_share_energy} and
Condition~\ref{cond:share}(i) imply $\rho_L^e\to0$.
By Lemma~\ref{lem:nu_op},
$\|\nu_e\|_{\mathrm{op}}=O_p(\sqrt{\rho_L^e})$.
Since $\E[\|\nu_e\|_F^2\mid\mathcal F_L^0]
=\sum_\ell e_\ell R_{\ell L}=O_p(1)$,
conditional Markov's inequality gives $\|\nu_e\|_F=O_p(1)$.
Recall that $\mathcal T_L=E_L^{1/2}M_{U_e^{(r)}}S_e$.
Since $S_e=P_e+\nu_e$,
\[
\mathcal T_L-E_L\nu
=E_L^{1/2}M_{U_e^{(r)}}P_e
-E_L^{1/2}\Pi_{U_e^{(r)}}\nu_e.
\]
Using $\|E_L^{1/2}\|_F=1$,
$\|\Pi_{U_e^{(r)}}\|_F=\sqrt r$, and
$\|M_{U_e^{(r)}}P_e\|_{\mathrm{op}}=\lambda_{r+1,e}$,
we obtain
\begin{equation}\label{eq:T-J}
\|\mathcal T_L-E_L\nu\|_F
\le\lambda_{r+1,e}
+\sqrt{r e_{\max,L}}\,\|\nu_e\|_{\mathrm{op}}
=o_p(\sqrt{\rho_L^e}),
\end{equation}
where the last equality follows from
Assumption~\ref{ass:weighted-denoising}(iv) and
Condition~\ref{cond:share}(i).
Together with Lemma~\ref{lem:weighted_share_bounds}
and the triangle inequality, this proves \eqref{eq:Tfrob_op}.

For the common errors, since
$S'\mathcal T_L=S_e'M_{U_e^{(r)}}S_e$, we have
\[
\begin{aligned}
S'\mathcal T_L-\nu_e'\nu_e
&=P_e'M_{U_e^{(r)}}P_e
+P_e'M_{U_e^{(r)}}\nu_e
+\nu_e'M_{U_e^{(r)}}P_e
-\nu_e'\Pi_{U_e^{(r)}}\nu_e.
\end{aligned}
\]
The last term has rank at most $r$ and operator norm bounded by
$\|\nu_e\|_{\mathrm{op}}^2$.
Since $\|P_e\|_F=O_p(1)$ by Condition~\ref{cond:share}(iv),
\begin{equation}\label{eq:ST-G}
\begin{aligned}
\|S'\mathcal T_L-\nu_e'\nu_e\|_F
&\le\lambda_{r+1,e}
\big(\|P_e\|_F+2\|\nu_e\|_F\big)
+\sqrt r\,\|\nu_e\|_{\mathrm{op}}^2
=o_p(\sqrt{\rho_L^e}).
\end{aligned}
\end{equation}
Moreover,
\[
\begin{aligned}
\|\nu_e'\nu_e\|_F
&\le\|\nu_e\|_{\mathrm{op}}\|\nu_e\|_F
=O_p(\sqrt{\rho_L^e}),\\
\|M_{U_e^{(r)}}S_e\|_{\mathrm{op}}
&\le\lambda_{r+1,e}+\|\nu_e\|_{\mathrm{op}}
=O_p(\sqrt{\rho_L^e}).
\end{aligned}
\]
Combining these bounds with \eqref{eq:ST-G} gives
\begin{equation}\label{eq:c9-unweighted-bounds}
\begin{aligned}
\|S'\mathcal T_L\|_F^2
&=O_p(\rho_L^e),\\
\|S'\mathcal T_L\|_{\mathrm{op}}^2
&=\|M_{U_e^{(r)}}S_e\|_{\mathrm{op}}^4
=O_p((\rho_L^e)^2)
=o_p(\rho_L^e).
\end{aligned}
\end{equation}
Since $\|\Gamma_L\|_{\mathrm{op}}\le\bar\gamma$
by Assumption~\ref{ass:weighted-shocks-errors}(iii),
\eqref{eq:Hbounds} follows.
\end{proof}

\begin{lemma}\label{lem:local-energy}
Suppose Assumptions~\ref{ass:weighted-shocks-errors}(v) and
\ref{ass:weighted-denoising}(ii)--(iii) hold. For measurable
$w_\ell=w_{\ell,L}(\prim_\ell)$ with $0\le w_\ell\le\bar w<\infty$, let
$W_L(w):=\sum_{\ell,n}e_\ell^2 w_\ell\nu_{\ell n}^2$. Then
\[
\operatorname{Var}(W_L(w))
\le C\bigg(\sum_\ell\bar A_{\ell L}^2+\sum_n\bar D_{nL}^2\bigg)
=o((\rho_L^e)^2).
\]
In particular, $(W_L(w)-\E[W_L(w)])/\rho_L^e\xrightarrow{L^2}0$.
\end{lemma}

\begin{proof}[Proof of Lemma~\ref{lem:local-energy}]
The blocks $\prim_\ell$ and $(v_n,\omega_{1n},\ldots,\omega_{Ln})$
are independent by Assumption~\ref{ass:weighted-shocks-errors}(v).
Deleting a row or column leaves a statistic measurable
in the remaining blocks and removes at most $\bar w A_{\ell L}$ or
$\bar w D_{nL}$, respectively. The deletion form of the Efron--Stein
inequality and Assumption~\ref{ass:weighted-denoising}(iii) give
\[
\operatorname{Var}(W_L(w))
\le\bar w^2\bigg(\sum_\ell\E[A_{\ell L}^2]+\sum_n\E[D_{nL}^2]\bigg)
\le C_s\bar w^2\bigg(\sum_\ell\bar A_{\ell L}^2+\sum_n\bar D_{nL}^2\bigg).
\]
Both sets of means sum to $\rho_L^e$, and their maxima are
$o(\rho_L^e)$ by Assumption~\ref{ass:weighted-denoising}(ii).
\end{proof}

For completeness, let $\gamma_n=\gamma_{n,L}(v_n)$ and
$R_{\ell L}^\gamma=\sum_n\gamma_n v_{\ell n,L}$.
Expanding $\sum_{n,m}\gamma_n(\sum_\ell e_\ell\nu_{\ell n}\nu_{\ell m})^2$
conditional on $\mathcal F_L^0$, only terms with equal row indices
or $n=m$ contribute. Separating the terms where both coincide gives
\[
\begin{aligned}
\Psi_L^\gamma
&=\E[\|\Gamma_L^{1/2}\nu_e'\nu_e\|_F^2\mid\mathcal F_L^0]\\
&=\sum_\ell e_\ell^2R_{\ell L}R_{\ell L}^{\gamma}
+\sum_n\gamma_n C_{nL}^2
+\sum_{\ell,n}e_\ell^2\gamma_n
\big(\E[\nu_{\ell n}^4\mid\mathcal F_L^0]-2v_{\ell n,L}^2\big).
\end{aligned}
\]

\begin{lemma}\label{lem:common-error-gram}
Suppose Assumptions~\ref{ass:weighted-shocks-errors}(iii), \ref{ass:weighted-shocks-errors}(v), and
Condition~\ref{cond:share}(i)--(iii) hold.
If \(\Gamma_L\not\equiv0\), also impose
Condition~\ref{cond:share}(v). Then
\[
\frac{\|\Gamma_L^{1/2}\nu_e'\nu_e\|_F^2-\E[\Psi_L^\gamma]}
 {\rho_L^e}
\xrightarrow{L^2}0.
\]
\end{lemma}

\begin{proof}[Proof of Lemma~\ref{lem:common-error-gram}]
The result is immediate if $\Gamma_L\equiv0$. Otherwise, since
\[
\E\!\left[
\|\Gamma_L^{1/2}\nu_e'\nu_e\|_F^2
\mid\mathcal F_L^0
\right]=\Psi_L^\gamma,
\]
it suffices to show that
\[
\operatorname{Var}
\big(\|\Gamma_L^{1/2}\nu_e'\nu_e\|_F^2\big)
=o((\rho_L^e)^2).
\]
Consider the independent blocks in Lemma~\ref{lem:local-energy}.
Deleting row $\ell$ subtracts a positive semidefinite matrix of
rank at most one and trace $e_\ell\sum_n\nu_{\ell n}^2$ from
$\nu_e'\nu_e$. Both the original and the resulting Gram matrices
have operator norm bounded by $\|\nu_e\|_{\mathrm{op}}^2$.
Expanding the difference of their squares and using
$\|\Gamma_L\|_{\mathrm{op}}\le\bar\gamma$, the absolute change in
$\operatorname{tr}[\Gamma_L(\nu_e'\nu_e)^2]$ is therefore bounded by
\[
2\bar\gamma\|\nu_e\|_{\mathrm{op}}^2
e_\ell\sum_n\nu_{\ell n}^2.
\]
Deleting column $n$ removes the terms with $j=n$ or $k=n$ from
\[
\|\Gamma_L^{1/2}\nu_e'\nu_e\|_F^2
=\sum_{j,k}\gamma_{j,L}(v_j)
[(\nu_e'\nu_e)_{jk}]^2.
\]
Their sum is bounded by
\[
2\bar\gamma\sum_j[(\nu_e'\nu_e)_{jn}]^2
\le 2\bar\gamma\|\nu_e\|_{\mathrm{op}}^2
\sum_\ell e_\ell\nu_{\ell n}^2.
\]
By Assumption~\ref{ass:weighted-shocks-errors}(iii),
the remaining weights are measurable with respect to the
remaining blocks. Since each row and column norm is bounded by
$\|\nu_e\|_{\mathrm{op}}$, the Efron--Stein inequality gives
\[
\begin{aligned}
\operatorname{Var}
\big(\|\Gamma_L^{1/2}\nu_e'\nu_e\|_F^2\big)
&\lesssim
\E\!\left[
\|\nu_e\|_{\mathrm{op}}^4
\left\{
\sum_\ell\left(e_\ell\sum_n\nu_{\ell n}^2\right)^2
+\sum_n\left(\sum_\ell e_\ell\nu_{\ell n}^2\right)^2
\right\}
\right]\\
&\lesssim
\E[\|\nu_e\|_{\mathrm{op}}^6\|\nu_e\|_F^2].
\end{aligned}
\]
By Condition~\ref{cond:share}(v) and Minkowski's inequality,
the $L^4$ norm of any nonnegative linear combination of
$v_{\ell n,L}$ with deterministic coefficients is bounded by
$K_v$ times its expectation. The Paley--Zygmund inequality
therefore implies that each such linear combination exceeds
half its expectation with probability at least $1/(4K_v^2)$
whenever its expectation is positive.
Applying this observation to $e_\ell R_{\ell L}$, $C_{nL}$,
and $\sum_\ell e_\ell R_{\ell L}$,
Condition~\ref{cond:share}(i)--(ii) implies
\[
\max_\ell\E[e_\ell R_{\ell L}]=O(\rho_L^e),
\qquad
\max_n\E[C_{nL}]=O(\rho_L^e),
\qquad
\E\!\left[\sum_\ell e_\ell R_{\ell L}\right]=O(1).
\]
In particular,
\[
\rho_L^e
=\sum_\ell e_\ell^2\E[R_{\ell L}]
\le e_{\max,L}\sum_\ell e_\ell\E[R_{\ell L}]
\to0.
\]
Since $\sum_\ell e_\ell R_{\ell L}=\sum_n C_{nL}$,
\[
\begin{aligned}
&\sum_\ell\E[(e_\ell R_{\ell L})^4]
+\sum_n\E[C_{nL}^4]
\le K_v^4
\left\{
\sum_\ell(\E[e_\ell R_{\ell L}])^4
+\sum_n(\E[C_{nL}])^4
\right\}
=O((\rho_L^e)^3).
\end{aligned}
\]
Similarly,
$\E[(\sum_\ell e_\ell R_{\ell L})^4]=O(1)$.
Lemma~\ref{lem:nu_op} and Condition~\ref{cond:share}(iii)
therefore give
\[
\begin{aligned}
\E\|\nu_e\|_{\mathrm{op}}^8
&\lesssim
\sum_\ell\E[(e_\ell R_{\ell L})^4]
+\sum_n\E[C_{nL}^4]
+b_L^8\log^4(2+L+N)
=O((\rho_L^e)^3).
\end{aligned}
\]
Expanding $\|\nu_e\|_F^8=(\sum_{\ell,n}e_\ell\nu_{\ell n}^2)^4$
and grouping terms according to the number of distinct cells,
conditional independence and
$|\sqrt{e_\ell}\nu_{\ell n}|\le b_L$ give
\[
\E[\|\nu_e\|_F^8\mid\mathcal F_L^0]
\lesssim
\sum_{j=1}^4 b_L^{2(4-j)}
\left(\sum_\ell e_\ell R_{\ell L}\right)^j.
\]
Taking expectations yields $\E\|\nu_e\|_F^8=O(1)$.
Hence, by H\"older's inequality,
\[
\begin{aligned}
\operatorname{Var}
\big(\|\Gamma_L^{1/2}\nu_e'\nu_e\|_F^2\big)
&\lesssim
(\E\|\nu_e\|_{\mathrm{op}}^8)^{3/4}
(\E\|\nu_e\|_F^8)^{1/4}
=O((\rho_L^e)^{9/4})
=o((\rho_L^e)^2).
\end{aligned}
\]
This completes the proof.
\end{proof}

We next show that the fitted component of the error is asymptotically
negligible under both projections. Under the common conditions of
Lemmas~\ref{lem:c10} and~\ref{lem:oracle_sample_transfer},
Assumptions~\ref{ass:weighted-shocks-errors}(iii) and
\ref{ass:weighted-denoising}(vi), conditional Jensen's inequality,
and contraction of projections give
\[
\E\|\Pi_{C,e}E_L^{1/2}\varepsilon\|^2+\E\|h_e\|^2
\le 2\E\|E_L^{1/2}\varepsilon\|^2=O(1).
\]
In particular, $\|a_{h,L}\|\le\|h_e\|=O_p(1)$.
By Assumption~\ref{ass:weighted-denoising}(v), \ref{ass:weighted-denoising}(vii)
and Lemma~\ref{lem:subspace-perturbation},
\[
\begin{aligned}
\|M_{\hat U_e^{(r)}}\Pi_{C,e}E_L^{1/2}\varepsilon\|
&\le \|M_{U_e^{(r)}}\Pi_{C,e}E_L^{1/2}\varepsilon\|
+\delta_{U,e}\|\Pi_{C,e}E_L^{1/2}\varepsilon\|
=o_p(1).
\end{aligned}
\]
Moreover, Weyl's inequality, Assumption~\ref{ass:weighted-denoising}(iv),
and Lemma~\ref{lem:nu_op} imply
\[
\max\big\{
\|M_{U_e^{(r)}}S_e\|_{\mathrm{op}},
\|\tilde S_e\|_{\mathrm{op}}
\big\}
\le\lambda_{r+1,e}+\|\nu_e\|_{\mathrm{op}}
=O_p(\sqrt{\rho_L^e}).
\]
Since both projection matrices are symmetric and idempotent,
\[
\begin{aligned}
\|B_L^e-\mathcal T_L'\varepsilon\|
&\le \|M_{U_e^{(r)}}S_e\|_{\mathrm{op}}
\|M_{U_e^{(r)}}\Pi_{C,e}E_L^{1/2}\varepsilon\|
=o_p(\sqrt{\rho_L^e}),\\
\|\breve B_L^e-\tilde S_e'E_L^{1/2}\varepsilon\|
&\le \|\tilde S_e\|_{\mathrm{op}}
\|M_{\hat U_e^{(r)}}\Pi_{C,e}E_L^{1/2}\varepsilon\|
=o_p(\sqrt{\rho_L^e}).
\end{aligned}
\]
Substituting $\varepsilon=h+\xi$ yields, in Euclidean norm,
\begin{equation}\label{eq:chi-control-transfer}
\begin{aligned}
B_L^e
&=\mathcal T_L'\xi+S_e'a_{h,L}
+o_p(\sqrt{\rho_L^e}),\\
\breve B_L^e
&=\tilde S_e'E_L^{1/2}\xi+\tilde S_e'h_e
+o_p(\sqrt{\rho_L^e}).
\end{aligned}
\end{equation}

\begin{proof}[Proof of Lemma~\ref{lem:c10}]
Since $(U_e^{(r)})'a_{h,L}=0$ and $\|a_{h,L}\|=O_p(1)$,
Assumption~\ref{ass:weighted-denoising}(iv) gives
$\|P_e'a_{h,L}\|\le\lambda_{r+1,e}\|a_{h,L}\|
=o_p(\sqrt{\rho_L^e})$.
Thus, by \eqref{eq:chi-control-transfer},
\[
B_L^e=\nu_e'a_{h,L}+\mathcal T_L'\xi+o_p(\sqrt{\rho_L^e})
\]
in Euclidean norm. We first bound the two terms separately.

Since $h_e$ and $P_e$ are $\mathcal F_L^0$-measurable, so is $a_{h,L}$.
By Assumption~\ref{ass:weighted-shocks-errors}(v), the entries of
$\nu_e'a_{h,L}$ are independent and centered conditional on $\mathcal F_L^0$.
Since $\E[(\nu_e'a_{h,L})_n^2\mid\mathcal F_L^0]
=\sum_\ell e_\ell(a_{h,L})_\ell^2v_{\ell n,L}$,
Condition~\ref{cond:share}(ii)--(iii) gives
\[
\begin{aligned}
\E[\|\nu_e'a_{h,L}\|^2\mid\mathcal F_L^0]
&=\Psi_L^h\le\max_\ell(e_\ell R_{\ell L})\|a_{h,L}\|^2=O_p(\rho_L^e),\\
\max_n\E[(\nu_e'a_{h,L})_n^2\mid\mathcal F_L^0]
&\le b_L^2\|a_{h,L}\|^2=o_p(\rho_L^e).
\end{aligned}
\]
Expanding the fourth moments and using
$|\sqrt{e_\ell}\nu_{\ell n}|\le b_L$, we obtain
\[
\begin{aligned}
\operatorname{Var}(\|\nu_e'a_{h,L}\|^2\mid\mathcal F_L^0)
&\le\sum_n\E[(\nu_e'a_{h,L})_n^4\mid\mathcal F_L^0]\\
&\le 3\Psi_L^h\max_n\E[(\nu_e'a_{h,L})_n^2\mid\mathcal F_L^0]
+b_L^2\sum_\ell e_\ell(a_{h,L})_\ell^4R_{\ell L}\\
&\le 4b_L^2\|a_{h,L}\|^2\Psi_L^h=o_p((\rho_L^e)^2).
\end{aligned}
\]
Conditional Chebyshev's and Markov's inequalities therefore give
\[
\|\nu_e'a_{h,L}\|^2=\Psi_L^h+o_p(\rho_L^e),
\qquad
\sum_n(\nu_e'a_{h,L})_n^4=o_p((\rho_L^e)^2).
\]
Conditional on $\mathcal H_L$, $\mathcal T_L'\xi$ is centered with
covariance $\mathcal T_L'\Omega_L\mathcal T_L$.
By \eqref{eq:Tfrob_op} and \eqref{eq:c9-unweighted-bounds},
\begin{equation}\label{eq:exposure-bounds}
\begin{aligned}
\|\mathcal T_L\|_F^2+\|S'\mathcal T_L\|_F^2&=O_p(\rho_L^e),\\
\|\mathcal T_L\|_{\mathrm{op}}^2+\|S'\mathcal T_L\|_{\mathrm{op}}^2
&=o_p(\rho_L^e).
\end{aligned}
\end{equation}
Since $\Omega_L=\Sigma_{0,L}+S\Gamma_LS'$, the bounds on
$\Sigma_{0,L}$ and $\Gamma_L$ in
Assumption~\ref{ass:weighted-shocks-errors}(iii) imply
\begin{equation}\label{eq:sigma-bounds}
\begin{aligned}
\operatorname{tr}(\mathcal T_L'\Omega_L\mathcal T_L)&=O_p(\rho_L^e),
\qquad
\|\mathcal T_L'\Omega_L\mathcal T_L\|_{\mathrm{op}}=o_p(\rho_L^e),\\
\operatorname{tr}[(\mathcal T_L'\Omega_L\mathcal T_L)^2]
&\le\|\mathcal T_L'\Omega_L\mathcal T_L\|_{\mathrm{op}}
\operatorname{tr}(\mathcal T_L'\Omega_L\mathcal T_L)
=o_p((\rho_L^e)^2).
\end{aligned}
\end{equation}
We apply \eqref{eq:quadratic-form-bound} of Lemma~\ref{lem:quadratic-form}
to $\mathcal T_L\mathcal T_L'$ and to the outer product of each column
of $\mathcal T_L$. In the second application, we add the squared
conditional second moments and sum over $n$. Since
$\sum_n[(\mathcal T_L'\Omega_L\mathcal T_L)_{nn}]^2
\le\operatorname{tr}[(\mathcal T_L'\Omega_L\mathcal T_L)^2]$,
both $\operatorname{Var}(\|\mathcal T_L'\xi\|^2\mid\mathcal H_L)$
and $\sum_n\E[(\mathcal T_L'\xi)_n^4\mid\mathcal H_L]$ are bounded by
\[
\begin{aligned}
&3\operatorname{tr}[(\mathcal T_L'\Omega_L\mathcal T_L)^2]
+K_L
\big(\|\mathcal T_L\|_{\mathrm{op}}^2+\|S'\mathcal T_L\|_{\mathrm{op}}^2\big)
\big(\|\mathcal T_L\|_F^2+\|S'\mathcal T_L\|_F^2\big)
=o_p((\rho_L^e)^2).
\end{aligned}
\]
In the first application, we bound each Frobenius norm in the
cumulant term by the operator norm of the left factor times the
Frobenius norm of the right factor. In the second, we bound one
squared column norm in each product by the squared operator norm
and sum the other over columns.
The rate follows from \eqref{eq:exposure-bounds}--\eqref{eq:sigma-bounds}
and $K_L=O_p(1)$ in Condition~\ref{cond:fourth-cumulant}.
Conditional Chebyshev's and Markov's inequalities give
\begin{align}
\|\mathcal T_L'\xi\|^2-\operatorname{tr}(\mathcal T_L'\Omega_L\mathcal T_L)
&=o_p(\rho_L^e),\label{eq:energy}\\
\sum_n(\mathcal T_L'\xi)_n^4&=o_p((\rho_L^e)^2).\label{eq:fourth}
\end{align}
To evaluate the trace, write
\[
\operatorname{tr}(\mathcal T_L'\Omega_L\mathcal T_L)
=\|\Sigma_{0,L}^{1/2}\mathcal T_L\|_F^2
+\|\Gamma_L^{1/2}S'\mathcal T_L\|_F^2.
\]
By \eqref{eq:T-J} and \eqref{eq:ST-G}, replacing $\mathcal T_L$ by
$E_L\nu$ and $S'\mathcal T_L$ by $\nu_e'\nu_e$ changes each norm by
$o_p(\sqrt{\rho_L^e})$. Both norms are $O_p(\sqrt{\rho_L^e})$ by
\eqref{eq:exposure-bounds}, so
\begin{equation}\label{eq:c10-trace-approximation}
\operatorname{tr}(\mathcal T_L'\Omega_L\mathcal T_L)
=\sum_{\ell,n}e_\ell^2\sigma_{\ell,L}^2(\prim_\ell)\nu_{\ell n}^2
+\|\Gamma_L^{1/2}\nu_e'\nu_e\|_F^2+o_p(\rho_L^e).
\end{equation}
By Lemma~\ref{lem:local-energy} with $w_\ell=\sigma_{\ell,L}^2(\prim_\ell)$
and Lemma~\ref{lem:common-error-gram}, the two terms equal
$\E[\Psi_L^0]$ and $\E[\Psi_L^\gamma]$, respectively, up to $o_p(\rho_L^e)$.
Hence, by \eqref{eq:QBCeL},
\begin{equation}\label{eq:trace-limit}
\frac{\operatorname{tr}(\mathcal T_L'\Omega_L\mathcal T_L)+\Psi_L^h}{\rho_L^e}
=Q_{B,C,e,L}+o_p(1)\xrightarrow{p}Q_{B,C,e}.
\end{equation}
Finally, since $\nu_e'a_{h,L}$ is $\mathcal H_L$-measurable,
\eqref{eq:sigma-bounds} gives
\[
\E\!\left[\big\{(\nu_e'a_{h,L})'\mathcal T_L'\xi\big\}^2
\mid\mathcal H_L\right]
\le\|\nu_e'a_{h,L}\|^2
\|\mathcal T_L'\Omega_L\mathcal T_L\|_{\mathrm{op}}
=o_p((\rho_L^e)^2).
\]
Conditional Markov's inequality gives
$(\nu_e'a_{h,L})'\mathcal T_L'\xi=o_p(\rho_L^e)$.
Since $\|\nu_e'a_{h,L}\|+\|\mathcal T_L'\xi\|=O_p(\sqrt{\rho_L^e})$,
\eqref{eq:energy} yields
\[
\|B_L^e\|^2=\Psi_L^h+\operatorname{tr}(\mathcal T_L'\Omega_L\mathcal T_L)
+o_p(\rho_L^e).
\]
Together with \eqref{eq:trace-limit}, this proves \eqref{eq:B8energy}.
By the fourth-moment bound for $\nu_e'a_{h,L}$ and \eqref{eq:fourth},
\[
\|B_L^e\|_4
\le\|\nu_e'a_{h,L}\|_4+\|\mathcal T_L'\xi\|_4
+\|B_L^e-\nu_e'a_{h,L}-\mathcal T_L'\xi\|_2
=o_p(\sqrt{\rho_L^e}).
\]
Taking fourth powers proves \eqref{eq:B8fourth}.
\end{proof}

\begin{proof}[Proof of Lemma~\ref{lem:oracle_sample_transfer}]
By \eqref{eq:chi-control-transfer},
\[
\begin{aligned}
\breve B_L^e-B_L^e
&=(\tilde S_e-M_{U_e^{(r)}}S_e)'E_L^{1/2}\xi
+(\tilde S_e-M_{U_e^{(r)}}S_e)'h_e
+o_p(\sqrt{\rho_L^e}).
\end{aligned}
\]
Assumption~\ref{ass:weighted-denoising}(iv)--(v),
Weyl's inequality, and Lemmas~\ref{lem:nu_op}
and~\ref{lem:subspace-perturbation} give
\[
\max\big\{
\|M_{U_e^{(r)}}S_e\|_{\mathrm{op}},
\|\tilde S_e\|_{\mathrm{op}}
\big\}
\le \lambda_{r+1,e}+\|\nu_e\|_{\mathrm{op}}
=O_p(\sqrt{\rho_L^e})
\]
and $\delta_{U,e}+\delta_{V,e}=o_p(1)$.
Since $\tilde S_e-M_{U_e^{(r)}}S_e$ has rank at most $2r$,
\[
\|\tilde S_e-M_{U_e^{(r)}}S_e\|_F
=O_p(\sqrt{\rho_L^e}).
\]
Moreover, Assumption~\ref{ass:weighted-denoising}(v) and
Condition~\ref{cond:share}(iv) imply
$\|\nu_e\|_{\mathrm{op}}=o_p(1)$ since
$\Delta_{e,L}\le\|P_e\|_F=O_p(1)$.
Thus $\|S_e\|_{\mathrm{op}}=O_p(1)$ and
\[
\|\tilde S_e-M_{U_e^{(r)}}S_e\|_F
\le \sqrt{2r}\,\delta_{U,e}\|S_e\|_{\mathrm{op}}
=o_p(1).
\]
It follows that
\[
\begin{aligned}
&\|\tilde S_e'\tilde S_e-S_e'M_{U_e^{(r)}}S_e\|_F
\le
\big(\|\tilde S_e\|_{\mathrm{op}}
+\|M_{U_e^{(r)}}S_e\|_{\mathrm{op}}\big)
\|\tilde S_e-M_{U_e^{(r)}}S_e\|_F
=o_p(\sqrt{\rho_L^e}).
\end{aligned}
\]
By Assumption~\ref{ass:weighted-shocks-errors}(iii)
and Condition~\ref{cond:share}(i),
\[
\begin{aligned}
&\E\!\left[
\|(\tilde S_e-M_{U_e^{(r)}}S_e)'E_L^{1/2}\xi\|^2
\mid\mathcal H_L
\right]
\le
\bar\sigma^2 e_{\max,L}
\|\tilde S_e-M_{U_e^{(r)}}S_e\|_F^2
+ \bar\gamma
\|\tilde S_e'\tilde S_e-S_e'M_{U_e^{(r)}}S_e\|_F^2
=o_p(\rho_L^e).
\end{aligned}
\]
Conditional Markov's inequality therefore gives
\[
\|(\tilde S_e-M_{U_e^{(r)}}S_e)'E_L^{1/2}\xi\|
=o_p(\sqrt{\rho_L^e}).
\]
For the conditional mean, recall that
$a_{h,L}=M_{U_e^{(r)}}h_e$ and $\|h_e\|=O_p(1)$.
Since $\tilde S_e'=(I_N-\Pi_{ \hat V_e^{(r)}})S_e'$,
\[
(\tilde S_e-M_{U_e^{(r)}}S_e)'h_e
=\tilde S_e'(h_e-a_{h,L})
-\Pi_{ \hat V_e^{(r)}}S_e'a_{h,L}.
\]
As $M_{U_e^{(r)}}(h_e-a_{h,L})=0$,
\[
\|\tilde S_e'(h_e-a_{h,L})\|
\le\|\tilde S_e\|_{\mathrm{op}}
\delta_{U,e}\|h_e-a_{h,L}\|
=o_p(\sqrt{\rho_L^e}).
\]
Moreover, since $S_e=P_e+\nu_e$ and
$\|P_e'a_{h,L}\|\le\lambda_{r+1,e}\|a_{h,L}\|$,
\[
\begin{aligned}
&\|\Pi_{ \hat V_e^{(r)}}S_e'a_{h,L}
-\Pi_{V_e^{(r)}}\nu_e'a_{h,L}\|
\le
\big(\lambda_{r+1,e}
+\delta_{V,e}\|\nu_e\|_{\mathrm{op}}\big)
\|a_{h,L}\|
=o_p(\sqrt{\rho_L^e}).
\end{aligned}
\]
Both $a_{h,L}$ and $\Pi_{V_e^{(r)}}$ are
$\mathcal F_L^0$-measurable.
By Assumption~\ref{ass:weighted-shocks-errors}(v)
and Condition~\ref{cond:share}(iii),
\[
\begin{aligned}
\E\!\left[
\|\Pi_{V_e^{(r)}}\nu_e'a_{h,L}\|^2
\mid\mathcal F_L^0
\right]
&=\sum_{\ell,n}
(a_{h,L})_\ell^2 e_\ell v_{\ell n,L}
(\Pi_{V_e^{(r)}})_{nn}
\le r b_L^2\|a_{h,L}\|^2
=o_p(\rho_L^e).
\end{aligned}
\]
Conditional Markov's inequality gives
$\|\Pi_{V_e^{(r)}}\nu_e'a_{h,L}\|
=o_p(\sqrt{\rho_L^e})$.
Combining these bounds proves
\eqref{eq:oracle_sample_transfer}.

\end{proof}

\begin{proof}[Proof of Lemma~\ref{lem:residual-regressor-exposure}]
By Assumption~\ref{ass:weighted-shocks-errors}(iv),
$\E[\|x_e\|^2\mid S,C]\le K_x^{1/2}$, so
$\|x_e^\perp\|\le\|x_e\|=O_p(1)$. To allow $x$ to depend on $g$, set
\[
A=\sum_n(g_n^2-\sigma_g^2)\tilde s_{e,n}\tilde s_{e,n}'.
\]
The columns of $\tilde S_e$ are $\mathcal G_L$-measurable. By
Assumption~\ref{ass:weighted-shocks-errors}(i), conditional independence gives
\[
\E[\|A\|_F^2\mid\mathcal G_L]
=\sum_n\operatorname{Var}(g_n^2\mid\mathcal G_L)\|\tilde s_{e,n}\|^4
\le K_g\sum_n\|\tilde s_{e,n}\|^4.
\]
Conditional Markov's inequality therefore yields
\[
\sum_n g_n^2(X_{nL}^{\sr,e})^2
\le\|x_e^\perp\|^2
\big(\sigma_g^2\|\tilde S_e\|_{\mathrm{op}}^2+\|A\|_F\big)
=O_p(a_{e,L}^X).
\]
Since $\max_n\|\tilde s_{e,n}\|\le\|\tilde S_e\|_{\mathrm{op}}
\le\|\tilde S_e\|_F$, we have
$a_{e,L}^X\le 2\|\tilde S_e\|_{\mathrm{op}}\|\tilde S_e\|_F$.
This proves \eqref{eq:residual-product-bound} and the stated implications.
\end{proof}

\begin{proof}[Proof of Lemma~\ref{lem:B15}]
For $p=2,4$, the reverse triangle inequality and
\eqref{eq:oracle_sample_transfer} give
\[
\bigl|\|\breve B_L^e\|_p-\|B_L^e\|_p\bigr|
\le\|\breve B_L^e-B_L^e\|_p
\le\|\breve B_L^e-B_L^e\|_2=o_p(\sqrt{\rho_L^e}).
\]
By \eqref{eq:B8energy} and \eqref{eq:B8fourth},
$\|B_L^e\|_2/\sqrt{\rho_L^e}\xrightarrow{p}\sqrt{Q_{B,C,e}}$
and $\|B_L^e\|_4/\sqrt{\rho_L^e}\xrightarrow{p}0$.
The same limits hold for $\breve B_L^e$, proving
\eqref{eq:sample_energy} and \eqref{eq:sample_fourth}.

\end{proof}

\begin{proof}[Proof of Proposition~\ref{prop:unadjusted-ssiv-failure}]
We give the proof for endogenous shocks. For exogenous shocks,
the same argument applies with $m=0$ and $g^{\re}=g$,
replacing $\mathcal H_L^+$ and $\sigma_{\re}^2$ by
$\mathcal G_L$ and $\sigma_g^2$, respectively.

Since $g=m+g^{\re}$, conditional independence and centering
under Assumption~\ref{ass:endog-mu-r}(i) give
\[
\E[(z'E_L\varepsilon^\perp)^2\mid\mathcal H_L^+]
=(m'S'E_L\varepsilon^\perp)^2
+\sigma_{\re}^2\|S'E_L\varepsilon^\perp\|^2.
\]
In the fourth-moment expansion of
$(g^{\re})'S'E_L\varepsilon^\perp$, only terms with
four equal indices or two pairs of equal indices survive.
Hence, by the uniform fourth-moment bound,
\[
\begin{aligned}
\E[(z'E_L\varepsilon^\perp)^4\mid\mathcal H_L^+]
&\lesssim (m'S'E_L\varepsilon^\perp)^4
+\|S'E_L\varepsilon^\perp\|^4
\lesssim
\big\{\E[(z'E_L\varepsilon^\perp)^2
\mid\mathcal H_L^+]\big\}^2.
\end{aligned}
\]
Applying the conditional Paley--Zygmund and Markov
inequalities gives, for every $\epsilon>0$,
\[
\begin{aligned}
\Pr\!\left(
\E[(z'E_L\varepsilon^\perp)^2\mid\mathcal H_L^+]
>2\epsilon^2\kappa_L^2
\right)
&\lesssim
\Pr\!\left(|z'E_L\varepsilon^\perp|>\epsilon\kappa_L\right)\\
& \le
\E\!\left[
\min\left\{
1,\frac{\E[(z'E_L\varepsilon^\perp)^2\mid\mathcal H_L^+]}
{\epsilon^2\kappa_L^2}
\right\}
\right].
\end{aligned}
\]
Since the integrand is bounded by one, these inequalities imply
\[
z'E_L\varepsilon^\perp=o_p(\kappa_L)
\quad\Longleftrightarrow\quad
\E[(z'E_L\varepsilon^\perp)^2\mid\mathcal H_L^+]
=o_p(\kappa_L^2).
\]
The latter is equivalent to \eqref{eq:unadjusted-necessary}
since both terms in the conditional second moment are
nonnegative and $\sigma_{\re}^2>0$.
Finally, on $\{z'E_Lx^\perp\ne0\}$, the weighted
Frisch--Waugh--Lovell identity gives
\[
\frac{z'E_L\varepsilon^\perp}{\kappa_L}
=(\hat\beta_{\iv,e}-\beta)
\frac{z'E_Lx^\perp}{\kappa_L}.
\]
Since $z'E_Lx^\perp/\kappa_L=O_p(1)$, consistency implies
\eqref{eq:unadjusted-necessary}.
The converse follows from Slutsky's theorem when
$z'E_Lx^\perp/\kappa_L\xrightarrow{p}Q_{zx}^e\ne0$.

\end{proof}

\begin{proof}[Proof of Lemma~\ref{lem:endogenous-leading-term}]
The sample SVD gives $\tilde S_e=\tilde S_eM_{ \hat V_e^{(r)}}$, so
$m'\breve B_L^e=a_L'\breve B_L^e$. To bound both terms, let
$R_L:=\E[\breve B_L^e(\breve B_L^e)'\mid\mathcal H_L]$.
Since $a_L$ is $\mathcal H_L$-measurable and $\|a_L\|\le A_{m,L}$,
\[
\begin{aligned}
\E[(m'\breve B_L^e)^2\mid\mathcal H_L]
&=a_L'R_La_L\le A_{m,L}^2\|R_L\|_{\mathrm{op}},\\
\E\!\left[\sum_n a_{nL}^2(\breve B_{nL}^e)^2\,\middle|\,\mathcal H_L\right]
&=\sum_n a_{nL}^2(R_L)_{nn}\le A_{m,L}^2\|R_L\|_{\mathrm{op}}.
\end{aligned}
\]
By Assumption~\ref{ass:weighted-shocks-errors}(iii),
\[
R_L=(\tilde S_e'h_{C,e})(\tilde S_e'h_{C,e})'
+\tilde S_e'M_C E_L^{1/2}\Omega_L E_L^{1/2}M_C\tilde S_e.
\]
Since $\tilde S_e=M_{\hat U_e^{(r)}}\tilde S_e$, we have
$\|\tilde S_e'h_{C,e}\|\le\|\tilde S_e\|_{\mathrm{op}}A_{h,L}$.
Substituting $\Omega_L=\Sigma_{0,L}+S\Gamma_L S'$ and using
$\|M_C\|_{\mathrm{op}}\le1$ gives
\[
\|R_L\|_{\mathrm{op}}
\le\|\tilde S_e\|_{\mathrm{op}}^2
  (A_{h,L}^2+\bar\sigma^2 e_{\max,L})
+\|\Gamma_L^{1/2}S_e'M_C\tilde S_e\|_{\mathrm{op}}^2.
\]
By Weyl's inequality,
$\|\tilde S_e\|_{\mathrm{op}}\le\lambda_{r+1,e}+\|\nu_e\|_{\mathrm{op}}$.
The two restrictions in Assumption~\ref{ass:endog-mu-r}(ii) therefore
give $A_{m,L}^2\|R_L\|_{\mathrm{op}}=o_p(\rho_L^e)$.
Conditional Markov's inequality proves the first two claims.

For the last claim, use $(g^{\re})'B_L^e=(z^{\re})'E_L\eta_C^\varepsilon$
to write
\[
(z^{\sr,e})'E_L\varepsilon^\perp-(z^{\re})'E_L\eta_C^\varepsilon
=m'\breve B_L^e+(g^{\re})'(\breve B_L^e-B_L^e).
\]
By Assumption~\ref{ass:endog-mu-r}(i) and
Lemma~\ref{lem:oracle_sample_transfer}, the conditional second moment of
the last term given $\mathcal H_L^+$ is
$\sigma_{\re}^2\|\breve B_L^e-B_L^e\|^2=o_p(\rho_L^e)$.
The result follows by conditional Markov's inequality.

\end{proof}

\section{Additional empirical application: Effects of immigration on
local labor markets} \label{App:empirical}

Beyond the main empirical applications, we examine the effects of immigration on local labor market outcomes. Since \citet{AltonjiCard1991} and \citet{card2001immigrant}, a large literature on immigration has relied on shift-share IV designs to address endogeneity in immigrant flows. As noted by \citet{goldsmith2020bartik}, identification in Bartik-style instruments such as those used by \citet{Card2009} may rely primarily on the exogeneity of exposure shares rather than shocks.
Share exogeneity alone does not imply the shock
restrictions imposed in our framework.
 
 A more recent strand of the literature exploits plausibly exogenous shocks, such as changes in H-1B visa quotas in \citet{peri2015stem}, to generate variation in immigrant flows. In this spirit, we revisit \citet{busso2025long}, who study the effects of weather-induced rural–urban migration on the labor market outcomes of urban residents in Brazil. The sample covers 454 destinations $\ell$ and 3,825 origins $n$ over a single period spanning 1991–2010. Because there is only one period, we suppress the time index below. For destination $\ell$, the outcomes $y_\ell$ are changes in mean log wages and log total employment of urban residents over the sample period. The endogenous regressor $x_\ell$ is the rural immigration rate in destination city $\ell$.

Migrants may disproportionately select destinations with stronger labor demand, rendering $x_\ell$ endogenous. To isolate exogenous variation in migrant inflows, the authors employ a shift-share instrument $z_{\ell} = \sum_n s_{\ell n} g_{n}$, where  $s_{\ell n} $ is the share of total rural immigrants that arrived in destination city $\ell$ from rural area $n$ between 1982 and 1991. These shares sum to one within each destination, corresponding to the case of complete shares discussed in Appendix~\ref{sec:ssiv-complete-shares}.  The shock $g_{n}$ is the average dryness in rural area $n$, measured by averaging the reversed monthly Standardized Precipitation Evapotranspiration Index (SPEI) over 2000–2009.

The setting of \citet{busso2025long} aligns closely with our framework. Historical migration shares may reflect unobserved destination characteristics, such as local amenities, social acceptance of migrants, and cultural proximity between origins and destinations, which may also shape subsequent local labor market outcomes. By contrast, weather shocks in rural origins provide a plausibly exogenous source of variation in migrant inflows. Conditional on macroregion fixed effects, \citet[Table~1]{busso2025long} find no statistically significant relationship between the weather-based instrument and most predetermined destination-level covariates. The only exception is baseline log population, which they include as an additional control. They also find no significant relationship between the instrument and lagged population growth. Our residualization procedure may further improve estimation precision by removing latent components of the exposure shares that contribute to sampling variability.

We reproduce the IV estimates in Table 3 of \citet{busso2025long} using their original instrument and its residualized versions. The results are shown in Table~\ref{tab:busso}. Panel A reports estimates using the original weather-based instrument, while Panels B and C report corresponding estimates using the SVD- and NNMF-residualized instruments, respectively. For both decomposition methods, we set $r=5$. For each outcome, we consider three specifications corresponding to those in \citet[Table~3]{busso2025long}. The first specification (Columns 1 and 4) includes macroregion fixed effects to account for broad regional differences in development and climate. The second specification (Columns 2 and 5) additionally controls for employment shares in manufacturing, services, and government, the share of workers with college education, and population growth between 1980 and 1991. The third specification (Columns 3 and 6) further controls for log population in 1991. All specifications allow for clustering of shocks at the microregion level.

Our standard errors for the original instrument closely align with those reported by \citet{busso2025long}. Residualization yields reductions of approximately 13\% to 30\% across the six specifications, with both decomposition methods producing identical standard errors to three decimal places. Additionally, residualization has relatively little effect on the estimated wage effects but leads to smaller estimated employment effects. In the specification with the full set of controls, the wage coefficient changes from $-0.050$ to $-0.048$ under SVD and $-0.047$ under NNMF, while the corresponding employment coefficient declines from $0.038$ to $0.025$ and $0.026$, respectively. Unlike in the ADH application, the reductions in the magnitude of the point estimates are accompanied by sufficiently large reductions in standard errors that all estimates originally significant at the 5\% level remain statistically significant.

\begin{table}[h]
\centering
\caption{Weather-induced migration and urban labor markets in Brazil}
\label{tab:busso}
\medskip
\small
\setlength{\tabcolsep}{2.5pt}
\renewcommand{\arraystretch}{1.23}
\begin{tabular*}{\linewidth}{@{\extracolsep{\fill}}lcccccc@{}}
\toprule
& \multicolumn{3}{c}{$\Delta$ Mean log wages}
& \multicolumn{3}{c}{$\Delta$ Log total employment} \\
\cmidrule(lr){2-4}\cmidrule(lr){5-7}
& (1) & (2) & (3) & (4) & (5) & (6) \\
\midrule
\multicolumn{7}{@{}l}{\textit{Panel A. Original instrument}}\\[2pt]
IV estimate & $-0.048$ & $-0.045$ & $-0.050$ & $0.024$ & $0.035$ & $0.038$ \\
Published SE & $(0.017)$ & $(0.016)$ & $(0.019)$ & $(0.014)$ & $(0.009)$ & $(0.010)$ \\
Our SE & $(0.019)$ & $(0.017)$ & $(0.021)$ & $(0.015)$ & $(0.010)$ & $(0.011)$ \\
\addlinespace[7pt]
\multicolumn{7}{@{}l}{\textit{Panel B. SVD residualization} ($r=5$)}\\[2pt]
IV estimate & $-0.043$ & $-0.040$ & $-0.048$ & $0.014$ & $0.022$ & $0.025$ \\
Our SE & $(0.016)$ & $(0.014)$ & $(0.018)$ & $(0.013)$ & $(0.007)$ & $(0.008)$ \\
\addlinespace[7pt]
\multicolumn{7}{@{}l}{\textit{Panel C. NNMF residualization} ($r=5$)}\\[2pt]
IV estimate & $-0.042$ & $-0.040$ & $-0.047$ & $0.013$ & $0.023$ & $0.026$ \\
Our SE & $(0.016)$ & $(0.014)$ & $(0.018)$ & $(0.013)$ & $(0.007)$ & $(0.008)$ \\
\midrule
Macroregion fixed effects & $\checkmark$ & $\checkmark$ & $\checkmark$ & $\checkmark$ & $\checkmark$ & $\checkmark$ \\
Main controls & & $\checkmark$ & $\checkmark$ & & $\checkmark$ & $\checkmark$ \\
Log population in 1991 & & & $\checkmark$ & & & $\checkmark$ \\
\bottomrule
\end{tabular*}
\par\medskip
\begin{minipage}{\linewidth}
\footnotesize
\textit{Notes.} Each coefficient gives the estimated effect of a
one-percentage-point increase in the rural immigration rate on the
change in the indicated outcome from 1991 to 2010. The exposure matrix
covers 454 destination cities and 3,825 rural origins. For each outcome,
the three specifications follow columns~(2)--(4) of
\citet[Table~3]{busso2025long}. The main controls are the 1991
employment shares of manufacturing, services, and government, the
share of college-educated workers in 1991, and population growth
from 1980 to 1991. Standard errors are in parentheses.
We follow \citet{busso2025long} in clustering shocks by microregion of
origin, an extension of our analysis with independent shocks. Relative
to our standard errors in Panel~A, those in Panels~B and~C
are approximately 13\% to 30\% smaller.
\end{minipage}
\end{table}

\end{document}